\documentclass[11pt]{article}
\usepackage{jheppub}
\usepackage{epsfig}
\usepackage{amssymb}
\usepackage{amsmath}
\usepackage{mathtools}
\usepackage{dsfont}
\usepackage{graphicx, array, placeins, float} 
\usepackage{blkarray}

\graphicspath{{./figs/}}

\usepackage{tikz}
\usepackage{adjustbox}
\usepackage{subfigure}
\usetikzlibrary{decorations.markings}
\usetikzlibrary{arrows.meta}

\newcommand{\ket}[1]{|#1\rangle}
\newcommand{\bra}[1]{\langle#1|}
\newcommand{\expval}[1]{\langle #1 \rangle}

\newcommand{\al}{\alpha}
\newcommand{\bt}{\beta}
\newcommand{\ro}{\rho}
\newcommand{\sgm}{\sigma}

\newcommand{\ep}{{E}}
\newcommand{\vev}[1]{\langle \ #1 \ \rangle}
\usetikzlibrary{decorations.markings}
\usetikzlibrary{arrows.meta}
\tikzset{
    midarrow/.style={
        decoration={markings,
            mark=at position 0.58 with {\arrow{stealth}}
        },
        postaction={decorate}
    }
}
\tikzset{
    midreversearrow/.style={
        decoration={markings,
            mark=at position 0.42 with {\arrowreversed{stealth}}
        },
        postaction={decorate}
    }
}

\newcommand{\WPa}{
\adjustbox{valign=c}{\begin{tikzpicture}[scale=0.7]
	\draw [fill=white,draw=black] (0, 0) circle (0.05);
	\draw [fill=white,draw=black] (0, 0.2) circle (0.05);
\end{tikzpicture}}}
\newcommand{\WPb}[1]{
\adjustbox{valign=c}{\begin{tikzpicture}[scale=0.7]
	\draw [#1] (0, 0)--(1, 0);
	\draw (1, 0)--(1, 1)--(0, 1)--(0, 0.2);
	\draw [fill=white,draw=black] (0, 0) circle (0.05);
	\draw [fill=white,draw=black] (0, 0.2) circle (0.05);
\end{tikzpicture}}}

\newcommand{\WPc}[1]{
\adjustbox{valign=c}{\begin{tikzpicture}[scale=0.7]
	\draw [#1] (0, 0)--(1, 0) ;
	\draw [red,->, >=Triangle](0, 0)--(0.3, 0);
	\draw (1, 0)--(1, 1)--(0, 1)--(0, 0.2);
	\draw [fill=white,draw=black] (0, 0) circle (0.05);
	\draw [fill=white,draw=black] (0, 0.2) circle (0.05);
\end{tikzpicture}}
}
\newcommand{\WPd}[1]{
\adjustbox{valign=c}{\begin{tikzpicture}[scale=0.7]
  \draw[black,#1] (0, 0)--(1, 0);
  \draw (1, 0)--(1, 1)--(0, 1)--(0, 0.2);
  \draw[red,->,>=Triangle] (1, 0)--(1, 0.3);
  \draw[fill=white,draw=black] (0, 0) circle (0.05);
  \draw[fill=white,draw=black] (0, 0.2) circle (0.05);
\end{tikzpicture}}
}
\newcommand{\WPe}[1]{
\adjustbox{valign=c}{\begin{tikzpicture}[scale=0.7]
  \draw[black,#1] (0, 0)--(0, 1);
  \draw (0, 1)--(-1, 1)--(-1, 0)--(-0.2, 0);
  \draw[fill=white,draw=black] (0, 0) circle (0.05);
  \draw[fill=white,draw=black] (-0.2, 0) circle (0.05);
\end{tikzpicture}}
}
\newcommand{\WPf}[1]{
\adjustbox{valign=c}{\begin{tikzpicture}[scale=0.7]
  \draw[black,#1] (0, 0)--(0, 1);
  \draw (0, 1)--(-1, 1)--(-1, 0)--(-0.2, 0);
  \draw[red,->,>=Triangle] (-1, 1)--(-1, 0.7);
  \draw[fill=white,draw=black] (0, 0) circle (0.05);
  \draw[fill=white,draw=black] (-0.2, 0) circle (0.05);
\end{tikzpicture}}
}

\newcommand{\WPg}[1]{
\adjustbox{valign=c}{\begin{tikzpicture}[scale=0.7]
	\draw [#1] (0, 0.2)--(0, 1);
	\draw (0, 1)--(1, 1)--(1, 0)--(0, 0);
	\draw [fill=white,draw=black] (0, 0) circle (0.05);
	\draw [fill=white,draw=black] (0, 0.2) circle (0.05);
\end{tikzpicture}}
}

\newcommand{\WPh}[1]{
\adjustbox{valign=c}{\begin{tikzpicture}[scale=0.7]
	\draw [#1] (0, 0.2)--(0, 1);
	\draw (0, 1)--(1, 1)--(1, 0)--(0, 0);
	\draw [red,->,>=Triangle] (0, 0)--(0.3, 0);
	\draw [fill=white,draw=black] (0, 0) circle (0.05);
	\draw [fill=white,draw=black] (0, 0.2) circle (0.05);
\end{tikzpicture}}
}

\newcommand{\Wa}[1]{
\adjustbox{valign=c}{\begin{tikzpicture}[scale=0.7]
	\draw [#1] (0, 0)--(1, 0);
	\draw (1, 0)--(1, 1)--(0, 1)--(0, 0);
\end{tikzpicture}}}

\newcommand{\Wb}[1]{
\adjustbox{valign=c}{\begin{tikzpicture}[scale=0.7]
	\draw [#1] (0, 0)--(1.2, 0);
	\draw (1.2, 0)--(1.2, 1.2)--(0.2, 1.2)--(0.2, 0.2);
	\draw (0.2, 0.2)--(1, 0.2)--(1, 1)--(0, 1)--(0, 0);
\end{tikzpicture}}}

\newcommand{\Wd}[1]{
\adjustbox{valign=c}{\begin{tikzpicture}[scale=0.7]
	\draw [#1] (0, 0)--(1, 0);
	\draw (1, 0)--(2, 0)--(2, 1)--(1, 1)--(0, 1)--(0, 0);
\end{tikzpicture}}}
\newcommand{\We}[1]{
\adjustbox{valign=c}{\begin{tikzpicture}[scale=0.7]
	\draw [#1] (0, 0)--(1, 0);
	\draw (1, 0)--(1.2, 1);
	\draw (1.2, 1)--(2.2, 1)--(2.2, 0)--(1.2, 0)--(1, 1)--(0, 1)--(0, 0);
\end{tikzpicture}}}

\newcommand{\Wh}[2]{
\adjustbox{valign=c}{\begin{tikzpicture}[scale=0.7]
	\draw [#1] (0, 0)--(1, 0);
	\draw (1, 0)--(1, 1)--(0, 1)--(0, 0);
	\draw [#2] (-0.2, -0.2)--(1.2, -0.2);
	\draw (1.2, -0.2)--(1.2, 1.2)--(-0.2, 1.2)--(-0.2, -0.2);
\end{tikzpicture}}}

\newcommand{\Wseeda}[1]{
\adjustbox{valign=c}{\begin{tikzpicture}[scale=0.7]
	\draw [#1] (0, 0.2)--(1, 0.2);
	\draw (0, 0)--(2, 0)--(2, 1)--(1, 1)--(1, 0.2);
    \draw [fill=white,draw=black] (0, 0) circle (0.05);
	\draw [fill=white,draw=black] (0, 0.2) circle (0.05);
\end{tikzpicture}}}

\newcommand{\Wseedb}[1]{
\adjustbox{valign=c}{\begin{tikzpicture}[scale=0.7]
	\draw [#1] (0, 0)--(1, 0);
	\draw (1, 0)--(2, 0)--(2, 1)--(1, 1)--(1, 0.2)--(0, 0.2);
	\draw [fill=white,draw=black] (0, 0) circle (0.05);
	\draw [fill=white,draw=black] (0, 0.2) circle (0.05);
\end{tikzpicture}}}

\newcommand{\Wseedc}[1]{
\adjustbox{valign=c}{\begin{tikzpicture}[scale=0.7]
	\draw[red,->, >=Triangle] (1, 0.05)--(1, 0.5);
	\draw [#1] (0, 0)--(1, 0);
	\draw (1, 0)--(1, 0.2)--(0, 0.2);
	\draw [fill=white,draw=black] (0, 0) circle (0.05);
	\draw [fill=white,draw=black] (0, 0.2) circle (0.05);
\end{tikzpicture}}}

\newcommand{\Wseedd}[1]{
\adjustbox{valign=c}{\begin{tikzpicture}[scale=0.7]
	\draw[red,->, >=Triangle] (1, 0.1)--(1.3, 0.1);
	\draw [#1] (0, 0)--(1, 0);
	\draw (1, 0)--(1,0.2)--(0, 0.2)--(1, 0.2);
	\draw [fill=white,draw=black] (0, 0) circle (0.05);
	\draw [fill=white,draw=black] (0, 0.2) circle (0.05);
\end{tikzpicture}}}

\newcommand{\Wseedaa}[1]{
\adjustbox{valign=c}{\begin{tikzpicture}[scale=0.7]
	\draw [#1] (0, 0.2)--(1, 0.2);
	\draw (1, 0.2)--(2, 0.2)--(2, 1)--(3, 1)--(3, 0)--(0, 0);
	\draw [fill=white,draw=black] (0, 0) circle (0.05);
	\draw [fill=white,draw=black] (0, 0.2) circle (0.05);
\end{tikzpicture}}}

\newcommand{\Wseedbb}[1]{
\adjustbox{valign=c}{\begin{tikzpicture}[scale=0.7]
	\draw [#1] (0, 0)--(1, 0);
	\draw (1, 0)--(3, 0)--(3, 1)--(2, 1)--(2, 0.2)--(0, 0.2);
	\draw [fill=white,draw=black] (0, 0) circle (0.05);
	\draw [fill=white,draw=black] (0, 0.2) circle (0.05);
\end{tikzpicture}}}

\newcommand{\Wseedcc}[1]{
\adjustbox{valign=c}{\begin{tikzpicture}[scale=0.7]
	\draw[red,->, >=Triangle] (2, 0.05)--(2, 0.5);
	\draw [#1] (0, 0)--(1, 0);
	\draw (1, 0)--(2, 0)--(2, 0.2)--(0, 0.2);
	\draw [fill=white,draw=black] (0, 0) circle (0.05);
	\draw [fill=white,draw=black] (0, 0.2) circle (0.05);
\end{tikzpicture}}}

\newcommand{\Wseeddd}[1]{
\adjustbox{valign=c}{\begin{tikzpicture}[scale=0.7]
	\draw[red,->, >=Triangle] (2, 0.1)--(2.3, 0.1);
	\draw [#1] (0, 0)--(1, 0);
	\draw (1, 0)--(2, 0)--(2, 0.2);
	\draw (0, 0.2)--(2, 0.2);
	\draw [fill=white,draw=black] (0, 0) circle (0.05);
	\draw [fill=white,draw=black] (0, 0.2) circle (0.05);
\end{tikzpicture}}}

\newcommand{\Wseedao}[1]{
\adjustbox{valign=c}{\begin{tikzpicture}[scale=0.7]
	\draw [#1] (0, 0.2)--(1, 0.2);
	\draw (1, 0.2)--(1, 1)--(2, 1)--(2, 0)--(1, 0);
	\draw [fill=white,draw=black] (0, 0.2) circle (0.05);
	\draw [fill=white,draw=black] (1, 0) circle (0.05);
\end{tikzpicture}}}

\newcommand{\Wseedbo}[1]{
\adjustbox{valign=c}{\begin{tikzpicture}[scale=0.7]
	\draw[red,->, >=Triangle] (0, 0.05)--(0, 0.5);
	\draw [#1] (0, 0)--(1, 0);
	\draw [fill=white,draw=black] (0, 0) circle (0.05);
	\draw [fill=white,draw=black] (1, 0) circle (0.05);
\end{tikzpicture}}}

\newcommand{\Wseedco}[1]{
\adjustbox{valign=c}{\begin{tikzpicture}[scale=0.7]
	\draw[red,->, >=Triangle] (1, 0)--(1.3, 0);
	\draw [#1] (0, 0)--(1, 0);
	\draw [fill=white,draw=black] (0, 0) circle (0.05);
	\draw [fill=white,draw=black] (1, 0) circle (0.05);
\end{tikzpicture}}}

\newcommand{\Wseeddo}[1]{
\adjustbox{valign=c}{\begin{tikzpicture}[scale=0.7]
	\draw[red,->, >=Triangle] (1, 0.05)--(1, 0.5);
	\draw [#1] (0, 0)--(1, 0);
	\draw [fill=white,draw=black] (0, 0) circle (0.05);
	\draw [fill=white,draw=black] (1, 0) circle (0.05);
\end{tikzpicture}}}

\newcommand{\Wseedaao}[1]{
\adjustbox{valign=c}{\begin{tikzpicture}[scale=0.7]
	\draw [#1] (0, 0.2)--(1, 0.2);
	\draw (1, 0.2)--(2, 0.2)--(2, 1)--(3, 1)--(3, 0)--(1, 0);
	\draw [fill=white,draw=black] (0, 0.2) circle (0.05);
	\draw [fill=white,draw=black] (1, 0) circle (0.05);
\end{tikzpicture}}}

\newcommand{\Wseedbbo}[1]{
\adjustbox{valign=c}{\begin{tikzpicture}[scale=0.7]
	\draw[red,->, >=Triangle] (2, 0.1)--(2.3, 0.1);
	\draw [#1] (0, 0)--(1, 0);
	\draw (1, 0)--(2, 0)--(2, 0.2);
	\draw (1, 0.2)--(2, 0.2);
	\draw [fill=white,draw=black] (0, 0) circle (0.05);
	\draw [fill=white,draw=black] (1, 0.2) circle (0.05);
\end{tikzpicture}}}

\newcommand{\Wseedcco}[1]{
\adjustbox{valign=c}{\begin{tikzpicture}[scale=0.7]
	\draw[red,->, >=Triangle] (2, 0.05)--(2, 0.5);
	\draw [#1] (0, 0)--(1, 0);
	\draw (1, 0)--(2, 0)--(2, 0.2)--(1, 0.2);
	\draw [fill=white,draw=black] (0, 0) circle (0.05);
	\draw [fill=white,draw=black] (1, 0.2) circle (0.05);
\end{tikzpicture}}}

\newcommand{\MHcc}{
\adjustbox{valign=c}{\begin{tikzpicture}[scale=0.7]
  \draw[red,->,>=Triangle] (0, 0)--(0.5, 0);
  \draw[red,->,>=Triangle] (0, 0)--(0.3, 0);
\end{tikzpicture}}
}

\newcommand{\MHca}[1]{
\adjustbox{valign=c}{\begin{tikzpicture}[scale=0.7]
  \draw[black,midarrow] (0, 0)--(0, 1);
  \draw (0, 1)--(1, 1)--(1, 0)--(0.05, 0);
  \draw[red,->,>=Triangle] (0.05, 0)--(0.3, 0);
\end{tikzpicture}}
}

\newcommand{\MRac}{
\adjustbox{valign=c}{\begin{tikzpicture}[scale=0.7]
  \draw[black,midarrow] (0, 0)--(1, 0);
  \draw (1, 0)--(1, 1)--(0, 1)--(0, 0.05);
  \draw[red,->,>=Triangle] (1, 0)--(1, 0.3);
\end{tikzpicture}}
}
\newcommand{\MRbc}{
\adjustbox{valign=c}{\begin{tikzpicture}[scale=0.7]
  \draw[black,midarrow] (0, 0)--(-1, 0);
  \draw (-1, 0)--(-1, -1)--(0, -1)--(1, -1)--(1, 0)--(0.05, 0);
  \draw[red,->,>=Triangle] (1, -1)--(1, -0.7);
\end{tikzpicture}}
}
\newcommand{\MRca}{
\adjustbox{valign=c}{\begin{tikzpicture}[scale=0.7]
  \draw[black,midarrow] (0, 0)--(0, 1);
  \draw (0, 1)--(-1, 1)--(-1, 0)--(-0.05, 0);
  \draw[red,->,>=Triangle] (-1, 1)--(-1, 0.7);
\end{tikzpicture}}
}
\newcommand{\MRcb}{
\adjustbox{valign=c}{\begin{tikzpicture}[scale=0.7]
  \draw[black,midarrow] (0, 0)--(-1, 0);
  \draw (-1, 0)--(-1, -1)--(0, -1)--(1, -1)--(1, 0)--(0.05, 0);
  \draw[red,->,>=Triangle] (-1, 0)--(-1, -0.3);
\end{tikzpicture}}
}

\newcommand{\MRcc}{
\adjustbox{valign=c}{\begin{tikzpicture}[scale=0.7]
  \draw[black,midarrow] (0, 0)--(-1, 0);
  \draw (-1, 0)--(-1, -1)--(0, -1)--(1, -1)--(1, 0)--(0.05, 0);
  \draw[red,->,>=Triangle] (-1, 0)--(-1, -0.3);
  \draw[red,->,>=Triangle] (1, -1)--(1, -0.7);
\end{tikzpicture}}
}

\newcommand{\ope}{
\adjustbox{valign=c}{\begin{tikzpicture}[scale=0.7]
	\draw[red,->, >=Triangle](0, 0)--(0.3, 0);
\end{tikzpicture}}}

\newcommand{\WEea}[1]{
	\adjustbox{valign=c}{\begin{tikzpicture}[scale=0.7]
	\draw [#1] (0, 0)--(1, 0);
	\draw (1, 0)--(1, 1)--(0, 1)--(0, 0.05);
	\draw[red,->, >=Triangle](0, 0)--(0.3, 0);
\end{tikzpicture}}
}

\newcommand{\WEear}[1]{
	\adjustbox{valign=c}{\begin{tikzpicture}[scale=0.7]
	\draw [#1] (0, 0)--(-1, 0);
	\draw (-1, 0)--(-1, 1)--(0, 1)--(0, 0.05);
	\draw[red,->, >=Triangle](0, 0)--(-0.3, 0);
\end{tikzpicture}}
}
\newcommand{\WEeb}[1]{
	\adjustbox{valign=c}{\begin{tikzpicture}[scale=0.7]
	\draw [#1] (0, 0)--(1, 0);
	\draw (1, 0)--(1, 1)--(0, 1)--(0, 0.05);
	\draw[red,->, >=Triangle](1, 0)--(1, 0.3);
\end{tikzpicture}}
}
\newcommand{\WEec}[1]{
	\adjustbox{valign=c}{\begin{tikzpicture}[scale=0.7]
	\draw [#1] (0, 0)--(1, 0);
	\draw (1, 0)--(1, 1)--(0, 1)--(0, 0.05);
	\draw[red,->, >=Triangle](1, 1)--(0.7, 1);
\end{tikzpicture}}
}
\newcommand{\WEed}[1]{
	\adjustbox{valign=c}{\begin{tikzpicture}[scale=0.7]
	\draw [#1] (0, 0)--(1, 0);
	\draw (1, 0)--(1, 1)--(0, 1)--(0, 0.05);
	\draw[red,->, >=Triangle](0, 1)--(0, 0.7);
\end{tikzpicture}}
}

\newcommand{\WEEb}[1]{
	\adjustbox{valign=c}{\begin{tikzpicture}[scale=0.7]
	\draw [#1] (0, 0)--(1, 0);
	\draw (1, 0)--(1, 1)--(0, 1)--(0, 0.05);
	\draw[red,->, >=Triangle](0, 0)--(0.25, 0);
	\draw[red,->, >=Triangle](0, 0)--(0.4, 0);
\end{tikzpicture}}
}
\newcommand{\WEEc}[1]{
	\adjustbox{valign=c}{\begin{tikzpicture}[scale=0.7]
	\draw [#1] (0, 0)--(1, 0);
	\draw (1, 0)--(1, 1)--(0, 1)--(0, 0.05);
	\draw[red,->, >=Triangle](0, 0)--(0.3, 0);
	\draw[red,->, >=Triangle](1, 0)--(1, 0.3);
\end{tikzpicture}}
}
\newcommand{\WEEd}[1]{
	\adjustbox{valign=c}{\begin{tikzpicture}[scale=0.7]
	\draw [#1] (0, 0)--(1, 0);
	\draw (1, 0)--(1, 1)--(0, 1)--(0, 0.05);
	\draw[red,->, >=Triangle](0, 0)--(0.3, 0);
	\draw[red,->, >=Triangle](1, 1)--(0.7, 1);
\end{tikzpicture}}
}
\newcommand{\WEEe}[1]{
	\adjustbox{valign=c}{\begin{tikzpicture}[scale=0.7]
	\draw [#1] (0, 0)--(1, 0);
	\draw (1, 0)--(1, 1)--(0, 1)--(0, 0.05);
	\draw[red,->, >=Triangle](0, 0)--(0.3, 0);
	\draw[red,->, >=Triangle](0, 1)--(0, 0.7);
\end{tikzpicture}}
}
\begin{document}

\preprint{USTC-ICTS/PCFT-26-113}
\title{Bootstrapping Lattice Yang-Mills Theory in Hamiltonian Formalism}
\author[a,b,c]{Xizhe Liu,}
\emailAdd{liuxizhe24@mails.ucas.ac.cn}
\affiliation[a]{School of Fundamental Physics and Mathematical Sciences, \\
Hangzhou Institute for Advanced Study, UCAS, Hangzhou 310024, China}
\affiliation[b]{Institute of Theoretical Physics, Chinese Academy of Sciences, Beijing 100190, China}
\affiliation[c]{School of Physical Sciences, University of Chinese Academy of Sciences, Beijing 100049, China}
\author[b,c]{Changqi Wu,}
\emailAdd{wuchangqi@itp.ac.cn}
\author[a,b,c,d]{Gang Yang}
\emailAdd{yangg@itp.ac.cn}
\affiliation[d]{Peng Huanwu Center for Fundamental Theory, Hefei, Anhui 230026, China}

\abstract{
We develop a systematic bootstrap framework for lattice
Yang--Mills theory in the Hamiltonian formalism.
Working directly on the infinite spatial lattice without
truncating the local Hilbert space, we combine Hamiltonian
loop equations and Gauss-law constraints with positivity
conditions, including ground-state and spatial reflection positivity.
A key ingredient is a set of reduction identities that leave only loop operators with an even number of electric-field insertions as independent bootstrap variables.
We benchmark the method against exactly solvable
single-plaquette models, obtaining high-precision results
for both ground-state and lowest excited-state energies.
For (2+1)-dimensional U(1) and SU(2) lattice gauge theories,
we obtain rigorous lower and upper bounds on the ground-state
energy density---with tight lower bounds across all
couplings---as well as upper bounds on the nearest-neighbor
static-charge potential and the mass gap.
The framework extends naturally to higher dimensions and
general gauge groups.
}

\maketitle

\setcounter{footnote}{0}

\section{Introduction}
\label{sec:introduction}

Understanding nonperturbative phenomena in gauge theories, such as confinement and the generation of a mass gap, remains a central challenge in quantum field theory.
Wilson's lattice formulation~\cite{Wilson:1974sk} provides a gauge-invariant non-perturbative framework for studying gauge theories. Monte Carlo simulations of the Euclidean path integral based on this formulation~\cite{Creutz:1980zw} have since become the standard tool for quantitative first-principles calculations in the strongly-coupled or non-perturbative regime.

In recent years, the positivity bootstrap has emerged as a promising alternative that requires no statistical sampling.
The basic idea is to treat the expectation values of a set of operators as unknowns and constrain them through loop equations and positivity conditions on matrices constructed from these expectation values.
Using semidefinite programming (SDP), one can obtain rigorous bounds on observables even at finite truncation, which can be systematically improved by enlarging the operator set.
For lattice gauge theory in the Euclidean formalism, this program was initiated by Anderson and Kruczenski~\cite{Anderson:2016rcw} and substantially developed by Kazakov and Zheng for the large-$N$ \cite{Kazakov:2022xuh} and SU(2) Yang-Mills theories~\cite{Kazakov:2024ool}.
Further developments include the application to Abelian theories~\cite{Li:2024wrd} and the SU(3) Yang-Mills theory~\cite{Guo:2025fii}.
A systematic and efficient framework for generating both direct and indirect loop equations was developed in~\cite{Liu:2026cai}.

\begin{figure}[t]
    \centering
    \begin{tikzpicture}[scale=0.8]
        \draw[dashed, thin, black!70] (-1.5, -1.5) grid (7.5, 4.5);
        \draw[line width=1.5pt] (0, 0) -- (2, 0) -- (2, 1) -- (3, 1) -- (3, 3) -- (0, 3) -- cycle;
		    \draw[red, line width=.5pt,->, >=Triangle](0, 0)--(0.4, 0);
        	\draw[red, line width=.5pt,->, >=Triangle](2, 1)--(2, .6);
        \draw[line width=1.5pt] (5, 2) rectangle (6, 3);
        \draw[->, line width=.5pt, >=Triangle]
            (6.2, 2.5) to [out=0, in=110] (8., 2.)
            node[below, font=\bfseries] {plaquette};
        \draw[red, line width=.5pt,->, >=Triangle](5, 0)--(5.25, 0);
        \draw[red, line width=.5pt,->, >=Triangle](5, 0)--(5.4, 0);
        \draw[->, line width=.5pt, >=Triangle]
            (5.5, -0.05) to [out=0, in=110] (8.2, -0.25)
            node[below, xshift=-10pt, font=\bfseries] {$E^2$ operator};
    \end{tikzpicture}
    \caption{Two-dimensional spatial lattice and loop operators for 2+1 dimensional Hamiltonian lattice Yang-Mills theory. Red arrows represent electric fields $E_l$.}
    \label{fig:wilson_with_plaquette}
\end{figure}
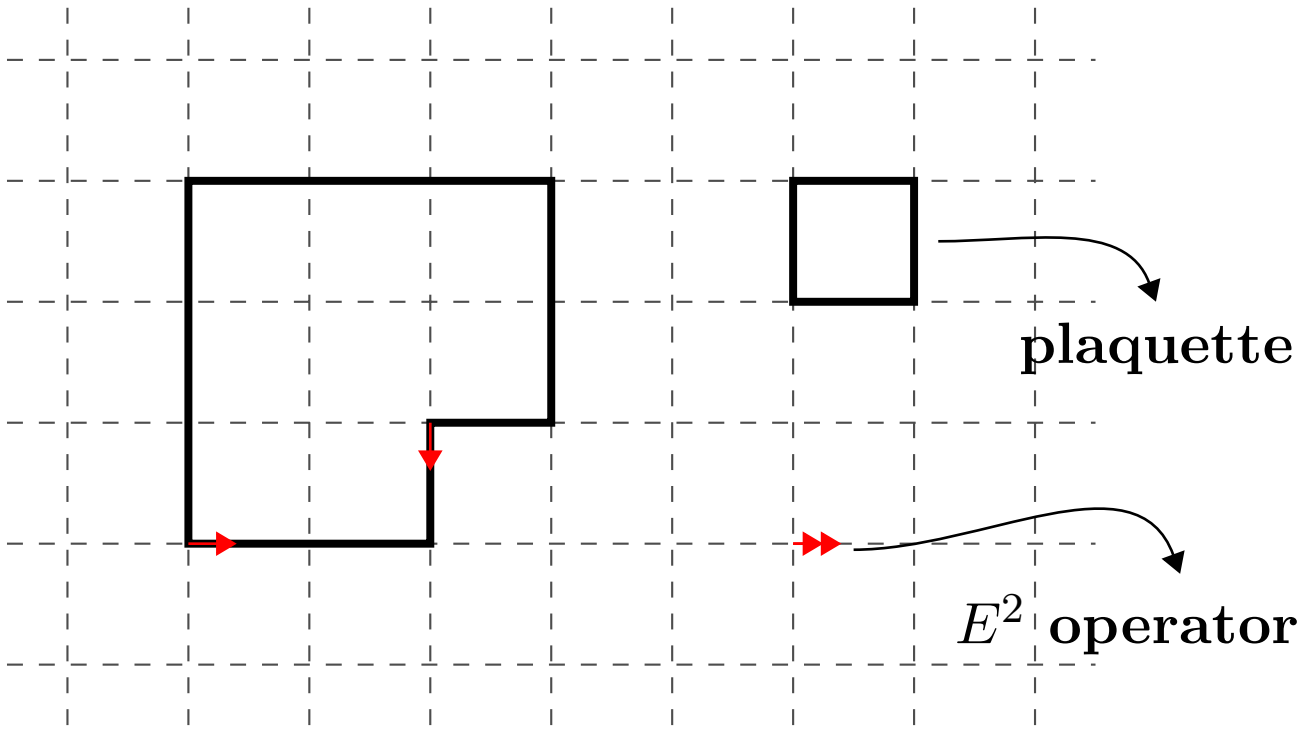

The bootstrap strategy in the Euclidean formalism has certain limitations. For instance, determining the spectrum such as mass gap typically requires resolving the exponential decay of connected correlators
at large Euclidean time separations, which is difficult to capture with a truncated set of short Wilson loops.
A natural framework for addressing this challenge is the Hamiltonian formulation of Kogut and Susskind~\cite{Kogut:1974ag}; illustrated in Figure~\ref{fig:wilson_with_plaquette}.
In this formulation, only space is discretized, while
time remains continuous. 
The theory becomes a quantum mechanical system: the link variables $U_l$ and their conjugate electric fields $E_l$ act as quantum operators on a Hilbert space, with physical states satisfying Gauss's law.
The Kogut-Susskind Hamiltonian can be obtained from the
transfer matrix of Wilson's Euclidean lattice gauge theory
in the continuous-time limit~\cite{Creutz:1976ch, Luscher:1976ms}.
In this formalism, energies are primary observables: the vacuum energy is the expectation value of the Hamiltonian $H$, and excitation energies are related to commutators with $H$.
It also provides a natural framework for studying real-time dynamics.

Hamiltonian lattice gauge theory has been studied with a variety of methods, including strong- and weak-coupling expansions~\cite{Banks:1976ia, Hamer:1992ic,Hamer:1993db}, variational methods~\cite{Drell:1978hr, Arisue:1982tt, Bender:2020jgr}, neural-network quantum states~\cite{Luo:2022jzl,Spriggs:2025sea}, Green's function Monte Carlo methods~\cite{Heys:1983hgg,Chin:1983pc, Chin:1985ua,Hamer:1995zj,Hamer:2000iz}, as well as coupled-cluster and truncated eigenvalue
methods~\cite{LlewellynSmith:1992ig, Bishop:1993fq,Chen:1994ri,Chen:1994ca,Fang:1996xc,Schutte:1996du,Wichmann:2001hv}. In the large-$N$ limit, collective-field methods in loop space~\cite{Jevicki:1980zq,Jevicki:1982jj,Jevicki:1983wu} and coherent-state variational methods~\cite{Brown:1985yn,Dickens:1988re,Yaffe:2026ouz} have also been developed.
The Hamiltonian formulation also provides the foundation
for tensor-network and quantum-simulation approaches to
lattice gauge theories, see \emph{e.g.}~\cite{Banuls:2019bmf, Bauer:2022hpo, Magnifico:2024eiy} for reviews.
Despite these advances, obtaining nonperturbative results
with rigorous error control remains a major challenge.
For instance, while the variational principle naturally
provides upper bounds on the ground-state energy density,
it generally offers no direct measure of how close these
bounds are to the exact value.
Establishing comparably tight lower bounds is therefore
highly desirable, yet considerably more difficult.
The bootstrap approach offers a systematic framework for
deriving both upper and lower bounds directly from
exact identities and positivity constraints.
A natural question is whether such an approach can be
efficiently applied to Hamiltonian lattice gauge theories with
continuous gauge groups, directly in the infinite-volume
limit.

In the Hamiltonian setting, modern positivity bootstrap
methods were pioneered in the study of quantum mechanics and matrix quantum mechanics~\cite{Han:2020bkb}. Subsequent studies include a wide range of quantum
mechanical systems~\cite{Berenstein:2021dyf,Bhattacharya:2021btd,Berenstein:2021loy,
Aikawa:2021eai,Aikawa:2021qbl,Berenstein:2022unr,
Lawrence:2024mnj, Lawrence:2025wyl} and matrix quantum mechanics~\cite{Lin:2023owt,Lin:2024vvg,Cho:2024kxn, Lin:2025srf,Laliberte:2025xvk}. 
Recent developments include a collective bootstrap
formulation in loop space~\cite{Liu:2026ymr} and rigorous bounds on continuous-time Euclidean two-point functions~\cite{Cho:2025vws}.
Related bootstrap formulations and limitations of the
standard positivity constraints have also been explored
in~\cite{Guo:2023gfi,Huang:2025sua,Morita:2026fln}.
Substantial progress has also been made in quantum
spin systems and other many-body problems~\cite{han2020quantummanybodybootstrap,Berenstein:2024ebf,Gao:2024etm,Scheer:2024eyu,Cho:2024owx,
Chadha:2026wzg,Banerjee:2026sbg,Wang:2026acd},
including rigorous upper bounds on spectral gaps~\cite{Nancarrow:2022wdr,Xu:2026qjv}.
Related positivity-based bootstrap methods have also
been developed for random matrix models~\cite{Lin:2020mme,Kazakov:2021lel,Hessam:2021byc,Khalkhali:2024kiv,Li:2025tub,Khalkhali:2025btn}, random tensor models~\cite{Pagliaroli:2026hxv},
and classical lattice spin models~\cite{Cho:2022lcj,Cho:2023ulr}.
Closely related semidefinite relaxations have a long
history in quantum chemistry~
\cite{NakataEtal2001,MazziottiPRL2004},
quantum information theory~
\cite{Acin:2008nje,Pironio:2010eve},
and condensed-matter physics~
\cite{Barthel:2012mqo,Baumgratz:2012tic}.
Recent developments include renormalization-group-assisted
lower bounds on ground-state energies~\cite{Kull:2022wof}
and certified bounds on ground-state and thermal
observables~\cite{Wang:2023hss,Fawzi:2023fpg}.

Of particular relevance to the present work are recent
applications of SDP to Hamiltonian lattice field theories.\footnote{For other approaches to rigorous energy bounds
in Hamiltonian lattice field theories, see, e.g.,
Refs.~\cite{Beccaria:2004ds,Zin:2026kmk}.}
Rigorous lower bounds on the ground-state energy density
have been studied for lattice scalar field theory~\cite{Lawrence:2021msm}
and for the lattice Thirring model at finite chemical
potential~\cite{Lawrence:2022vsb}. More recently, SDP lower bounds were combined with variational tensor-network upper bounds to obtain two-sided bounds on ground-state properties of finite $\mathbb{Z}_2$ lattice gauge systems~\cite{Vallee:2026zze}.
For continuous gauge groups, however, the infinite-dimensional
local Hilbert space and the nontrivial algebra of gauge-field
operators pose additional challenges.
An important question is whether both upper and lower bounds
can be obtained directly from bootstrap constraints in the
infinite-volume limit.

In this work, we answer this question affirmatively.
We develop a systematic bootstrap framework for
Hamiltonian lattice gauge theories with continuous gauge
groups in general spacetime dimensions, based on the
Kogut--Susskind Hamiltonian.
Our approach works directly on the infinite spatial
lattice, without requiring a truncation of the local
Hilbert space.
It yields both upper and lower bounds on the ground-state
energy density within a unified bootstrap framework,
without recourse to an explicit variational ansatz.
Compared with the Euclidean bootstrap, the Hamiltonian bootstrap has several new features:
\begin{itemize}

\item \emph{Operators.} The fundamental bootstrap variables are expectation
values of loop operators constructed
from both link operators $U_\ell$ and electric-field
operators $E_\ell$.
	Since $E_l$ and $U_l$ do not commute, the ordering of operators matters and the space of loop operators is much larger than the space of Wilson loops.
	We introduce a letter representation and an equivalent graphical representation of loop operators with electric insertions, and define canonical representatives under lattice symmetries, Hermitian conjugation, and cyclicity of the color-trace.
	For SU(2), multi-trace operators are reduced to single-trace ones by an adjugate identity, which generalizes the familiar SU(2) trace identity to operators containing electric fields.

\item \emph{Loop equations.}
	The dynamics enters through the Hamiltonian equations $\bra{\Omega}[H,\mathcal{O}]\ket{\Omega}=0$. They play the role of the Makeenko--Migdal equations and are supplemented by the Gauss-law constraints.
	In addition, the invariance of the vacuum under charge conjugation and time reversal implies important reduction relations, which express every loop operator with an odd number of electric insertions in terms of operators with fewer insertions.
	The independent variables therefore contain only an even number of electric fields.

\item \emph{Positivity conditions.}
	The reflection positivity~\cite{Osterwalder:1977pc, Seiler:1982pw} of the Euclidean theory splits into two conditions in the Hamiltonian formalism: reflection in Euclidean time becomes the positivity of the Hilbert-space norm (Hermitian positivity), while reflections in space give a separate spatial reflection positivity, for which we give a derivation in the Kogut--Susskind formalism.
	Further conditions can be imposed. For the ground-state energy, the ground-state positivity $\bra{\Omega}\mathcal{O}^\dagger[H,\mathcal{O}]\ket{\Omega}\geq 0$ plays a crucial role.
	Moreover, there are sector selection constraints following from the discrete spectrum of the electric field.
	It is essential for the U(1) theory, where the link algebra alone admits inequivalent representations labeled by a parameter $Q\in[0,1)$, and the standard theory with integer electric flux has to be selected.
	
\end{itemize}

The Hamiltonian equations and the Hermitian positivity hold in any energy eigenstate, and by themselves can only bound the energy from below.
It is the ground-state positivity that singles out the vacuum and makes it possible to obtain two-sided bounds.
The same structure gives access to excited states: an improved version of the ground-state positivity gives $\bra{\Omega} {\cal O}^\dagger [H, {\cal O}] \ket{\Omega}  \geq \Delta_1 (\bra{\Omega} {\cal O}^\dagger {\cal O} \ket{\Omega} - |\bra{\Omega} {\cal O} \ket{\Omega}|^2)$, which holds for every $\Delta_1$ that does not exceed the energy gap of the sector created by $\mathcal{O}$, so the largest $\Delta_1$ compatible with the constraints is an upper bound on this gap.
Taking ${\cal O}$ to be gauge-invariant operators give a bound on the mass gap, while choosing ${\cal O}$ to be open Wilson lines gives a bound on the energy of a pair of static charges.

As concrete applications we consider the U(1) and SU(2) theories in $2+1$ dimensions.
The compact U(1) theory is known to confine static charges at all couplings~\cite{Polyakov:1976fu, Gopfert:1981er}, and lattice simulations provide detailed evidence for confinement and a mass gap in the SU($N$) theories~\cite{Teper:1998te, Athenodorou:2016ebg}; these theories are therefore natural testing grounds for a new non-perturbative method.
As a benchmark, we first consider the single-plaquette models, which are exactly solvable in terms of Mathieu functions~\cite{Robson:1980nt, Ligterink:2000ug}.
In this case, with a small set of path operators, the bootstrap accurately reproduces the exact ground-state energy and the lowest excitation energies.
We then turn to YM theories on the infinite square lattice, where our main results are as follows:
\begin{itemize}
\item We obtain rigorous lower and upper bounds on the vacuum energy density over the whole range of couplings considered, see Figures~\ref{fig:U1GroundstateEnergy} and~\ref{fig:su2-plaquette-bounds}.
The bounds show a clear pattern of convergence as the set of operators is enlarged.
The lower bounds are the stronger ones: they lie within about one percent of the available variational and Monte Carlo estimates~\cite{Bender:2020jgr, Hamer:1995zj}, and are consistent with the strong- and weak-coupling expansions~\cite{Hamer:1992ic}.
The upper bounds are tight at strong coupling and weaker at intermediate coupling.
\item We improve the upper bounds at intermediate coupling by a united-coupling constraint, which uses the vacuum at one coupling as a trial state for the Hamiltonian at another coupling and thereby correlates the bootstrap problems at different couplings.
\item We obtain upper bounds on the energy of a pair of static charges on neighboring sites and on the mass gap, see Figures~\ref{fig:u1su2-qqbar}--\ref{fig:mass-gap}, and compare them with the strong- and weak-coupling expansions.
\end{itemize}

All the constraints we impose are necessary conditions that follow from the lattice Hamiltonian.
The bounds are therefore rigorous at any finite truncation, up to the numerical precision of the SDP solver.
The numerical technology developed for the conformal bootstrap~\cite{Simmons-Duffin:2015qma, Landry:2019qug, Rychkov:2023wsd} proves useful in this respect.
The framework is formulated for general SU($N$) and is for general spatial dimensions, although for $N\geq 3$ multi-trace operators have to be included as independent variables, as in the Euclidean case~\cite{Kazakov:2024ool,Guo:2025fii}.

The rest of the paper is organized as follows.
In Section~\ref{sec:setup} we review the Kogut--Susskind Hamiltonian and introduce the loop operators and their representations.
In Section~\ref{sec:bootstrap-strategy} we outline the bootstrap strategy and the physical quantities to be bounded.
The loop equations are discussed in Section~\ref{sec:loop-equations} and the positivity conditions in Section~\ref{sec:positivity-conditions}.
In Section~\ref{sec:single-plaquette} we benchmark the method on the single-plaquette models.
Section~\ref{sec:general-lattice-YM} presents the bounds on the vacuum energy density of the U(1) and SU(2) lattice theories, and Section~\ref{sec:bootstrap-excited-state} the bounds on the static-charge energy and the mass gap.
We conclude in Section~\ref{sec:discussion}.
Several appendices contain technical details or review of known results:
Appendix~\ref{app:su2-odd-e-reduction} contains the details of the odd-$E$ reduction, Appendix~\ref{app:proofRP} a derivation of the spatial reflection positivity, Appendix~\ref{app:strong-weak-expansions} the strong- and weak-coupling expansions used for comparison, and Appendix~\ref{app:single-plaquette-static-charge} the exact static-charge energy of the single-plaquette models.

\section{Hamiltonian and operators}
\label{sec:setup}

In this section, we first review the Hamiltonian of the theory and the fundamental commutation relations, and then we discuss the observables and their representations. Importantly, we introduce the canonical form of the operators. This section is also intended to setup the conventions and notations for the rest of the paper.

\subsection{Kogut--Susskind Hamiltonian}
\label{sec:hamiltonian}

The Hamiltonian formalism for lattice gauge theory was introduced by Kogut and Susskind~\cite{Kogut:1974ag}. Unlike the Euclidean path-integral formalism where the full spacetime is discretized, the Hamiltonian formalism only discretizes the spatial part while time remains continuous. Correspondingly, the elementary fields include both the gauge links and the electric operators:

\begin{itemize}
	\item 
	The link variables $U_l \in SU(N)$ are defined on the oriented links $l$. Links with the orientation opposite to $l$ are denoted by $\bar l$.
	\item 
	The conjugate momentum, the electric-flux operator $E_l$, is defined at the starting vertex of the link $l$, with the flux direction along $l$.
\end{itemize}

\paragraph{Hamiltonian.}
The Kogut--Susskind Hamiltonian consists of an electric (kinetic) part and a magnetic (potential) part:
\begin{equation}
    H = H_E + H_M \,,
\end{equation}
where
\begin{align}
    H_E &= \frac{g^2N^2}{4a} \sum_{l\in \text{links}} \operatorname{tr}(E_l E_l)  = \frac{g^2}{2a} \sum_{l\in \text{links}} E_l^a E_l^a \,, \\
    H_M &= \frac{1}{g^2 a} \sum_{\Box} \textrm{tr}(2\,\mathds{1}_N - W_{\Box} - W_{\Box}^\dagger) \,.
\end{align}
Here, $W_{\Box}=\prod_{i=1}^4 U_{l_i}$ is the ordered product of link variables around a plaquette (the smallest loop on the lattice), $g$ is the gauge coupling, and $a$ is the lattice spacing. 
The electric operators $E_l$ and $E_l^a$ are related by~\eqref{eq:Edefinition} below.
The summations over links and plaquettes are performed with a fixed orientation, i.e., each is counted only once with a specified direction.
Setting the lattice spacing $a=1$ and identifying $\lambda =  g^2N$, the Hamiltonian reads (we follow the convention in \cite{Brown:1985yn}):
\begin{equation}
H = N \left\{ \frac{\lambda}{4} \sum_{l\in\text{links}} \textrm{tr}(E_l^2) + \frac{1}{\lambda} \sum_{\Box} \textrm{tr}(2\,\mathds{1}_N - W_{\Box} - W_{\Box}^\dagger) \right\} \,.
\end{equation}
We give the Hamiltonians of the SU(2) and U(1) theories, which will be discussed in detail in the following sections:
\begin{align}
& H_{\rm SU(2)} = \kappa \sum_{l\in \text{links}} \operatorname{tr}(E_l^2) + \frac{1}{\kappa} \sum_{\Box} \textrm{tr}(2\,\mathds{1}_2 - W_{\Box} - W_{\Box}^\dagger) \,,
\label{eq:SU2-Hamiltonian} \\
&H_{\rm U(1)} = {\kappa \over2} \sum_{l\in \text{links}} E_l^2 + \frac{1}{2\kappa} \sum_{\Box} (2 - W_{\Box} - W_{\Box}^\dagger) \,,
\label{eq:U1-Hamiltonian}
\end{align}
where $\kappa \equiv g^2$.  

\paragraph{Commutation relations.}

In the Hamiltonian formalism, both the link and electric variables are quantum operators in the Hilbert space and satisfy non-trivial commutation relations:
\begin{equation}
[\ep^a_{l_1},U_{l_2}]=T^a U_{l_1}\delta_{l_1 l_2} \,,
\qquad
[\ep^a_{l_1}, \ep^b_{l_2}]=-i\delta_{l_1 l_2}f^{abc}\ep^c_{l_1}\,,
\qquad 
[U_{l_1}, U_{l_2}]=0.
\label{eq:basicComm-1}
\end{equation}
Here $T^a$ are the SU($N$) generators in the fundamental representation, satisfying the Lie algebra and the Fierz identity: 
\begin{equation}
	[T^a, T^b] = i f^{abc} T^c \,, 
	\qquad
	(T^a)_{\al\bt} (T^a)_{\ro\sgm} = \frac{1}{2} \left( \delta_{\al\sgm} \delta_{\ro\bt} - \frac{1}{N} \delta_{\al\bt} \delta_{\ro\sgm} \right) ,
\end{equation}
and the normalization is ${\rm tr}(T^a T^b)={1\over2}\delta^{ab}$. 
For SU(2), we have $T^a = \frac{1}{2}\sigma^a~(a=1,2,3)$, where $\sigma^a$ are the Pauli matrices.

The electric operator $\ep_l$ can be expanded in terms of the generators as:
\begin{equation}
(E_l)_{\alpha \beta}= \frac2N E^a_l (T^a)_{\alpha \beta} \,.
\label{eq:Edefinition}
\end{equation}
In this matrix representation, the commutation relations read:
\begin{align}
    [(E_{l_1})_{\al \bt}, (U_{l_2})_{\ro \sgm}] &= \frac{1}{N} \left( \delta_{\bt \ro} (U_{l_2})_{\al \sgm} - \frac{1}{N} \delta_{\al \bt} (U_{l_2})_{\ro \sgm} \right)\delta_{l_1 l_2} \,, \nonumber \\
    [(E_{l_1})_{\al \bt}, (U_{\bar{l}_2})_{\ro \sgm}] &= -\frac{1}{N} \left( \delta_{\al \sgm} (U_{\bar{l}_2})_{\ro \bt} - \frac{1}{N} \delta_{\al \bt} (U_{\bar{l}_2})_{\ro \sgm} \right) \delta_{l_1l_2}\,, \nonumber \\
    [(E_{l_1})_{\al \bt}, (E_{l_2})_{\ro \sgm}] &= \frac{1}{N} \left( \delta_{\ro \bt} (E_{l_2})_{\al \sgm} - \delta_{\al \sgm} (E_{l_2})_{\rho \bt} \right) \delta_{l_1l_2} \,,
	\label{eq:basicComm-2}
\end{align}
and all link variables commute with each other.
In the following, we will mainly use the matrix representation \eqref{eq:Edefinition} for the electric operator.
We have the following useful relations:
\begin{align}
U_l U_l^\dagger & = \mathds{1}\,, \qquad U_l^\dagger = U_{\bar l} \,,  \qquad E_l  = E_l^\dagger \,, \label{eq:UE-Hermitian}\\
E_{\bar l}&=-U_{\bar l} E_l U_l+ \mathds{1}\left(1-\frac{1}{N^2}\right) .
\label{eq:E-swap} 
\end{align}
The relation \eqref{eq:E-swap} is referred to as the $E$-swap relation; it relates the operator $E_l$ to its reverse $E_{\bar l}$. 

For the U(1) case, where color degrees of freedom are absent, the $E$-swap relation reduces to $E_{\bar l}=-U_{\bar l} E_l U_l+1$, or simply $E_{\bar l}=-E_l$, and the commutation relations simplify to:
\begin{align}
	&[E_{l},U_{l'}]=\delta_{ll'}U_{l'} \,, \qquad
	[E_{l},U_{\bar l'}]=-\delta_{ll'}U_{\bar l'} \,,
	\qquad
	[E_{l},E_{l'}]=[U_{l},U_{l'}]=0 \,.
	\label{eq:U1-commutator}
\end{align}

\subsection{Operators and representations}
\label{subsec:operator}

In the Hamiltonian lattice YM formalism, due to the $E$ variables and the commutation relations, the loop operators are more intricate than in the Euclidean formalism.
In this subsection we discuss how to represent the operators for practical calculations.
We represent operators by ordered lists of letters, together with their corresponding graphic representations.

\subsubsection{Letter and graphic representation}
\label{subsubsec:letter-representation} 

For the general three-dimensional lattice, we use six types of edges \{a,b,c,-a,-b,-c\} 
to represent the Wilson links and \{E(a),E(b),E(c),E(-a),E(-b),E(-c)\} to represent the electric operators. Here ``a, b, c" denote the three spatial directions along the lattice, 
and minus signs flip the direction.  
We denote a gauge-invariant operator by W[...]; for example, W[a,b,-a,-b] represents the plaquette operator ${\rm tr}(U_{l_1} U_{l_2} U_{\bar{l}_3} U_{\bar{l}_4})$ 
and W[E(a),a,b,-a,-b] represents the operator ${\rm tr}(E_{l_1} U_{l_1} U_{l_2} U_{\bar{l}_3} U_{\bar{l}_4})$ .
Some examples and their graphic representations are shown below:
\begin{align}
\text{Pure loops:}\quad&\text{W[a,b,-a,-b]}\ :\ \Wa{midarrow}\ , \quad \text{W[a,a,b,-a,-a,-b]}\ :\ \Wd{midarrow}
\\
\text{$E$ insertions:}\quad&\text{W[E(a),a,b,-a,-b]}\ :\ \WEea{midarrow}\ , \quad \text{W[E(a),E(a),a,b,-a,-b]}\ :\    \WEEb{midarrow}
\\
&\text{W[b,a,-b,E(-a),-a]}\ :\ \adjustbox{valign=c}{\begin{tikzpicture}[scale=0.7]
	\draw[midarrow] (0, 0)--(0, 1);
	\draw (0, 1)--(1, 1)--(1, 0)--(0.05, 0);
	\draw[red,<-, >=Triangle](0.7, 0)--(1, 0);
\end{tikzpicture}}\ ,\quad
\text{W[b,a,-b,E(b),E(a),-a]}\ :\
\adjustbox{valign=c}{\begin{tikzpicture}[scale=0.7]
	\draw[midarrow] (0, 0)--(0, 1);
	\draw (0, 1)--(1, 1)--(1, 0)--(0.05, 0);
	\draw[blue,->, >=Triangle](1, 0)--(1.3, 0);
	\draw[red,->, >=Triangle](1, 0)--(1, 0.3);
\end{tikzpicture}}
\end{align}
where the double-arrow indicates two $E$'s in the same direction. 

It is important that the letters are ordered: this determines not only the \emph{color ordering} of the $U$ and $E$ product, but also the \emph{operator ordering}, the latter is due to the commutation relations \eqref{eq:basicComm-2}. In particular, there is in general no cyclic invariance for a single-trace operator, and it is important to specify the \emph{starting letter} when there are $E$ insertions; for example, the operator W[E(a),a,b,-a,-b] is different from W[a,b,-a,-b,E(a)]. In the graphic representation, we make a small open break to indicate the starting letter; see the above $E$-insertion examples.

Another subtlety is that when there are multiple $E$'s at the same vertex, we need to distinguish their ordering. In the graphic representation, we use the natural color-spectrum ordering, for example, \{red, orange, green, blue\}, where the red $E$ always appears first.

\subsubsection{Canonical operator form}
\label{subsubsec:canonical-form}

Operators with different letter representations may be related by lattice symmetry, cyclic rotation, Hermitian conjugation, and $E$-swap relations. 
Such different representations do not yield independent operator variables.
To eliminate redundant bootstrap variables, it is important to define a canonical representative for each equivalence class.
Before discussing these relations in detail, we emphasize an important distinction between two classes of identities:
\begin{itemize}
	\item Operator-level identities---including unitarity ($U_l U_{\bar l} = \mathds{1}$), cyclic trace shifts (up to commutator terms), the $E$-swap relation, and the U(1) commutativity relations below (as well as the SU(2) adjugate relations in Section~\ref{subsubsec:SU2adjugate})---hold identically on the Hilbert space without referring to any quantum state. They can therefore be applied freely inside arbitrary operator products, commutators, or positivity matrices.
	\item Expectation-value identities---namely lattice symmetries and the Hermitian conjugation relation $\langle \mathcal{O} \rangle = \langle \mathcal{O}^\dagger \rangle$---do not hold at the operator level, but rely on the invariance of the vacuum state $\ket{\Omega}$ (or, more generally, any symmetry-invariant state) under spatial lattice symmetries, charge conjugation, and time reversal. They can only be applied to the expectation value of an operator as a whole.
\end{itemize}
Since the final variables in the bootstrap are operator expectation values, we define the canonical form at the expectation-values level.
We denote the vacuum expectation value of an operator by
\begin{equation}
	\langle {\cal O} \rangle = \langle {\cal O} \rangle_\Omega = \bra{\Omega} {\cal O} \ket{\Omega} \,,
\end{equation}
and write $\langle \cdots \rangle$ explicitly whenever a relation holds only at the expectation-value level.

\paragraph{Lattice symmetry.}
The Hamiltonian we consider has full spatial lattice symmetry. For instance, on a two-dimensional square lattice, the symmetry group is the dihedral group $D_4$.
The expectation value of an operator is invariant under lattice reflections or rotations. For example,
\begin{align}
&\text{W[E(a),a,b,-a,-b]}\ :\ \WEea{midarrow} \xrightarrow{\text{Reflection}} \text{W[E(-a),-a,b,a,-b]}\ :\ \WEear{midarrow}
\\
&\text{W[E(a),a,b,-a,-b]}\ :\ \WEea{midarrow} \xrightarrow{\text{Rotation}} \text{W[E(b),b,-a,-b,a]}\ :\ 
\adjustbox{valign=c}{\begin{tikzpicture}[scale=0.7]
	\draw[midarrow] (1, 0)--(1, 1);
	\draw  (1, 1)--(0, 1)--(0, 0)--(0.95, 0);
	\draw[red,->, >=Triangle](1, 0)--(1, 0.3);
\end{tikzpicture}}
\end{align}
This gives the following relation:
\begin{align}
	\vev{\WEea{midarrow}}=\ 
	\vev{\WEear{midarrow}}=\ 
	\vev{\adjustbox{valign=c}{\begin{tikzpicture}[scale=0.7]
		\draw[midarrow] (1, 0)--(1, 1);
		\draw  (1, 1)--(0, 1)--(0, 0)--(0.95, 0);
		\draw[red,->, >=Triangle](1, 0)--(1, 0.3);
	\end{tikzpicture}}} \,.
\end{align}
In practice, a representative is chosen from each set of operators related by lattice symmetry.

\paragraph{Hermitian conjugation.} The vacuum expectation values of the operators we consider satisfy the Hermitian conjugation relation (we will discuss this in more detail in Section~\ref{subsubsec:reality-condition}):
\begin{equation}
	\langle \mathcal{O}\rangle =\langle \mathcal{O}^\dagger\rangle
\end{equation}
Using \eqref{eq:UE-Hermitian}, the Hermitian conjugate of an operator is obtained by reversing the order of its letters and flipping the link orientations. For example,
W[E(a),a,b,-a,-b]$^\dagger = $W[b,a,-b,-a,E(a)]. The Hermitian conjugation relation gives
\begin{align}
\vev{\WEea{midarrow}} =  \vev{\adjustbox{valign=c}{\begin{tikzpicture}[scale=0.7]
	\draw[midarrow] (0, 0.05)--(0, 1);
	\draw (0, 1)--(1, 1)--(1, 0)--(0, 0);
	\draw[red,->, >=Triangle](0, 0)--(0.3, 0);
\end{tikzpicture}}}	\,.
\end{align}
In practice, one of them is chosen as the representative.

\paragraph{Cyclic operation.}
In the Euclidean lattice theory, loop operators are invariant under cyclic trace rotation. This is different in the Hamiltonian formalism, operators under cyclic rotation are equivalent up to commutator terms from the commutation relations. Consider the following two cyclic rotations:
\begin{align}
&\text{W[E(a),a,b,-a,-b]}\ :\ \WEea{midarrow} \xrightarrow{\text{Cyclic 1}} \text{W[-a,-b,E(a),a,b]}\ :\
\adjustbox{valign=c}{\begin{tikzpicture}[scale=0.7]
	\draw[midarrow] (0, 0)--(1, 0);
	\draw (1, 0)--(1, 0.95);
	\draw  (1, 1)--(0, 1)--(0, 0);
	\draw[red,->, >=Triangle](0, 0)--(0.3, 0);
\end{tikzpicture}}
\\
&\text{W[E(a),a,b,-a,-b]}\ :\ \WEea{midarrow} \xrightarrow{\text{Cyclic 2}} \text{W[a,b,-a,-b,E(a)]}\ :\
\adjustbox{valign=c}{\begin{tikzpicture}[scale=0.7]
	\draw[midarrow] (0, 0)--(1, 0);
	\draw (1, 0)--(1, 1)--(0, 1)--(0, 0.05);
	\draw[red,->, >=Triangle](0, 0.05)--(0.3, 0.05);
\end{tikzpicture}}
\end{align}
Cyclic 1 gives an equivalent operator, but cyclic 2 is only equivalent up to a commutator term:
\begin{align}
{\WEea{midarrow}}={\adjustbox{valign=c}{\begin{tikzpicture}[scale=0.7]
	\draw[midarrow] (0, 0)--(1, 0);
	\draw (1, 0)--(1, 0.95);
	\draw  (1, 1)--(0, 1)--(0, 0);
	\draw[red,->, >=Triangle](0, 0)--(0.3, 0);
\end{tikzpicture}}}
={\adjustbox{valign=c}{\begin{tikzpicture}[scale=0.7]
	\draw[midarrow] (0, 0)--(1, 0);
	\draw (1, 0)--(1, 1)--(0, 1)--(0, 0.05);
	\draw[red,->, >=Triangle](0, 0.05)--(0.3, 0.05);
\end{tikzpicture}}}+(1-\frac{1}{N^2}) \, {\Wa{midarrow}} \,.
\end{align}
Here, E(a) moves to the right of the link so one needs to take into account an extra term from the commutation relation $[E_l,U_l]$. 

In practice, a canonical cyclic ordering should be chosen. For example, for single-$E$ insertion operators, one can choose the canonical ordering where $E$ is the first letter. Note that the differences between different orderings are commutator terms, which always involve simpler operators, and they can be ignored in determining the canonical form.

\paragraph{$E$-swap relation.} The final relation we consider is the $E$-swap relation \eqref{eq:E-swap}, which flips the direction of the electric flux. Such relations also relate physically equivalent operators and allow us to eliminate redundancies.
One simple example is:
\begin{equation}
	\text{W[b,a,-b,-a,E(a)]}=-\text{W[b,a,-b,E(-a),-a]}+(1-\frac{1}{N^2})\text{W[b,a,-b,-a]} \,,
\end{equation}
or in graphic representation:
\begin{align}
\adjustbox{valign=c}{\begin{tikzpicture}[scale=0.7]
	\draw[midarrow] (0, 0.05)--(0, 1);
	\draw (0, 1)--(1, 1)--(1, 0)--(0, 0);
	\draw[red,->, >=Triangle](0, 0)--(0.3, 0);
\end{tikzpicture}}
=-\ \adjustbox{valign=c}{\begin{tikzpicture}[scale=0.7]
	\draw[midarrow] (0, 0.05)--(0, 1);
	\draw (0, 1)--(1, 1)--(1, 0)--(0, 0);
	\draw[red,->, >=Triangle](1, 0)--(0.7, 0);
\end{tikzpicture}}
\ +\left(1-\frac{1}{N^2} \right)\ \adjustbox{valign=c}{\begin{tikzpicture}[scale=0.7]
	\draw[midarrow] (0, 0)--(0, 1);
	\draw (0, 1)--(1, 1)--(1, 0)--(0, 0);
\end{tikzpicture}}\ .
\end{align}
In practice, we choose one of them as the representative.

To summarize, we define the canonical operators as the representatives of operators related by lattice symmetry, Hermitian conjugation, cyclic rotation, and $E$-swap relations.
This largely removes the redundancy among the operators. 
There are other important relations that are not yet considered here, including the dynamical Hamiltonian relations, Gauss-law relations, and the odd-$E$ reduction relations, which will be discussed in Section~\ref{sec:loop-equations}.

\paragraph{Special relations for U(1) theory.}
There are further special relations in the abelian U(1) case, since the color structure is trivial. First, since all $E$ operators commute with one another, for a product of consecutive $E$'s, a canonical ordering can be chosen for the sequence. Second, for a sequence of pure-link subloops, the order of the subloops is irrelevant, so a canonical ordering can also be chosen for the sequence.

\subsubsection{Charge conjugation, time reversal and reality condition}
\label{subsubsec:reality-condition}

Lattice YM theory has two important symmetries: charge conjugation and time-reversal symmetries.
On the pure YM theory, the charge conjugation $\cal C$ and time reversal $\cal T$ operations act identically on the elementary link and electric-field operators (see \cite{Dickens:1988re}):
\begin{equation}
	\mathcal{G} (E_l)_{\alpha\beta} \mathcal{G}^{-1} = -(E_l)_{\beta\alpha}, \qquad
	\mathcal{G} (U_l)_{\alpha\beta} \mathcal{G}^{-1} = (U_{\bar{l}})_{\beta\alpha}=(U^\dagger_l)_{\beta\alpha} \,,
  \qquad \mathcal G=\mathcal C,\mathcal T\,.
	\label{EUchargeconj}
\end{equation}

Consider the ground state $\ket{\Omega}$ that is invariant under
$\mathcal C$ and $\mathcal T$:
\begin{equation}
	\mathcal{C}\ket{\Omega}=
	\mathcal{T}\ket{\Omega}=\ket{\Omega} \,.
\end{equation}
Since $\mathcal T$ is antiunitary, it complex conjugates inner
products. Applying this property to $\ket{\Omega}$ and
$\mathcal O\ket{\Omega}$ gives
\begin{align}
	\bra{\Omega}{\mathcal O} \ket{\Omega}^* 
	= \bra{\mathcal{T}\Omega}\mathcal{T}(\mathcal{O}\Omega)\rangle 
	= \bra{\Omega}{\mathcal{T}\mathcal{O}\mathcal{T}^{-1}} \ket{\Omega} .
\end{align}
On the other hand, charge conjugation is unitary, so ground-state invariance gives
\begin{align}
	\bra{\Omega}{\mathcal{O}}\ket{\Omega}=\bra{\Omega}{\mathcal{COC}^{-1}} \ket{\Omega} \,.
\end{align}
Since the two transformations coincide for loop operators consisting of $U$ and $E$ variables with real coefficients, we obtain the reality condition:
\begin{equation}
\bra{\Omega}{\mathcal{O}} \ket{\Omega}^*  = \bra{\Omega}{\mathcal{O}} \ket{\Omega} \,.
\end{equation}
Since $\bra{\Omega}{\mathcal O^\dagger} \ket{\Omega}=\bra{\Omega}{\mathcal O} \ket{\Omega}^*$,
the reality condition can equivalently be written as
\begin{equation}
  \bra{\Omega}{\mathcal O} \ket{\Omega}=\bra{\Omega}{\mathcal O^\dagger} \ket{\Omega}\,,
\end{equation}
where the Hermitian conjugation of $U_l$ and $E_l$ is defined in \eqref{eq:UE-Hermitian}, for example:
\begin{equation}
	\big({\rm tr}(E_{l_1} U_{l_1} U_{l_2} U_{l_3} U_{l_4})\big)^\dagger = {\rm tr}(U_{l_4}^\dagger U_{l_3}^\dagger U_{l_2}^\dagger U_{l_1}^\dagger E_{l_1}^\dagger) = {\rm tr}(U_{\bar l_4} U_{\bar l_3} U_{\bar l_2} U_{\bar l_1} E_{l_1}) \,.
\end{equation}
This relates the expectation value of a loop operator
to that of its Hermitian conjugate.

We would like to point out that charge conjugation~\eqref{EUchargeconj} is closely related to Hermitian conjugation, but there is a crucial difference: unlike Hermitian conjugation, charge conjugation does not change the operator ordering:
\begin{equation}
\mathcal{C} A_1 A_2 \mathcal{C}^{-1} = (\mathcal{C} A_1 \mathcal{C}^{-1}) (\mathcal{C} A_2 \mathcal{C}^{-1}) \,,
\end{equation}
where $A_i$ can be $E$ or $U$. In contrast, Hermitian conjugation reverses the operator ordering:
\begin{equation}
(A_1 A_2)^\dagger = A_2^\dagger \,A_1^\dagger \,.
\end{equation}
Concretely, for the product of $E_l$ and $U_l$, Hermitian conjugation gives
\begin{align}
	& ((E_l)_{\alpha\beta} (U_l)_{\beta\gamma})^\dagger = (U_l^\dagger E_l^\dagger)_{\gamma\alpha} = (U_{\bar l} E_l)_{\gamma\alpha} \,,
\end{align}
where the repeated index $\beta$ is summed. On the other hand, charge conjugation gives
\begin{align}\label{eq:chargeconj-ex1}
	{\cal C}((E_l)_{\alpha\beta} (U_l)_{\beta\gamma}) {\cal C}^{-1} & = ({\cal C}(E_l)_{\alpha\beta} {\cal C}^{-1}) ({\cal C}(U_l)_{\beta\gamma} {\cal C}^{-1}) \\
	& = - (E_l)_{\beta\alpha} \, (U_{\bar l})_{\gamma\beta}
	= - (U_{\bar l} E_l)_{\gamma\alpha} + \Big(1-{1\over N^2}\Big) (U_{\bar l})_{\gamma\alpha} \,, \nonumber
\end{align}
Note that the difference is not just the sign, but also the operator ordering. 
In the last equation, we commute the $E_l$ and $U_{\bar l}$ operators, which results in an extra commutator term.

As we will see in Section~\ref{subsec:odd-e-reduction}, combining charge conjugation and the reality property provides a powerful reduction formula for operators with an odd number of $E$ insertions.

\subsubsection{Adjugate relation for SU(2)}
\label{subsubsec:SU2adjugate}

In the Euclidean case, we have used the following trace relation:
\begin{equation}\label{eq:SU2rel1}
{\rm tr}(A) {\rm tr}(B) = {\rm tr}(AB) + {\rm tr}(A B^\dagger) = {\rm tr}(AB) + {\rm tr}(A^\dagger B) \,, \qquad \forall  \, A, B \in SU(2) \,.
\end{equation}
The $SU(2)$ reduction formula applies to pure-link operators, since all $U_l$ commute with each other.
However, when the operators contain electric-field insertions, the above relation does not hold, since $E=E^aT^a\in\mathfrak{su}(2)$ is not an element of $SU(2)$. The non-commutativity of $E_l$ and $U_l$ further makes the relation more complicated.

A more appropriate way is to introduce ``adjugation":
\begin{equation}
M = \begin{pmatrix}
	a & b \\
	c & d
\end{pmatrix}
\quad \Rightarrow \quad
{\rm adj}(M) = \begin{pmatrix}
	d & -b \\
	-c & a
\end{pmatrix} .
\end{equation}
For \emph{arbitrary} \(2\times2\) matrices \(A,B\), one has
\begin{equation}
        {\rm tr}(A){\rm tr}(B)
        =
        {\rm tr}(AB)+{\rm tr}\!\left({\rm adj}(A)B\right) ,
        \label{eq:adj_identity1}
\end{equation}
or more generally
\begin{equation}
        {\rm tr}(A) \mathbf{1}
        =
        A+{\rm adj}(A) \,.
        \label{eq:adj_identity2}
\end{equation}

Using the fact that $U_l \in SU(2)$ and $E_l$ is traceless, we have the adjugation relations:
\begin{equation}
	\big({\rm adj}(U_l)\big)_{\alpha\beta} = (U_{\bar l})_{\alpha\beta}= (U^\dagger_l)_{\alpha\beta} \,, \qquad 
	\big({\rm adj}(E_l)\big)_{\alpha\beta} = -(E_l)_{\alpha\beta} \,,
\end{equation}
It is easy to see that for a pure-link product $A$, ${\rm adj}(A)=A^\dagger$, so the relation \eqref{eq:SU2rel1} follows from the adjugate relation \eqref{eq:adj_identity1}.

Adjugation acting on the product of two matrices with \emph{commuting} operator entries has the property:
\begin{equation}
{\rm adj}(M_1 M_2)={\rm adj}(M_2){\rm adj}(M_1) \,, \qquad [(M_1)_{\alpha\beta}, (M_2)_{\rho\sigma}]=0\,.
\end{equation}
For matrices with non-commuting operator entries, $\big[(M_1)_{\alpha\beta}, (M_2)_{\rho\sigma}\big] \neq 0$, 
\begin{equation}
	\big({\rm adj}(M_1 M_2)\big)_{\alpha\gamma}=\big({\rm adj}(M_1)\big)_{\beta\gamma} \big({\rm adj}(M_2)\big)_{\alpha\beta} \,.
\end{equation}
For example, a computation similar to \eqref{eq:chargeconj-ex1} gives
\begin{equation}
	{\rm adj}(E_l U_l)= - U_{\bar l} E_l + \frac34 U_{\bar l}\,,
\end{equation}
where the last term is the commutator term, and here $N=2$.

Taking into account this non-trivial operator ordering, we can use \eqref{eq:adj_identity1} to reduce any double-trace loop operator to single-trace operators in SU(2) theory.
A particularly simple case is when one of the traces contains only pure links, where one directly has
\begin{equation}
	{\rm tr}(\Phi){\rm tr}({\cal O})
	=
	{\rm tr}(\Phi{\cal O})+{\rm tr}(\Phi^\dagger {\cal O}) ,
	\qquad \textrm{$\Phi$ is pure-link, and $\cal O$ is arbitrary} \,.
	\label{eq:adj_identity3}
\end{equation}

The above property will be used to simplify the Hamiltonian equations in Section~\ref{subsec:hamiltonian-equations} and also to derive odd $E$ reduction relations in Section~\ref{subsec:odd-e-reduction}.

\section{Bootstrap strategy and physical targets}
\label{sec:bootstrap-strategy}

Our bootstrap framework follows closely the Euclidean lattice YM bootstrap \cite{Anderson:2016rcw,Kazakov:2024ool,Guo:2025fii}, combined with ideas from the Hamiltonian quantum bootstrap \cite{Han:2020bkb}. The key idea is to apply physical conditions to construct positivity matrices. In lattice YM theory, the matrix elements are the vacuum expectation values of gauge-invariant loop operators. Moreover, the operators are constrained by loop equations. Combining these constraints, the problem is reduced to a semidefinite programming (SDP) problem. Solving the SDP problem gives the lower and upper bounds on target physical quantities, such as the ground-state energy density.

The strategy can be schematically summarized as:
$$
\begin{matrix}
\begin{tabular}{| c |}
\hline  Positivity conditions: $M \succeq 0$  \\ \hline
\end{tabular}
\\  \\
\begin{tabular}{| c |}
\hline  Loop equations: $\sum_i c_i M_{ij} = b_j$  \\ \hline
\end{tabular}
 \end{matrix}
 \Bigg\} \quad
 \xLongrightarrow[\mbox{}]{\mbox{SDP}}
 \quad
\begin{tabular}{| c |}
\hline Lower/Upper bounds of \\ spectrum or correlators \\ \hline
\end{tabular}
$$

 \subsection*{Ground-state energy density}

 A fundamental physical quantity that we will compute using bootstrap method is the ground-state energy density. For 2+1-dimensional theories, the energy density is given by the total energy divided by the number of plaquettes:
 \begin{equation}
	 e_0 \equiv \frac{\bra{\Omega} H \ket{\Omega}}{N_{\text{plaq}}} \,.
 \end{equation}
 For 2+1-dimensional SU(2) and U(1) theories, the ground-state energy densities read:
 \begin{align}
 & e_{0,\rm SU(2)} = 2\kappa \langle\textrm{tr}(E_l^2)\rangle + \frac{2}{\kappa} ({2} - \langle \textrm{tr}W_{\Box}\rangle) \,,
 \label{eq:SU2-ground-energy} \\
 &e_{0,\rm U(1)} = {\kappa} \langle E_l^2 \rangle + \frac{1}{\kappa} (1 - \langle W_{\Box}\rangle) \,.
 \label{eq:U1-ground-energy}
 \end{align}
 Note that each plaquette contains two links on average, which gives an extra factor 2 in the electric $\langle H_E \rangle$ part.
 We will apply bootstrap to obtain lower and upper bounds for the ground-state energy in Section~\ref{sec:single-plaquette} and
Section~\ref{sec:general-lattice-YM}.

\subsection*{Mass gap and static-charge potential}

The bootstrap method can also be used to obtain a rigorous upper bound on the energy gap to the first excited state~\cite{Nancarrow:2022wdr,Lin:2025srf,Xu:2026qjv}.
Consider the following vacuum expectation value of the commutator of $H$ and an arbitrary gauge-invariant operator ${\cal O}$:
\begin{equation}\label{eq:OdaggerHO-expansion}
\bra{\Omega} {\cal O}^\dagger [H, {\cal O}] \ket{\Omega} = \sum_{i=0}^\infty \bra{\Omega} {\cal O}^\dagger \ket{\psi_i} \bra{\psi_i} [H, {\cal O}] \ket{\Omega} = \sum_{i=0}^\infty (E_i-E_0) \bra{\Omega} {\cal O}^\dagger \ket{\psi_i} \bra{\psi_i} {\cal O} \ket{\Omega} \,,
\end{equation}
where we have inserted a complete set of eigenstates $\{ \ket{\psi_i} \}$ with $H\ket{\psi_i}=E_i\ket{\psi_i}$, and $\ket{\psi_0}=\ket{\Omega}$ is the ground state. 

Defining $\Delta_1 = E_1-E_0$ as the energy gap between the first excited state and the ground state, we have
\begin{equation}\label{eq:Delta1-rel0}
	\bra{\Omega} {\cal O}^\dagger [H, {\cal O}] \ket{\Omega}  \geq \Delta_1 (\bra{\Omega} {\cal O}^\dagger {\cal O} \ket{\Omega} - |\bra{\Omega} {\cal O} \ket{\Omega}|^2) \,.
\end{equation}
Therefore, we can compute the upper bound for the energy gap $\Delta_1$ as:
\begin{equation}\label{eq:Delta1-upper-bound}
	\Delta_1 \leq \frac{\bra{\Omega} {\cal O}^\dagger [H, {\cal O}] \ket{\Omega}}{\bra{\Omega} {\cal O}^\dagger {\cal O} \ket{\Omega} - |\bra{\Omega} {\cal O} \ket{\Omega}|^2} \,.
\end{equation}
When ${\cal O}$ is a gauge-invariant operator, all $\ket{\psi_i}$ are gauge-singlet states, and the energy gap $\Delta_1$ corresponds to a glueball excitation, which gives the mass gap $\Delta_{\rm massgap}$.

We can choose the operator ${\cal O}$ to be an open Wilson-line operator $P$; the simplest example is a single link $U_l$.  The Wilson-line operator $(P)_{\alpha\beta}$ carries color indices (since no color trace is taken) and is not gauge invariant. After replacing ${\cal O}$ with $P$ in \eqref{eq:OdaggerHO-expansion}, the inserted complete set of states includes gauge non-singlet states in order to have non-zero matrix elements $\bra{\psi_i} P \ket{\Omega}$. 
The energy gap in this case is not a glueball state, but a non-singlet state; physically, it corresponds to static charge-anticharge (such as quark-antiquark) potential between the endpoints of the Wilson line. Since $P$ is not gauge invariant, one has $\bra{\Omega} P \ket{\Omega}=0$ by Elitzur's theorem \cite{Elitzur:1975im}.\footnote{We assume that the two ends of $P$ are at different spatial locations, say $P_{\alpha\beta}(x\rightarrow y)$ with  $x\neq y$. For the path $P_{\alpha\beta}(x\rightarrow x)$, Elitzur's theorem does not apply. For U(1) this is clearly true. For SU(N) case, one can decompose $P_{\alpha\beta} = {1\over N} {\rm tr}(P) \delta_{\alpha\beta} + (P_{\alpha\beta}- {1\over N} {\rm tr}(P) \delta_{\alpha\beta})$, where the first term is gauge-invariant and only the second traceless part has zero vacuum expectation value, so $\bra{\Omega} P_{\alpha\beta} \ket{\Omega}= {1\over N}\bra{\Omega} {\rm tr}(P) \ket{\Omega} \delta_{\alpha\beta}$. }
Thus, \eqref{eq:Delta1-upper-bound} simplifies as
\begin{equation}\label{eq:Delta1-upper-bound-open}
	\Delta_{q \bar q} \leq \frac{\bra{\Omega} {\rm tr}(P^\dagger [H, P]) \ket{\Omega}}{\bra{\Omega} {\rm tr}(P^\dagger P) \ket{\Omega}} \,.
\end{equation}
All the quantities on the right-hand side are vacuum expectation values of gauge-invariant operators, which can be computed using the bootstrap method.
See also~\cite{Koonin:1986cv} for a related discussion of \eqref{eq:Delta1-upper-bound-open} in the U(1) lattice gauge theory.
We will bootstrap the upper bounds for these quantities in Section~\ref{sec:bootstrap-excited-state}.

\section{Loop equations}
\label{sec:loop-equations}

Even after choosing the canonical form, loop variables in the positivity matrices are not all independent but satisfy certain relations, including the Hamiltonian equations, the Gauss-law equations and the odd-$E$ reduction relations. For convenience, we will refer to all of them as loop equations. Constructing these equations as completely as possible is crucial for the bootstrap method to reduce the number of independent variables, thus improving the precision of the bootstrap results. Moreover, it is through the Hamiltonian equations that the dynamical information of the theory, such as the Hamiltonian structure and the coupling constant, enters the bootstrap method. In this section, we discuss the above three types of loop equations.

\subsection{Hamiltonian  equations and Gauss law}
\label{subsec:hamiltonian-equations}

In this subsection we consider the Hamiltonian equations and the Gauss-law equations.

\paragraph{Hamiltonian loop equation.}

For any eigenstate $\ket{\psi_i}$ of $H\ket{\psi_i} = E_i \ket{\psi_i}$, the two terms in the expectation value of the commutator $[{H}, {\mathcal{O}}]$ cancel, giving
\begin{equation}
\bra{\psi_i}[{H}, {\mathcal{O}}] \ket{\psi_i} = 0.
\end{equation}
Applying this equation to the ground state $\ket{\Omega}$ gives
\begin{equation}\label{eq:HamiltonianLoopEquation}
\boxed{
	\bra{\Omega}[{H}, {\mathcal{O}}] \ket{\Omega} = 0.
}
\end{equation}

For a loop operator $\cal O$ that is built from $U$ and $E$ operators, we can expand $[{H}, {\mathcal{O}}]$ using the elementary commutators $[H,U_l]$ and $[H,E_l]$, and the Leibniz rule.
These elementary commutators can be represented graphically as follows
\begin{align}
	\Big[H,\raisebox{1ex}{\adjustbox{valign=t}{\begin{tikzpicture}[scale=0.7]
	\draw[midarrow] (0,0) -- (1,0) node[midway, above, font=\scriptsize] {$l$};
    \draw [fill=white,draw=black] (0, 0) circle (0.05);
	\draw [fill=white, draw=black] (1, 0) circle (0.05);
	\end{tikzpicture}}}\Big]
&=\frac{\lambda}{4}\left\{
	2\,
	\raisebox{1ex}{\adjustbox{valign=t}{\begin{tikzpicture}[scale=0.7]
	\draw[midarrow] (0,0) -- (1,0) node[midway, above, font=\scriptsize] {$l$};
	\draw[red,->, >=Triangle] (0,0) -- (0.3,0);
    \draw [fill=white,draw=black] (0, 0) circle (0.05);
	\draw [fill=white, draw=black] (1, 0) circle (0.05);
	\end{tikzpicture}}}
	-(1-\frac{1}{N^2})
	\raisebox{1ex}{\adjustbox{valign=t}{\begin{tikzpicture}[scale=0.7]
	\draw[midarrow] (0,0) -- (1,0) node[midway, above, font=\scriptsize] {$l$};
    \draw [fill=white,draw=black] (0, 0) circle (0.05);
	\draw [fill=white, draw=black] (1,  0) circle (0.05);
	\end{tikzpicture}}}
 \right\},\\
 \Big[
 H, \ \raisebox{1ex}{\adjustbox{valign=t}{\begin{tikzpicture}[scale=0.7]
	\draw[red,->, >=Triangle] (0,0) -- (0.4,0) node[midway, above, font=\scriptsize,black] {$l$};
    \draw [fill=white,draw=black] (0, 0) circle (0.05);
	\end{tikzpicture}}} \ 
\Big]
	&=\frac{1}{\lambda}\sum_{\square}\left\{
	\adjustbox{valign=c}{\begin{tikzpicture}[scale=0.7]
	\draw [midarrow] (0, 0)--(1, 0) node[midway, above, font=\scriptsize] {$l$};
	\draw (1, 0)--(1, 1)--(0, 1)--(0, 0.2);
	\draw [fill=white,draw=black] (0, 0) circle (0.05);
	\draw [fill=white,draw=black] (0, 0.2) circle (0.05);
	\end{tikzpicture}}
	-
	\adjustbox{valign=c}{\begin{tikzpicture}[scale=0.7]
	\draw [midreversearrow] (0, 0)--(1, 0) node[midway, above, font=\scriptsize] {$\bar{l}$};
	\draw (1, 0)--(1, 1)--(0, 1)--(0, 0.2);
	\draw [fill=white,draw=black] (0, 0) circle (0.05);
	\draw [fill=white,draw=black] (0, 0.2) circle (0.05);
	\end{tikzpicture}}
	-\frac{1}{N}
	\adjustbox{valign=c}{\begin{tikzpicture}[scale=0.7]
	\draw [midarrow] (0.1, 0)--(1.1, 0) node[midway, above, font=\scriptsize] {$l$};
	\draw (1.1, 0)--(1.1, 1)--(0.1, 1)--(0.1, 0);
	\draw [fill=white,draw=black] (0, 0) circle (0.05);
	\draw [fill=white,draw=black] (0, 0.2) circle (0.05);
	\end{tikzpicture}}
	+\frac{1}{N}
	\adjustbox{valign=c}{\begin{tikzpicture}[scale=0.7]
	\draw [midreversearrow] (0.1, 0)--(1.1, 0) node[midway, above, font=\scriptsize] {$\bar{l}$};
	\draw (1.1, 0)--(1.1, 1)--(0.1, 1)--(0.1, 0);
	\draw [fill=white,draw=black] (0, 0) circle (0.05);
	\draw [fill=white,draw=black] (0, 0.2) circle (0.05);
	\end{tikzpicture}}
	\right\}.
	\label{eq:hameq-basic}
\end{align}
Here, the summation over $\square$ is performed over all plaquettes that contain the link $l$.
We note that $[H, U_l]$ produces a term with an insertion of an electric field $E_l$,
whereas $[H, E_l]$ generates plaquette terms that contain the link $l$.

A simple example for a plaquette (in (2+1)D SU($N$) theory) is
\begin{align}\label{eq:hameq-plaq}
	\Wa{midarrow} \ \to \ \Big\langle \WEea{midarrow} + \WEeb{midarrow} + \WEec{midarrow} + \WEed{midarrow} - 2\left(1-\frac{1}{N^2}\right)\,\Wa{midarrow} \Big\rangle = 0.
\end{align}
Another example is
\begin{align}
	& \WEea{midarrow} \ \to \ \Big\langle \frac{\lambda}{2} \left[ \, \WEEb{midarrow} + \WEEc{midarrow} + \WEEd{midarrow} + \WEEe{midarrow}  - 2\left(1-\frac{1}{N^2}\right)\,\WEea{midarrow}\right]\\
	& +\frac{1}{\lambda} \Bigg( \Wb{midarrow} - \mathds{1} + \We{midarrow} - \Wd{midarrow} 
	 - {1\over N} \Big(\,  \Wh{midarrow}{midarrow} -  \Wh{midarrow}{midreversearrow}  +  \Wa{midarrow}\,\Wa{midreversearrow} -  \Wa{midarrow}\,\Wa{midarrow} \, \Big) \Bigg)
	 \Big\rangle =0. \notag
\end{align}
We can see that non-trivial coupling dependence enters this equation.
Notice that $[H, U_l]$ increases the number of $E$ insertions by one, while $[H, E_l]$ decreases it by one but adding a new plaquette. 

\paragraph{U(1) case.}
Since there are no color indices in the U(1) theory, the elementary commutators simplify to:
\begin{align}
	\Big[H,\raisebox{1ex}{\adjustbox{valign=t}{\begin{tikzpicture}[scale=0.7]
	\draw[midarrow] (0,0) -- (1,0) node[midway, above, font=\scriptsize] {$l$};
    \draw [fill=white,draw=black] (0, 0) circle (0.05);
	\draw [fill=white, draw=black] (1, 0) circle (0.05);
	\end{tikzpicture}}}\Big]
= \kappa \left\{
	\raisebox{1ex}{\adjustbox{valign=t}{\begin{tikzpicture}[scale=0.7]
	\draw[midarrow] (0,0) -- (1,0) node[midway, above, font=\scriptsize] {$l$};
	\draw[red,->, >=Triangle] (0,0) -- (0.3,0);
    \draw [fill=white,draw=black] (0, 0) circle (0.05);
	\draw [fill=white, draw=black] (1, 0) circle (0.05);
	\end{tikzpicture}}}
	-\frac12
	\raisebox{1ex}{\adjustbox{valign=t}{\begin{tikzpicture}[scale=0.7]
	\draw[midarrow] (0,0) -- (1,0) node[midway, above, font=\scriptsize] {$l$};
    \draw [fill=white,draw=black] (0, 0) circle (0.05);
	\draw [fill=white, draw=black] (1,  0) circle (0.05);
	\end{tikzpicture}}}
 \right\},
 \qquad
 \Big[
 H, \ \raisebox{1ex}{\adjustbox{valign=t}{\begin{tikzpicture}[scale=0.7]
	\draw[red,->, >=Triangle] (0,0) -- (0.4,0) node[midway, above, font=\scriptsize,black] {$l$};
    \draw [fill=white,draw=black] (0, 0) circle (0.05);
	\end{tikzpicture}}} \ 
\Big]
	=\frac{1}{2\kappa}\sum_{\square}\left\{
	\adjustbox{valign=c}{\begin{tikzpicture}[scale=0.7]
	\draw [midarrow] (0, 0)--(1, 0) node[midway, above, font=\scriptsize] {$l$};
	\draw (1, 0)--(1, 1)--(0, 1)--(0, 0.2);
	\draw [fill=white,draw=black] (0, 0) circle (0.05);
	\draw [fill=white,draw=black] (0, 0.2) circle (0.05);
	\end{tikzpicture}}
	-
	\adjustbox{valign=c}{\begin{tikzpicture}[scale=0.7]
	\draw [midreversearrow] (0, 0)--(1, 0) node[midway, above, font=\scriptsize] {$\bar{l}$};
	\draw (1, 0)--(1, 1)--(0, 1)--(0, 0.2);
	\draw [fill=white,draw=black] (0, 0) circle (0.05);
	\draw [fill=white,draw=black] (0, 0.2) circle (0.05);
	\end{tikzpicture}}
	\right\}.
	\label{eq:hameq-basic-U1}
\end{align}

\paragraph{SU(2) case.}
In the SU(2) theory, as discussed in Section~\ref{subsubsec:SU2adjugate}, the double-trace operators can be reduced to single-trace operators. In particular, here the double-trace terms arise from multiplying by an extra trace of a plaquette, so the reduction is very simple.
The elementary commutators in SU(2) simplify to:
\begin{align}
	\Big[H,\raisebox{1ex}{\adjustbox{valign=t}{\begin{tikzpicture}[scale=0.7]
	\draw[midarrow] (0,0) -- (1,0) node[midway, above, font=\scriptsize] {$l$};
    \draw [fill=white,draw=black] (0, 0) circle (0.05);
	\draw [fill=white, draw=black] (1, 0) circle (0.05);
	\end{tikzpicture}}}\Big]
= \kappa \left\{
	\raisebox{1ex}{\adjustbox{valign=t}{\begin{tikzpicture}[scale=0.7]
	\draw[midarrow] (0,0) -- (1,0) node[midway, above, font=\scriptsize] {$l$};
	\draw[red,->, >=Triangle] (0,0) -- (0.3,0);
    \draw [fill=white,draw=black] (0, 0) circle (0.05);
	\draw [fill=white, draw=black] (1, 0) circle (0.05);
	\end{tikzpicture}}}
	-\frac38
	\raisebox{1ex}{\adjustbox{valign=t}{\begin{tikzpicture}[scale=0.7]
	\draw[midarrow] (0,0) -- (1,0) node[midway, above, font=\scriptsize] {$l$};
    \draw [fill=white,draw=black] (0, 0) circle (0.05);
	\draw [fill=white, draw=black] (1,  0) circle (0.05);
	\end{tikzpicture}}}
 \right\},
 \qquad
 \Big[
 H, \ \raisebox{1ex}{\adjustbox{valign=t}{\begin{tikzpicture}[scale=0.7]
	\draw[red,->, >=Triangle] (0,0) -- (0.4,0) node[midway, above, font=\scriptsize,black] {$l$};
    \draw [fill=white,draw=black] (0, 0) circle (0.05);
	\end{tikzpicture}}} \ 
\Big]
	=\frac{1}{2\kappa}\sum_{\square}\left\{
	\adjustbox{valign=c}{\begin{tikzpicture}[scale=0.7]
	\draw [midarrow] (0, 0)--(1, 0) node[midway, above, font=\scriptsize] {$l$};
	\draw (1, 0)--(1, 1)--(0, 1)--(0, 0.2);
	\draw [fill=white,draw=black] (0, 0) circle (0.05);
	\draw [fill=white,draw=black] (0, 0.2) circle (0.05);
	\end{tikzpicture}}
	-
	\adjustbox{valign=c}{\begin{tikzpicture}[scale=0.7]
	\draw [midreversearrow] (0, 0)--(1, 0) node[midway, above, font=\scriptsize] {$\bar{l}$};
	\draw (1, 0)--(1, 1)--(0, 1)--(0, 0.2);
	\draw [fill=white,draw=black] (0, 0) circle (0.05);
	\draw [fill=white,draw=black] (0, 0.2) circle (0.05);
	\end{tikzpicture}}
	\right\}.
	\label{eq:hameq-basic-SU2}
\end{align}
The above example also simplifies to
\begin{align}
	\WEea{midarrow} \ \xrightarrow{\text{SU(2)}} \ & \Big\langle \kappa \left[ \, \WEEb{midarrow} + \WEEc{midarrow} + \WEEd{midarrow} + \WEEe{midarrow}  - \frac32\,\WEea{midarrow}\right]\\
	& +\frac{1}{2\kappa} \Bigg( \Wb{midarrow} - \mathds{1}_2 + \We{midarrow} - \Wd{midarrow}
	\Bigg) \Big\rangle =0. \notag
\end{align}
One may note that the second line has a similar structure to the Schwinger-Dyson equation (SDE), also known as the Makeenko-Migdal equation in the Euclidean path-integral formalism \cite{Makeenko:1979pb, Migdal:1983qrz}, which contains only pure-link operators.

\paragraph{Gauss law.}
The Gauss-law equation arises from the fact that physical states in pure SU($N$) lattice gauge theory are invariant under gauge transformations at each site $z$:
\begin{equation}
G_z^a\ket{\Psi_\mathrm{phys}}=0 \,, \qquad \forall a=1,\ldots,N^2-1 \,,
\end{equation}
where $G_z^a$ is the generator of the gauge transformation and can be expanded in terms of the electric fields as
\begin{equation}
G_z = G_z^a T^a = \sum_{l\,\mathrm{out\ of}\,z}E_{l,\rm out}
-\sum_{l\,\mathrm{into}\,z}E_{l,\rm in} \,.
\label{eq:U1min-Gauss}
\end{equation}
The Gauss law thus implies that the net color-electric flux at each site $z$ is zero.

For general open-path operator $P$ with both endpoints at site $z$, we have the following equation for the expectation value:
\begin{equation}
\bra{\Psi_\mathrm{phys}}{{\rm tr}(P G_z)}\ket{\Psi_\mathrm{phys}}=0.
\label{eq:U1min-Gauss-moment}
\end{equation}
In particular for the ground state $\ket{\Omega}$, we have
\begin{equation}\label{eq:GaussLoopEquation}
\boxed{
	\bra{\Omega} {\rm tr}(P G_z) \ket{\Omega} = 0.
}
\end{equation}

A simple example is
\begin{align}
	\Big\langle
	\adjustbox{valign=c}{
	\begin{tikzpicture}[scale=0.7]
		\draw [midarrow] (0, 0)--(1, 0);
		\draw (1, 0)--(1, 1)--(0, 1)--(0, 0.05);
		\draw[red,->, >=Triangle](0, 0)--(0.3, 0);
	\end{tikzpicture}}
	+
	\adjustbox{valign=c}{
	\begin{tikzpicture}[scale=0.7]
		\draw [midarrow] (0, 0)--(1, 0);
		\draw (1, 0)--(1, 1)--(0, 1)--(0, 0.05);
		\draw[red,->, >=Triangle](0, 0)--(-0.3, 0);
	\end{tikzpicture}}
	+
	\adjustbox{valign=c}{
	\begin{tikzpicture}[scale=0.7]
		\draw [midarrow] (0, 0)--(1, 0);
		\draw (1, 0)--(1, 1)--(0, 1)--(0, 0.05);
		\draw[red,->, >=Triangle](0, 0)--(0, 0.3);
	\end{tikzpicture}}
    +
	\adjustbox{valign=c}{
	\begin{tikzpicture}[scale=0.7]
		\draw [midarrow] (0, 0)--(1, 0);
		\draw (1, 0)--(1, 1)--(0, 1)--(0, 0.05);
		\draw[red,->, >=Triangle](0, 0)--(0,-0.3);
	\end{tikzpicture}}\, \Big\rangle
     = 0.
\end{align}

Finally, we briefly mention that for pure-link loops, finite-$N$ SU($N$) trace relations (such as~\eqref{eq:SU2rel1} for SU(2)) also induce additional constraints among loop operators~\cite{Kazakov:2024ool,Guo:2025fii}. These trace relations, as well the Hamiltonian equations above, can be generated efficiently by adapting the plaquette-cut and subloop-cut strategies developed in~\cite{Liu:2026cai}.

\subsection{Odd-$E$ reduction relation}
\label{subsec:odd-e-reduction}

Another important class of loop equations is the odd-$E$ reduction relation. As we will see, operators with an odd number of $E$ insertions can be reduced to those with fewer $E$ insertions; consequently, the final independent variables contain only operators with an even number of $E$ insertions.

Before giving a general discussion, let us consider a simple example, 
\begin{equation}\label{eq:oddE-reduction-example}
	\mathcal{W}=\WEea{midarrow} = \operatorname{tr} (E_{l_1}U_{l_1}U_{l_2}U_{l_3}U_{l_4}) \,.
\end{equation}
The reality condition and charge conjugation symmetry  in Section~\ref{subsubsec:reality-condition} imply that
\begin{align}\label{eq:chargeconj-equality}
	\bra{\Omega}{\mathcal{W}}\ket{\Omega}=\bra{\Omega}{\mathcal{C W^\dagger C}^{-1}} \ket{\Omega} \,.
\end{align}
A calculation similar to \eqref{eq:chargeconj-ex1} gives
\begin{align}
	\mathcal{C W^\dagger C}^{-1} = - \mathcal{W} + \left(1-\frac{1}{N^2}\right)\operatorname{tr}(U_{l_1}U_{l_2}U_{l_3}U_{l_4}) \,.
\end{align}
Therefore we have
\begin{equation}
\Big\langle \WEea{midarrow} \Big\rangle = \frac{1}{2}\left(1-\frac{1}{N^2}\right) 
\Big\langle \Wa{midarrow} \Big\rangle \,,
\end{equation}
where we reduce the single-$E$ insertion loop to a pure plaquette.

A similar reduction can be extended to a more general operator ${\cal W}$ by using \eqref{eq:chargeconj-equality}. The technical challenge is to compute $\mathcal{C W^\dagger C}^{-1}$. In principle one can follow the definition of charge conjugation and apply commutation relations iteratively. Below we develop a systematic framework that will be convenient for practical computation.

We first introduce the operation
$Q(\mathcal O)=\mathcal C\mathcal O^\dagger\mathcal C^{-1}$, which satisfies the following properties:
\begin{equation}
	Q((U_l)_{\alpha\beta})=(U_l)_{\alpha\beta} \,,\qquad
	Q((E_l)_{\alpha\beta})=-(E_l)_{\alpha\beta} \,,
	\qquad Q(A_1 A_2)=Q(A_2)Q(A_1) \,.
	\label{eq:SU2odd-Q}
\end{equation}
For the operator $\mathcal{W}$ in \eqref{eq:oddE-reduction-example},
\begin{equation}
	\mathcal{W} = (E_{l_1})_{\alpha_1 \alpha_2} (U_{l_1})_{\alpha_2 \alpha_3} (U_{l_2})_{\alpha_3 \alpha_4} (U_{l_3})_{\alpha_4 \alpha_5} (U_{l_4})_{\alpha_5 \alpha_1} \,,
\end{equation}
we have:
\begin{equation}
	Q(\mathcal{W}) = -(U_{l_4})_{\alpha_5 \alpha_1} (U_{l_3})_{\alpha_4 \alpha_5} (U_{l_2})_{\alpha_3 \alpha_4} (U_{l_1})_{\alpha_2 \alpha_3}
	(E_{l_1})_{\alpha_1 \alpha_2} \,.
\end{equation}

Next we introduce the `operator-reverse' operation ${\cal R}_{\rm op}(\mathcal O)$. Write an operator as
\begin{equation}
 \mathcal O=\operatorname{tr}(X_1\cdots X_m)
 =\sum_{\alpha_1,\ldots,\alpha_m}x_1\cdots x_m,
 \qquad x_r=(X_r)_{\alpha_r \alpha_{r+1}},\quad \alpha_{m+1}=\alpha_1,
 \label{eq:operator-ordering}
\end{equation}
where $X_i$ are $E$ or $U$ variables and $\alpha_r$ are the color indices.
The operator-reverse operation ${\cal R}_{\rm op}(\mathcal O)$ is defined by reversing the operator ordering:
\begin{equation}
	{\cal R}_{\rm op}(\mathcal O)
	=\sum_{\alpha_1,\ldots,\alpha_m}x_m\cdots x_1 \,,
	\label{eq:reverse-operator-ordering}
\end{equation}
where, importantly, the color indices are the same as in \eqref{eq:operator-ordering}.
For instance, for the operator $\mathcal{W}$ in \eqref{eq:oddE-reduction-example}, we have its operator-reverse as:
\begin{equation}
	{\cal R}_{\rm op}(\mathcal{W}) = (U_{l_4})_{\alpha_5 \alpha_1} (U_{l_3})_{\alpha_4 \alpha_5} (U_{l_2})_{\alpha_3 \alpha_4} (U_{l_1})_{\alpha_2 \alpha_3}
	(E_{l_1})_{\alpha_1 \alpha_2} \,.
\end{equation}

Given these two operations, we have the following useful relation for a loop operator containing $k$ electric fields:
\begin{equation}
 Q(\mathcal O)=(-1)^k {\cal R}_{\rm op}(\mathcal O).
 \label{eq:SU2odd-Q-R}
\end{equation}
Since $\langle Q(\mathcal O)\rangle=\langle\mathcal O\rangle$, we have the following relations depending on the parity of $k$:
\begin{equation}
	\boxed{\begin{aligned}
	k\text{ odd}:&\quad
	\langle\mathcal O\rangle
	  =\frac12\langle\mathcal O-{\cal R}_{\rm op}(\mathcal O)\rangle,\\
	k\text{ even}:&\quad
	\langle\mathcal O-{\cal R}_{\rm op}(\mathcal O)\rangle=0.
	\end{aligned}}
	\label{eq:SU2odd-master}
\end{equation}
Note that the operator-reverse operation ${\cal R}_{\rm op}(\mathcal O)$ is equal to the original operator plus terms from commutators:
\begin{align}
{\cal R}_{\rm op}(\mathcal{O}) = \mathcal{O} - \textrm{`commut'} \,,
\end{align}
where `commut' represents commutator terms which contain fewer $E$'s.
Therefore, when $k={n_E(\mathcal{O})}$ is odd, we have
\begin{align}
\expval{\mathcal{O}^\dagger}=\expval{\mathcal{O}} = \frac{\expval{\textrm{`commut'}}}{2} \,.
\end{align}
Therefore, $\mathcal{O}$ with an odd number of $\ep$ insertions can be reduced to those with fewer $E$ insertions, and the final independent variables contain only operators with an even number of $\ep$'s.
For even $k$, the difference $\mathcal{O} - \mathcal{R}_{\rm op}(\mathcal{O})$ consists solely of lower-order commutator terms, so the second line of \eqref{eq:SU2odd-master} yields consistency relations among operators with fewer than $k$ electric fields (which are automatically satisfied once the lower-order odd-$E$ reductions are applied).

How to achieve this reduction is one of the most technical problems in practice. We have developed a systematic way to perform the reduction in both the U(1) and SU(2) cases. We will explain this in more detail in Appendix~\ref{app:su2-odd-e-reduction}. Here we give a brief summary. 
\begin{itemize}
\item In the abelian U(1) case, the reduction is relatively simple, and a closed formula can be obtained. For example, for a single $E$ insertion $W[E_l, \Phi]$, with $\Phi$ a pure-link word, we have
\begin{equation}
	\expval{W[E_l, \Phi]}
	=
	{1\over2}\bigl(n_l(\Phi)-n_{\bar l}(\Phi)\bigr)\expval{W[\Phi]} \,,
	\label{eq:U1singleEreduction-maintext}
\end{equation}
where $n_l(\Phi)$ and $n_{\bar l}(\Phi)$ count the overlapping links of $l$ and $\bar l$ in $\Phi$:
\begin{equation}
	n_l(\Phi)
	=\#\{\text{$l$ in $\Phi$}\},
	\qquad
	n_{\bar l}(\Phi)
	=\#\{\text{$\bar l$ in $\Phi$}\}.
	\label{eq:U1min-link-counts-maintext}
\end{equation}
A similar formula can be obtained for a general operator with multiple $E$ insertions: $\mathcal O=W[E_{l_1}, \Phi_1,\ldots,E_{l_k},\Phi_k]$, where $\Phi_i$ are pure-link words.
In particular, the operator-reverse operation given by \eqref{eq:reverse-operator-ordering} boils down to a simple replacement rule:
\begin{equation}
	{\cal R}_{\rm op}(\mathcal O)
=
\mathcal O \big|_{E_{l_i} \rightarrow (E_{l_i} - \delta_i)} \,,
\label{eq:U1-kE-product-maintext}
\end{equation}
where $\delta_i$ counts the net number of overlapping links:
\begin{equation}
\delta_i
	\equiv
	n_i(\Phi_i\cdots\Phi_k)
	-
	n_i(\Phi_1\cdots\Phi_{i-1}),
\qquad 
n_i(\Phi)
\equiv
n_{l_i}(\Phi)-n_{\bar l_i}(\Phi) .
\label{eq:U1genE-ni-maintext} 
\end{equation}

\item In the non-abelian case, the reduction is more complicated: one needs to take into account both the operator ordering and the color ordering. 
The operator-reverse operation \eqref{eq:reverse-operator-ordering} is much more involved. As discussed in Appendix~\ref{subapp:oddE-non-abelian-cases}, one can decompose this operator into a product of local reversal operations. In the SU(2) case, as indicated by the adjugation property in Section~\ref{subsubsec:SU2adjugate}, all operators can be reduced to single-trace operators, and a convenient dictionary of the commutators can be obtained.
\end{itemize}
We leave the detailed discussion to Appendix~\ref{app:su2-odd-e-reduction}.

\section{Positivity conditions}
\label{sec:positivity-conditions}

For the vacuum expectation values of gauge-invariant loop operators, there are three main types of positivity matrices: Hermitian positivity, ground-state positivity, and reflection positivity, along with additional positivity constraints from the electric spectrum.
In this section, we discuss the construction of these positivity matrices.

\subsection{Hermitian positivity}
\label{subsec:hermitian-positivity}

Hermitian positivity arises from the positivity of the norm in the Hilbert space:
for any state $\ket{\Psi}$ in the Hilbert space, we have
 $\langle \Psi|\Psi \rangle\geq 0$.

Take $\ket{\Psi}=\sum_i c_i \mathcal{O}_i \ket{\Omega}$, where $\mathcal{O}_i$ are operators and $c_i$ are complex numbers. We have
\begin{equation}
\langle \Psi|\Psi \rangle = \sum_{i,j} c_i^* c_j \langle\Omega| \mathcal{O}_i^\dagger \mathcal{O}_j |\Omega\rangle \geq 0 \,, \qquad \forall c_i \in \mathbb{C} \,,
\end{equation}
which implies the matrix of operator inner products must be positive semidefinite:
\begin{equation}
M^H\succeq 0 ,\qquad M^H_{ij} = \langle\Omega| \mathcal{O}_i^\dagger \mathcal{O}_j |\Omega\rangle .
\end{equation}

In practice, the set of operators $\mathcal{O}_i$ can be chosen to be gauge-invariant operators. 
However, it is more convenient to choose $\mathcal{O}_i$ as open-path operators $P_i$ with open color indices, similar to the Euclidean lattice YM formalism \cite{Kazakov:2024ool,Guo:2025fii}. 
We have 
\begin{equation}
	M^H\succeq 0 ,\qquad M^H_{ij} = \langle\Omega| {\rm tr}(P_i^\dagger P_j) |\Omega\rangle .
\end{equation}
One important simplification is that sewing $P_i^\dagger$ and $P_j$ gives a single-trace gauge-invariant operator. The resulting positivity matrices constructed have a simpler structure while still providing sufficient constraints.

As an example, consider the following set of path operators sharing the same endpoints:
\begin{align}
	\{P_i\} = \left\{ \text{W$_P$[\,],\, W$_P$[b,a,-b,-a],\, W$_P$[b,a,-b,-a,E(a)]} \right\} \,,
\end{align}
where we use W$_P$ to denote open path operators.
In the graphic representation, this reads:
\begin{equation}
	\{P_i\} = \left\{\WPa,\ \WPg{midarrow},\ \WPh{midarrow}\right\} \,,
\end{equation}
where $\WPa = \mathbf{1}$ is the identity operator. Their Hermitian-conjugate paths are:
\begin{equation}
    \{P_i^\dagger\} = \left\{\WPa,\ \WPb{midarrow},\ \WPc{midarrow}\right\} \,,
\end{equation}
The Hermitian positivity matrix can be constructed as:

\begin{align}
	{\renewcommand{\arraystretch}{1.5}
	\begin{blockarray}{cccc}
		& \WPa & \WPg{midarrow}& \WPh{midarrow}\\
		\begin{block}{c(ccc)}
			\WPa & \,1 &\Wa{midreversearrow}  & \MHca{midarrow} \\
			 \WPb{midarrow} & \,\Wa{midarrow} & 1 & \ope\, \\
			\WPc{midarrow} & \,\WEea{midarrow}&\ope & \MHcc \\
		\end{block}
	\end{blockarray}}
	\succeq 0 \,,
\end{align}
where the expectation values of matrix elements are assumed.

\subsection{Ground-state positivity}
\label{subsec:ground-state-positivity}

Ground-state positivity arises from the fact that the ground state has the lowest energy $E_0$.
From \eqref{eq:OdaggerHO-expansion}, we have
\begin{equation}
\langle\Omega| \mathcal{O}^\dagger [H, \mathcal{O}] |\Omega\rangle
= \sum_{i=0}^\infty (E_i-E_0) |\bra{\psi_i} {\cal O} \ket{\Omega}|^2 \geq 0.
\end{equation}
As in Hermitian positivity, we can choose ${\cal O}$ to be a linear combination of open-path operators $P_i$, which implies that the ground-state positivity matrix is positive semidefinite:
\begin{equation}\label{eq:M-G-psd}
	M^G\succeq 0,\qquad M^G_{ij} = \langle\Omega| {\rm tr}(P_i^\dagger [H, P_j]) |\Omega\rangle.
\end{equation}

As an example in 2+1 dimensional U(1) theory, we consider the following single-path operator whose endpoints are different:

\begin{equation}
	P = \text{W$_P$[E(a),a]} =
	\adjustbox{valign=c}{\begin{tikzpicture}[scale=0.7]
  		\draw[black,midarrow] (0, 0)--(1, 0);
  		\draw[red,->,>=Triangle] (0, 0)--(0.3, 0);
  		\draw[fill=white,draw=black] (0, 0) circle (0.05);
  		\draw[fill=white,draw=black] (1, 0) circle (0.05);
	\end{tikzpicture}} \,, \qquad
	P^\dagger = \text{W$_P$[-a,E(a)]} = 
	\adjustbox{valign=c}{\begin{tikzpicture}[scale=0.7]
  		\draw[black,midarrow] (1, 0)--(0, 0);
  		\draw[red,->,>=Triangle] (0, 0)--(0.3, 0);
  		\draw[fill=white,draw=black] (0, 0) circle (0.05);
  		\draw[fill=white,draw=black] (1, 0) circle (0.05);
	\end{tikzpicture}} \,.
\end{equation}
The Hamiltonian commutator $[H, P]$ is:
\begin{equation}
	[H, P]=
	\kappa\big(
		-\frac12 \, \adjustbox{valign=c}{\begin{tikzpicture}[scale=0.7]
  			\draw[black,midarrow] (0, 0)--(1, 0);
  			\draw[red,->,>=Triangle] (0, 0)--(0.3, 0);
  			\draw[fill=white,draw=black] (0, 0) circle (0.05);
  			\draw[fill=white,draw=black] (1, 0) circle (0.05);
		\end{tikzpicture}}
		+
		\adjustbox{valign=c}{\begin{tikzpicture}[scale=0.7]
  			\draw[black,midarrow] (0, 0)--(1, 0);
  			\draw[red,->,>=Triangle] (0, 0)--(0.4, 0);
  			\draw[red,->,>=Triangle] (0, 0)--(0.3, 0);
  			\draw[fill=white,draw=black] (0, 0) circle (0.05);
  			\draw[fill=white,draw=black] (1, 0) circle (0.05);
		\end{tikzpicture}}	
	\big)
	+\frac{1}{2\kappa}\Big(
-\adjustbox{valign=c}{\begin{tikzpicture}[scale=0.7]
  \draw[black,midarrow] (0, 0)--(0, -1);
  \draw (0, -1)--(1, -1)--(1, 0);
  \draw[fill=white,draw=black] (0, 0) circle (0.05);
  \draw[fill=white,draw=black] (1, 0) circle (0.05);
\end{tikzpicture}}
+
\adjustbox{valign=c}{\begin{tikzpicture}[scale=0.7]
  \draw[midarrow] (0, 0)--(1, 0);
  \draw (1, 0)--(1, -1);
  \draw (1, -1)--(0, -1);
  \draw (0, -1)--(0, -0.098);
  \draw (0, -0.098)--(0.929, -0.098);
  \draw[fill=white,draw=black] (0, 0) circle (0.05);
  \draw[fill=white,draw=black] (0.929, -0.098) circle (0.05);
\end{tikzpicture}}
-
\adjustbox{valign=c}{\begin{tikzpicture}[scale=0.7]
  \draw[black,midarrow] (0, 0)--(0, 1);
  \draw (0, 1)--(1, 1)--(1, 0);
  \draw[fill=white,draw=black] (0, 0) circle (0.05);
  \draw[fill=white,draw=black] (1, 0) circle (0.05);
\end{tikzpicture}}
+
\adjustbox{valign=c}{\begin{tikzpicture}[scale=0.7]
  \draw[midarrow] (0, 0)--(1, 0);
  \draw (1, 0)--(1, 1);
  \draw (1, 1)--(0, 1);
  \draw (0, 1)--(0, 0.103);
  \draw (0, 0.103)--(0.928, 0.103);
  \draw[fill=white,draw=black] (0, 0) circle (0.05);
  \draw[fill=white,draw=black] (0.928, 0.103) circle (0.05);
\end{tikzpicture}}
	\,\Big)\,.
\end{equation}
Sewing $P^\dagger$ and $[H, P]$ together, the ground state positivity gives
\begin{equation}
	\Big\langle 
	\frac{\kappa}{2}\Big(
	- \adjustbox{valign=c}{\begin{tikzpicture}[scale=0.7]
  	\draw[midarrow] (1, 0)--(0, 0);
  	\draw (0, 0)--(0, 0.169);
  	\draw (0, 0.169)--(1, 0.169);
  	\draw[red,->,>=Triangle] (0, 0.169)--(0.271, 0.169);
  	\draw[red,->,>=Triangle] (0, 0.169)--(0.4, 0.169);
	\end{tikzpicture}}
	+
	2 \, \adjustbox{valign=c}{\begin{tikzpicture}[scale=0.7]
  	\draw[midarrow] (1, 0)--(0, 0);
  	\draw (0, 0)--(0, 0.169);
  	\draw (0, 0.169)--(1, 0.169);
  	\draw[red,->,>=Triangle] (0, 0.169)--(0.33, 0.169);
  	\draw[red,->,>=Triangle] (0, 0.169)--(0.46, 0.169);
  	\draw[red,->,>=Triangle] (0, 0.169)--(0.2, 0.169);
	\end{tikzpicture}}
	\Big)
	+\frac{1}{2\kappa}\Big(
	-\adjustbox{valign=c}{\begin{tikzpicture}[scale=0.7]
  	\draw[black,midarrow] (0, 0)--(-1, 0);
  	\draw (-1, 0)--(-1, -1)--(0, -1)--(0, -0.05);
  	\draw[red,->,>=Triangle] (-1, 0)--(-0.7, 0);
	\end{tikzpicture}}
	+
	\adjustbox{valign=c}{\begin{tikzpicture}[scale=0.7]
  	\draw[midarrow] (1, 0)--(0, 0);
  	\draw (0, 0)--(0, 0.134);
  	\draw (0, 0.134)--(1.054, 0.134);
  	\draw (1.054, 0.134)--(1.054, -1);
  	\draw (1.054, -1)--(0, -1);
  	\draw (0, -1)--(0, -0.07);
  	\draw (0, -0.07)--(1.005, -0.07);
  	\draw[red,->,>=Triangle] (0, 0.134)--(0.225, 0.134);
	\end{tikzpicture}}
	-
	\adjustbox{valign=c}{\begin{tikzpicture}[scale=0.7]
  	\draw[black,midarrow] (0, 0)--(-1, 0);
  	\draw (-1, 0)--(-1, 1)--(0, 1)--(0, 0.05);
  	\draw[red,->,>=Triangle] (-1, 0)--(-0.7, 0);
	\end{tikzpicture}}
	+
	\adjustbox{valign=c}{\begin{tikzpicture}[scale=0.7]
  \draw[midarrow] (1, -1)--(0, -1);
  \draw (0.001, -0.999)--(0.001, -1.134);
  \draw (0.001, -1.134)--(1.069, -1.134);
  \draw (1.069, -1.134)--(1.069, 0);
  \draw (1.069, 0)--(0, 0);
  \draw (0, 0)--(0, -0.922);
  \draw (0, -0.932)--(1.003, -0.932);
  \draw[red,->,>=Triangle] (0.001, -1.134)--(0.21, -1.134);
\end{tikzpicture}}
	\,\Big)
	\Big\rangle
	\geq 0.
\end{equation}
The first term is $\text{W[-a,E(a),E(a),a]}$ and similarly for the others.

Note that paths with either identical or distinct endpoints can be used to construct the matrix. We discuss the details of path choice in Section~\ref{subsec:path-choice}.

\subsection{Reflection positivity}
\label{subsec:reflection-positivity}

The third type of positivity is reflection positivity.
It was introduced by Osterwalder and Schrader in the Euclidean formalism \cite{Osterwalder:1973dx,Osterwalder:1974tc} as a necessary condition for the Euclidean theory to be equivalent to a unitary Lorentzian theory.
A formulation of reflection positivity in lattice gauge theory is given in \cite{Osterwalder:1977pc, Seiler:1982pw}.
This property also plays an important role in statistical mechanical models; see \cite{Biskup2006} for a review.
Below we apply this positivity to the Kogut--Susskind Hamiltonian theory \cite{Kogut:1974ag},
where it constrains the expectation values of operators built from $U_l$ and $E_l$.

Define an anti-unitary spatial reflection operation $\Theta = \mathcal{T}R$, where $\mathcal{T}$ is the time-reversal operator and $R$ is the spatial reflection operator: $\Theta(\mathcal{O})=\mathcal{T}R \mathcal{O}R^{-1}\mathcal{T}^{-1}$. 
The reflection positivity of the Kogut--Susskind theory can be expressed as follows:
\begin{equation}
\bra{\Omega} \Theta(\mathcal{O}) \mathcal{O} \ket{\Omega} \geq 0.
\label{eq:refPositivity}
\end{equation}
Taking $\mathcal{O}$ to be a linear combination of path operators $P_i$ supported on $\Gamma_+ \cup \Gamma_0$ (with no $E$ insertions on $\Gamma_0$),
we have the reflection positivity matrix:
\begin{equation}
M^R \succeq 0, \qquad M^R_{ij} = \langle\Omega|\text{tr}\big(\Theta(P_i)  P_j \big)|\Omega\rangle \,.
\end{equation}
We give a proof in Appendix~\ref{app:proofRP}. 
Below we will mainly focus on the practical implementation: how to apply RP to path operators and how to construct the RP matrix.

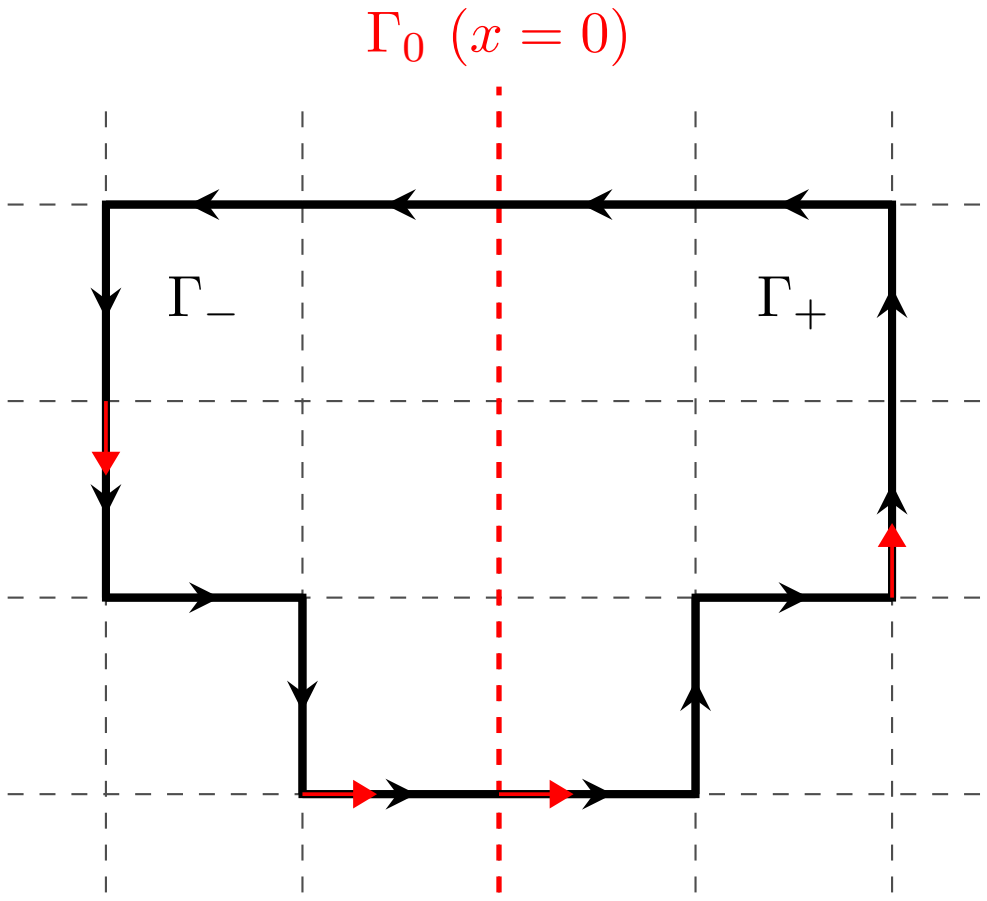
\begin{figure}[t]
    \centering
    \begin{tikzpicture}[scale=1.3]
        \draw[dashed, thin, black!70] (-2.5, -0.5) grid (2.5, 3.5);
        \draw[red, dashed, line width=1pt] (0, -0.5) -- (0, 3.6);
        \draw[line width=1.5pt] (0, 0) -- (1, 0) -- (1, 1) -- (2, 1) -- (2, 3) -- (-2, 3) -- (-2, 1) -- (-1, 1) -- (-1, 0) -- cycle;
        \foreach \x/\y/\u/\v in {
            0/0/1/0, 1/0/1/1, 1/1/2/1, 2/1/2/2, 2/2/2/3,
            2/3/1/3, 1/3/0/3, 0/3/-1/3, -1/3/-2/3,
            -2/3/-2/2, -2/2/-2/1, -2/1/-1/1, -1/1/-1/0, -1/0/0/0
        }{
            \draw[line width=1.5pt, midarrow] (\x, \y) -- (\u, \v);
        }
        \draw[red, line width=.7pt, ->, >=Triangle] (0, 0) -- (0.38, 0);
        \draw[red, line width=.7pt, ->, >=Triangle] (2, 1) -- (2, 1.38);
        \draw[red, line width=.7pt, ->, >=Triangle] (-2, 2) -- (-2, 1.62);
        \draw[red, line width=.7pt, ->, >=Triangle] (-1, 0) -- (-0.62, 0);
        \node at (-1.5, 2.5) {$\Gamma_-$};
        \node[red, above] at (0, 3.6) {$\Gamma_0\ (x=0)$};
        \node at (1.5, 2.5) {$\Gamma_+$};
    \end{tikzpicture}
    \caption{Reflection positivity with reflection plane $x =0$.}
    \label{fig:RP1}
\end{figure}

We first denote the full lattice as $\Gamma$ and divide it into three parts: $\Gamma_+$, $\Gamma_0$, and $\Gamma_-$, such that
\begin{equation}
	R(\Gamma_\pm)=\Gamma_\mp,\qquad R(\Gamma_0)=\Gamma_0.
\end{equation}
For the two-dimensional spatial lattice, the mirror lines (up to rotation and translation) can be chosen as $x=0$, $x=1/2$, and $x=y$. For the $x=0$ case, the corresponding three parts are shown in Figure \ref{fig:RP1}:
$\Gamma_+$, the region where $x>0$;
$\Gamma_-$, the region where $x<0$;
and the mirror line
$\Gamma_0$ where $x=0$.
The reflection action is $R: x \mapsto -x$.
In this case, the action of $\Theta$ can be written down explicitly as
\begin{equation}
	\Theta(\mathcal{O}(x,y)) = \mathcal{TO}(-x,y)\mathcal{T}^{-1}.
\end{equation}

In practice, to construct the reflection-positivity matrices by sewing path operators, one needs an explicit rule to compute $\Theta(P)$ for any path $P$ supported on $\Gamma_+ \cup \Gamma_0$ (both endpoints lying on $\Gamma_0$ and no $E_l$ insertions on $l \in \Gamma_0$).

Recall from \eqref{EUchargeconj} that time reversal $\mathcal{T}$ and charge conjugation $\mathcal{C}$ act identically on $U_l$ and $E_l$.
Using the operation $Q(\mathcal{A}) \equiv \mathcal{C}\mathcal{A}^\dagger\mathcal{C}^{-1} = \mathcal{T}\mathcal{A}^\dagger\mathcal{T}^{-1}$ and the operator-reverse operation $\mathcal{R}_{\text{op}}$ introduced in Section~\ref{subsec:odd-e-reduction}, we can rewrite $\Theta(P) = \mathcal{T} R(P) \mathcal{T}^{-1}$ as
\begin{equation}
	\Theta(P) = Q\big(R(P)^\dagger\big) = (-1)^k\,\mathcal{R}_{\text{op}}\big(R(P)^\dagger\big) \,,
	\label{eq:RP-Theta-via-Rop}
\end{equation}
where $k$ is the number of $E$ insertions in the path operator $P$.

\begin{figure}[t]
    \centering
    \begin{tikzpicture}[scale=1.3]
        \foreach \dx/\s in {0/1, 5/-1}{
            \begin{scope}[shift={(\dx,0)}]
                \draw[red, dashed, line width=1pt]
                    (0,-0.5) -- (0,1.5);
                \node[red, above] at (0,1.5) {$\Gamma_0$};
                \begin{scope}[xscale=\s]
                    \draw[dashed, thin, black!70]
                        (0,0) -- (-1,0) -- (-1,1) -- (0,1);
                    \draw[line width=1.5pt]
                        (0,0) -- (1,0) -- (1,1) -- (0,1);
                    \draw[line width=1.5pt, midarrow]
                        (0.24,0) -- (1,0);
                    \draw[red, line width=.7pt, ->, >=Triangle]
                        (0,0) -- (0.38,0);
                \end{scope}
                \node[below] at (0.5,0)  {$l_1$};
                \node[right] at (1,0.5)  {$l_2$};
                \node[above] at (0.5,1)  {$l_3$};
                \node[below] at (-0.5,0) {$l_4$};
                \node[left]  at (-1,0.5) {$l_5$};
                \node[above] at (-0.5,1) {$l_6$};
            \end{scope} }
        \node at (-1.85,0.5) {$P$};
        \node at (3.05,0.5) {$R(P)$};
        \draw[line width=1pt, ->, >=Triangle]
            (1.65,0.5) -- (2.55,0.5);
        \node[above] at (2.1,0.5) {$R$};
    \end{tikzpicture}
    \caption{Reflection action on path $P$.}
    \label{fig:reflection-path}
\end{figure}
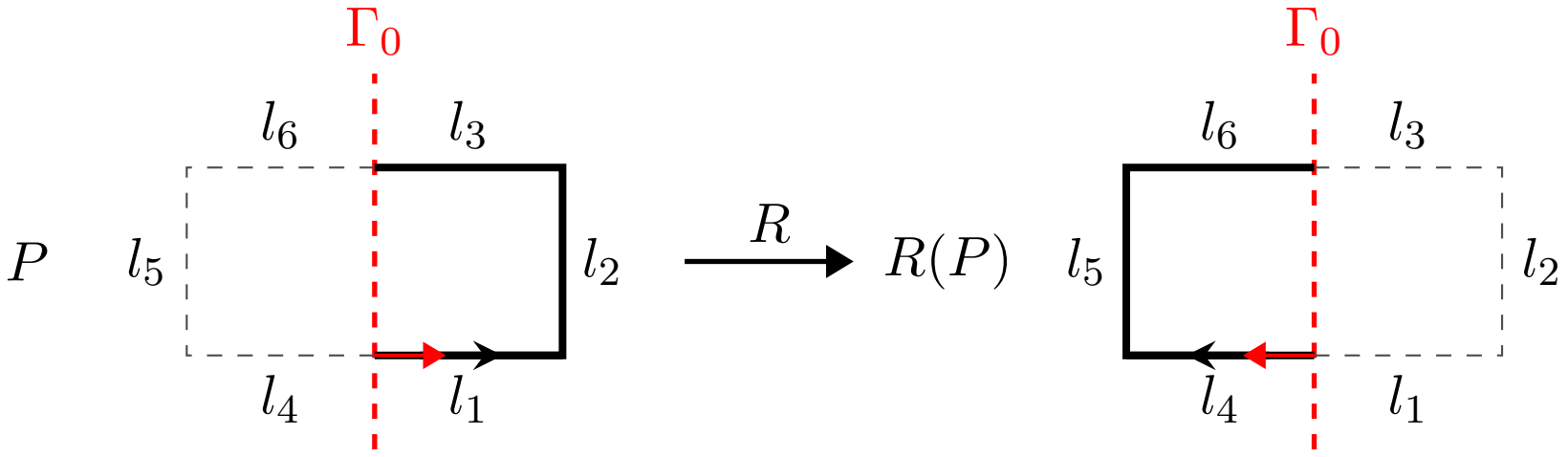

To clearly explain how $\Theta$ works, we take $P=E_{l_1}U_{l_1}U_{l_2}U_{\bar{l}_3}$ as an example. 
The reflection $R$ gives $R(P)=E_{\bar{l}_4}U_{\bar{l}_4}U_{l_5}U_{l_6}$ as shown in Figure~\ref{fig:reflection-path}.
Then we have:
\begin{align}
\Theta(P)_{\al \bt}&=(-1)^k\,\mathcal{R}_{\text{op}}\big(R(P)^\dagger_{\al\bt}\big)
\\
&=(-1)^k\,\mathcal{R}_{\text{op}}\big((U_{\bar{l}_6})_{\al, \al_1}(U_{\bar{l}_5})_{\al_1 \al_2}(U_{l_4})_{\al_2 \al_3}(E_{\bar{l}_4})_{\al_3\bt} \big)
\\
&=-(E_{\bar{l}_4})_{\al_3, \bt}(U_{l_4})_{\al_2 \al_3}(U_{\bar{l}_5})_{\al_1\al_2}(U_{\bar{l}_6})_{\al\al_1}
\\
&=-(U_{\bar{l}_6}U_{\bar{l}_5}U_{l_4}E_{\bar{l}_4})_{\al \bt} +\text{commut}.
\end{align}
Here the term ``commut" comes from the commutation relation in \eqref{eq:basicComm-2}, giving
\begin{align}
&\text{commut}=\big(1-\frac{1}{N^2}\big)(U_{\bar{l}_6}U_{\bar{l}_5}U_{l_4})_{\al \bt}
\\
&\Theta(P)=-(U_{\bar{l}_6}U_{\bar{l}_5}U_{l_4}E_{\bar{l}_4})+\big(1-\frac{1}{N^2}\big)(U_{\bar{l}_6}U_{\bar{l}_5}U_{l_4}).
\label{eq:theta-exp}
\end{align}
Note that all terms in \eqref{eq:theta-exp} not only follow the right color index contraction, but also obey the path ordering from $\bar{l}_6$ to $l_4$ 
so that $\Theta(P)$ can be correctly sewn with $P$ in the positivity matrix.

For the U(1) theory, $\Theta$ can be simplified to a closed formula. Consider \begin{equation}
P= \text{W}_P[\Phi_0, E_{l_1}, \Phi_1, \ldots, E_{l_k}, \Phi_k]\,,
\qquad
P^\dagger=\text{W}_P[\bar{\Phi}_k,E_{l_k},\dots,\bar{\Phi}_1,E_{l_1},\bar{\Phi}_0] \,,
\end{equation} 
where $\Phi_r$ are pure-link segments. Then \eqref{eq:U1-kE-product}--\eqref{eq:U1genE-ni} immediately yield the following closed formula:
\begin{equation}
	\Theta(P) = (-1)^k \left. R(P)^\dagger \right|_{E_{R(l_i)} \to E_{R(l_i)} - \delta_i} \,,
	\qquad
	\delta_i = n_i(\Phi_i\cdots\Phi_k) - n_i(\Phi_0\cdots\Phi_{i-1}) \,,
	\label{eq:RP-U1-closed}
\end{equation}
where $n_i(\Phi) = n_{l_i}(\Phi) - n_{\bar l_i}(\Phi)$ counts the overlapping links of $l_i$ and $\bar l_i$ in $\Phi$.
For the SU(2) theory, $\mathcal{R}_{\text{op}}(R(P)^\dagger)$ can be evaluated as discussed in Section~\ref{subsec:odd-e-reduction}.

As an example, consider the operator $\mathcal{O}=\WPd{midarrow}=\text{W}_P\text{[a,E(b),b,-a,-b]}$ ($k=1$) with reflection plane $x=0$. We first obtain 
\begin{equation}
R(\mathcal{O})=\text{W}_P\text{[-a,E(b),b,a,-b]}\,, \qquad R(\mathcal{O})^\dagger = \text{W}_P\text{[b,-a,-b,E(b),a]} \,.
\end{equation}
Since $\Phi_1=\text{[b,-a,-b]}$ contains one link aligned with $\text{E(b)}$ and $\Phi_0=\text{[a]}$ contains none, we have $\delta_1 = 1 - 0 = 1$, and \eqref{eq:RP-U1-closed} gives
\begin{align}
	\Theta(\mathcal{O}) &= -\text{W}_P\text{[b,-a,-b,E(b),a]} + \text{W}_P\text{[b,-a,-b,a]} \nonumber\\
	&=\text{W}_P\text{[b,-a,E(-b),-b,a]} = \WPf{midarrow} \,,
\end{align}
where in the second line we applied the $E$-swap relation \eqref{eq:E-swap} to move $\text{E(b)}$ across the link $\text{-b}$ which cancels the commutator term (the same cancellation appears in SU($N$) as well).

Let us consider a concrete construction of the positivity matrix. We choose the following path operators:
\begin{equation}
	\mathcal{O_+}=\left\{ \WPa,\, \WPb{midarrow},\, \WPd{midarrow} \right\}\Big|_{x\geq 0}.
\end{equation}
Choosing the reflection plane as $x=0$, the reflected set of path operators is
\begin{equation}
	\Theta(\mathcal{O_+})=\left\{ 
		\WPa,\, \WPe{midarrow},\, \WPf{midarrow}
	\right\}\Big|_{x\leq 0}.
\end{equation}
The reflection positivity matrix is
\begin{align}
	{\renewcommand{\arraystretch}{1.5}
	\begin{blockarray}{cccc}
		& \WPa & \WPb{midarrow} & \WPd{midarrow}\\
		\begin{block}{c(ccc)}
			\WPa & 1 & \Wa{midarrow} & \MRac\\
			\WPe{midarrow} & \Wa{midarrow} & \Wd{midarrow} & \MRbc\, \\
			\WPf{midarrow} & \MRca & \MRcb & \MRcc \\
		\end{block}
	\end{blockarray}}
	\succeq 0 \,,
\end{align}
where the expectation values of matrix elements are assumed.

\subsection{Positivity constraints from the electric spectrum}
\label{subsec:sector-selection}

The electric-field spectrum provides additional positivity constraints
for the Hamiltonian bootstrap. Below we discuss U(1) and SU(2) theories separately.

\paragraph{$U(1)$ theory.}
In the standard compact $U(1)$ lattice gauge theory, the electric field
$E_\ell$ on each link has integer spectrum. The link algebra used in the
bootstrap, however, only requires that $U_\ell$ be unitary and that
$[E_\ell,U_\ell]=U_\ell$. These relations admit inequivalent
representations labeled by $Q\in[0,1)$. In the representation labeled
by $Q$, which we call the $Q$-sector, one has
\begin{align}
  e^{2\pi i E_\ell}=e^{2\pi iQ}\mathbf{1},
  \qquad \operatorname{spec}(E_\ell)=Q+\mathbb{Z}.
\end{align}
The choice of $Q$ corresponds to the boundary
condition $\psi(\theta+2\pi)=e^{2\pi iQ}\psi(\theta)$.
The standard periodic link representation corresponds to $Q=0$.

To incorporate this spectral information into the bootstrap, observe
that $(E_\ell-Q)(E_\ell-Q-1)$ has eigenvalues $m(m-1)\geq0$ for
$m\in\mathbb{Z}$. Hence, for a state $|\Omega\rangle$ in the chosen
sector and any set of bootstrap operators $\{\mathcal O_i\}$ preserving
that sector, the matrix
\begin{align}
  M^S_{ij}
  &= \langle\Omega|\mathcal O_i^\dagger
     (E_\ell-Q)(E_\ell-Q-1)\mathcal O_j|\Omega\rangle,
  \qquad M^S\succeq0 ,
  \label{eq:u1sectorM}
\end{align}
is positive semidefinite. More generally, the same argument applies
with $Q$ replaced by $Q+n$ for any $n\in\mathbb{Z}$. In our numerical
bootstrap we use $n=0$. At finite truncation, this matrix imposes a
necessary condition for the chosen sector.

\paragraph{$SU(2)$ theory.}
\label{sec:su2sector}

Unlike $U(1)$, which has $Q$ sectors due to non-trivial topological winding numbers, for $SU(2)$, the group element takes values on $S^3$, where every closed curve can be contracted to a point. Thus the wave function admits no topological twist.
The $SU(2)$ link Hilbert space $L^2(SU(2))$ contains all electric-flux
representations labeled by $j=0,\tfrac12,1,\ldots$, and the electric
Casimir $K_\ell=\operatorname{tr}(E_\ell^2)=\frac12\sum_a(E_\ell^a)^2$ has eigenvalues $\frac12 j(j+1)$.

The two lowest eigenvalues of $K_\ell$ are $0$ and $\tfrac38$,
corresponding to $j=0$ and $j=\tfrac12$. 
It follows that $K_\ell(K_\ell-\tfrac38)$ is positive semidefinite.
The gap between these two eigenvalues therefore gives the constraint
\begin{align}
M^S_{ij} &= \langle\Omega| \mathcal{O}_i^\dagger K_\ell(K_\ell-\tfrac38 \mathbf 1) \mathcal{O}_j |\Omega\rangle \succeq 0.
\end{align}
This constraint, however, involves four electric-field insertions, which makes the matrix elements complicated.  

Actually, we can use the spectrum of $E_\ell$ to give constraints that
require only two $E$ insertions.
To determine the spectrum of the matrix-valued electric field, recall
its definition:
\begin{equation}
  E_\ell=\sum_{a=1}^3 E_\ell^a\otimes T^a,
  \qquad T^a=\frac{\sigma^a}{2}.
\end{equation}
The tensor product makes explicit the two indices on which $E_\ell$
acts. The electric-field components $E_\ell^a$ act on the link state,
while the matrices $T^a$ act on the fundamental color index.
For a link with flux quantum number $j$, the generators
$J_\ell^a=-E_\ell^a$ act in the spin-$j$ representation; the minus
sign follows from our convention
$[E_\ell^a,E_\ell^b]=-i\epsilon^{abc}E_\ell^c$.
The color generator $T^a$ carries the spin-$\tfrac12$ representation.
Thus, at fixed $j$, the operator to be diagonalized is
$E_\ell=-\mathbf J_\ell\cdot\mathbf T$ on
$V_j\otimes V_{1/2}$.

For example, when $j=\tfrac12$, this product decomposes into a triplet
($L=1$) and a singlet ($L=0$). Here $L$ labels the representation
obtained by combining the link and color indices. Introducing the
combined generator $\mathbf L=\mathbf J_\ell+\mathbf T$, we have
\begin{equation}
  E_\ell=-\mathbf J_\ell\cdot\mathbf T=-\frac12
  \bigl(\mathbf L^2-\mathbf J_\ell^2-\mathbf T^2\bigr).
\end{equation}
Note that $\mathbf J_\ell^2$ has eigenvalue $j(j+1)$; thus, $\mathbf J_\ell^2=\mathbf T^2=\tfrac34$ in this example,
and $E_\ell$ has eigenvalue $-\tfrac14$ on the triplet and
$+\tfrac34$ on the singlet.
For general $j$, the same addition rule gives
\begin{equation}
\operatorname{spec}(E_\ell)=
  \begin{cases}
    -j/2,     & L=j+\tfrac12,\\[2pt]
    (j+1)/2,  & L=j-\tfrac12 \quad (j\geq\tfrac12).
  \end{cases}
\end{equation}
The $j=0$ link contributes the eigenvalue $0$. The nearest eigenvalues
on either side of zero are therefore $-\tfrac14$ and $+\tfrac34$,
both coming from $j=\tfrac12$.

Applying the same consecutive-eigenvalue argument as in the $U(1)$
case to the gaps on either side of zero gives two positive
semidefinite matrices,
\begin{align}
  M^{S,+}_{ij}
  &= \left\langle\Omega\left|
     \operatorname{tr}\!\left[
       P_i^\dagger E_\ell
       \bigl(E_\ell-\tfrac34\mathbf 1\bigr) P_j
     \right]\right|\Omega\right\rangle,
  \qquad M^{S,+}\succeq0,
  \label{eq:su2sectormatrix}\\
  M^{S,-}_{ij}
  &= \left\langle\Omega\left|
     \operatorname{tr}\!\left[
       P_i^\dagger E_\ell
       \bigl(E_\ell+\tfrac14\mathbf 1\bigr) P_j
     \right]\right|\Omega\right\rangle,
  \qquad M^{S,-}\succeq0 .
  \label{eq:su2sectormatrix1}
\end{align}
Here, all open-path operators $P_j$ start at the starting vertex of link $\ell$ and $P^\dagger_i$ end at the same vertex, so that the traces are gauge invariant.
We note that in practice, while the U(1) constraint \eqref{eq:u1sectorM} is essential to select the standard $Q=0$ sector, the SU(2) Hilbert space has no analogous topological sector degeneracy; consequently, as we will see in Sections~\ref{sec:single-plaquette} and~\ref{sec:general-lattice-YM}, the matrices $M^{S,\pm}$ are not essential for tightening the SU(2) bounds.

\section{Benchmark: ground state energy in single-plaquette models}
\label{sec:single-plaquette}

Starting from this section, we apply the bootstrap method to concrete lattice theories. As a first benchmark, we consider the solvable U(1) and SU(2) single-plaquette models, whose exact analytic solutions allow us to test the accuracy of our approach. Here we focus on the ground-state energy, while excited states of the single-plaquette models will be studied in Section~\ref{sec:bootstrap-excited-state}. As we will show, the bootstrap reproduces the exact ground-state energies with high precision.

A single-plaquette model consists of one 
isolated plaquette with four links. In the U(1) case, after imposing gauge fixing and the Gauss-law constraints, the Hamiltonian reduces to a single-variable quantum mechanical system:
\begin{equation}
H_{\textrm{single-plaq}}=2\kappa E^2+\frac{1}{2\kappa}
\left(2-U-U^\dagger\right) \,.
\end{equation}
where $E=-i\frac{\partial}{\partial \theta}$ and $U=e^{i\theta}$ satisfy $[E,U]=U$, and $[E,U^\dagger]=-U^\dagger$.
The corresponding Schr\"odinger equation
reduces to the Mathieu equation, which admits exact solutions in terms of
Mathieu functions~\cite{Robson:1980nt,Ligterink:2000ug}. The analytic solutions for both U(1) and SU(2) are reviewed in Appendix~\ref{app:single-plaquette-static-charge}.

To benchmark our general framework, we compute the ground-state energy in a `redundant' way that generalizes directly to the extended lattice YM theories in the next section.
Specifically, we do not impose gauge fixing and Gauss-law constraints at the beginning; instead, we keep all four link variables $U_{l_i}$ together with their conjugate electric fields $E_{l_i}$. We then represent the operators in the letter and graphic forms of Section~\ref{subsec:operator}. The loop equations such as the Hamiltonian and Gauss-law equations are only imposed at a later stage. 
In this way, the procedure closely mirrors our treatment of the infinite-lattice YM theory in the next section.

\paragraph{U(1) case.}

We choose the following set of closed paths based at a single corner of the plaquette:
\begin{align}
	\{P_i\} =  \big\{ &
	\mathbf{1}, \textrm{W$_P$[E(a)]}, \textrm{W$_P$[E(a), E(a)]}, 
	\textrm{W$_P$[a, b, -a, -b]}, \textrm{W$_P$[E(a), a, b, -a, -b]}, \nonumber\\
	& \textrm{W$_P$[E(a), E(a), a, b, -a, -b]}, 
	\textrm{W$_P$[a, b, -a, -b, a, b, -a, -b]}\big\}   + (\text{a} \leftrightarrow \text{b}) \,,
	\label{eq:single-path-choice}
\end{align}
which in the graphic representation reads
\begin{equation}\label{eq:u1path-SP}
	\{P_i\} = \left\{
	\WPa,\ 
	\adjustbox{valign=c}{\begin{tikzpicture}[scale=0.7]
		\draw[red,->, >=Triangle] (0, 0)--(0.4, 0);
		\draw [fill=white,draw=black] (0, 0) circle (0.05);
		\draw [fill=white,draw=black] (0, 0.2) circle (0.05);
		\end{tikzpicture}},\ 
	\adjustbox{valign=c}{\begin{tikzpicture}[scale=0.7]
		\draw[red,->, >=Triangle] (0, 0)--(0.3, 0);
		\draw[red,->, >=Triangle] (0, 0)--(0.45, 0);
		\draw [fill=white,draw=black] (0, 0) circle (0.05);
		\draw [fill=white,draw=black] (0, 0.2) circle (0.05);
		\end{tikzpicture}},\ 
	\WPb{midarrow},\ 
	\WPc{midarrow},\ 
	\adjustbox{valign=c}{\begin{tikzpicture}[scale=0.7]
		\draw [midarrow] (0, 0)--(1, 0);
		\draw [red,->, >=Triangle] (0, 0)--(0.25, 0);
		\draw [red,->, >=Triangle] (0, 0)--(0.4, 0);
		\draw (1, 0)--(1, 1)--(0, 1)--(0, 0.2);
		\draw [fill=white,draw=black] (0, 0) circle (0.05);
		\draw [fill=white,draw=black] (0, 0.2) circle (0.05);
		\end{tikzpicture}},\ 
	\adjustbox{valign=c}{\begin{tikzpicture}[scale=0.7]
		\draw [midarrow] (0, 0)--(1.2, 0);
		\draw (1.2, 0)--(1.2, 1.2)--(0.2, 1.2)--(0.2, 0.2);
		\draw (0.2, 0.2)--(1, 0.2)--(1, 1)--(0, 1)--(0, 0.2);
		\draw [fill=white,draw=black] (0, 0) circle (0.05);
		\draw [fill=white,draw=black] (0, 0.2) circle (0.05);
		\end{tikzpicture}}
	\right\} 
	+ (\text{a} \leftrightarrow \text{b})\,.
\end{equation}
Since $\mathbf{1}$ is invariant under $a \leftrightarrow b$, this yields 13 distinct paths in total.

\begin{figure*}[t]
    \centering

  \subfigure[Bounds without selection]{%
    \includegraphics[width=0.48\textwidth]{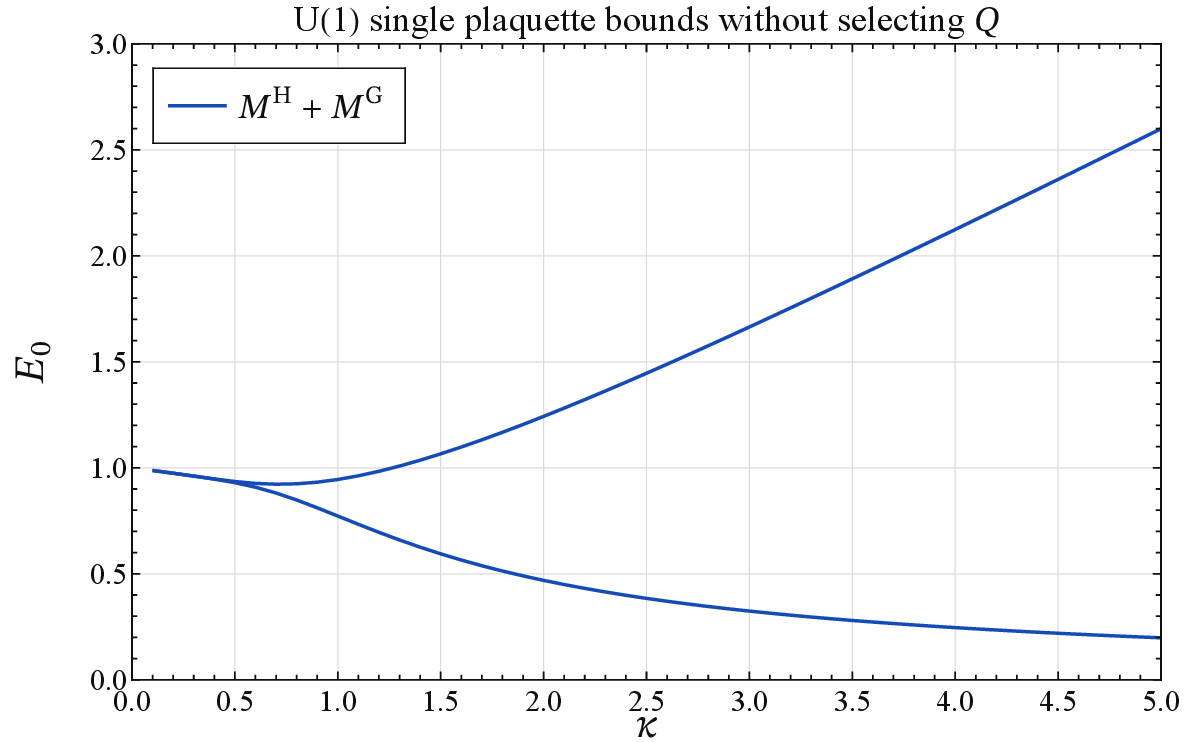}\label{fig:no-selection}}%
  \hfill
  \subfigure[With selection matrix]{%
  \includegraphics[width=0.48\textwidth]{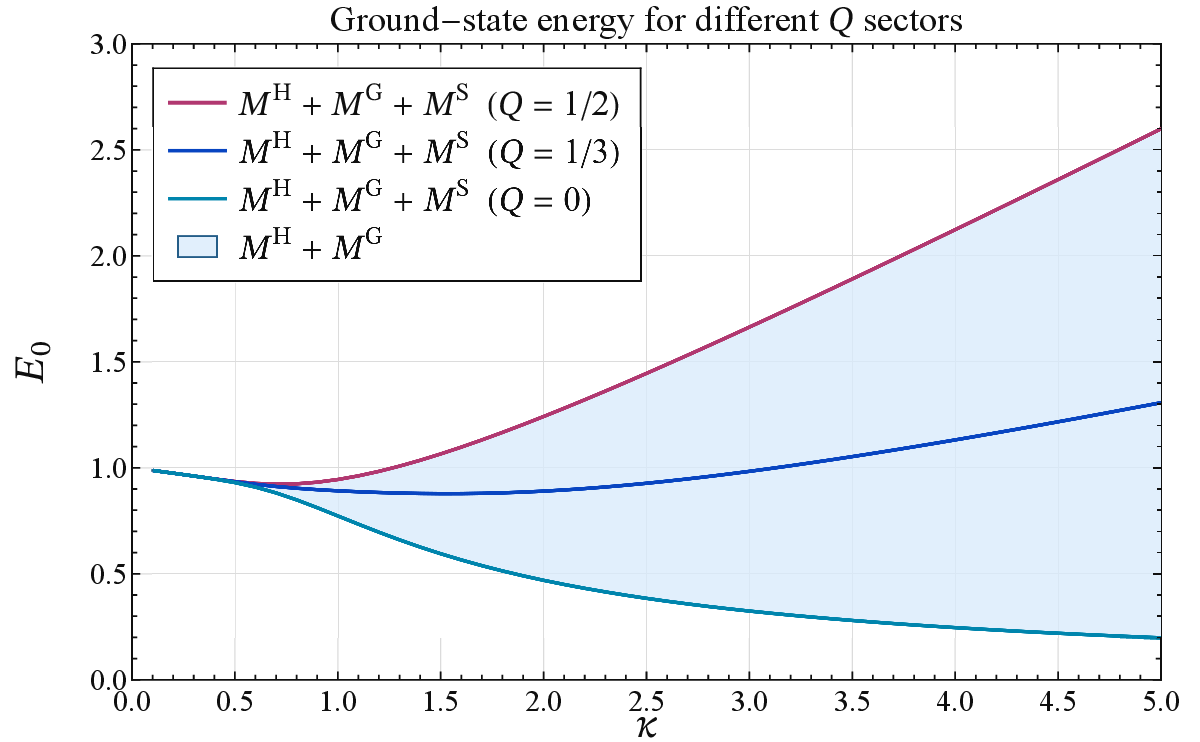}\label{fig:single-plaq}}%
\caption{Bootstrap results for the ground-state energy in the U(1) single-plaquette model.}
  \label{fig:result-u1-single-plaq}
\end{figure*}

From this path basis, we first construct the Hermitian and ground-state positivity matrices, 
\begin{equation}
M^H\succeq 0\,, \qquad M^G\succeq 0\,,
\end{equation} 
following the prescription in Section~\ref{subsec:hermitian-positivity} and~\ref{subsec:ground-state-positivity}.
All loop variables are reduced to their canonical form as in Section~\ref{subsubsec:canonical-form} and further constrained by the loop equations of Section~\ref{sec:loop-equations}.
After imposing all these constraints, only six independent variables remain in the bootstrap system. The SDP system is easy to solve using Mathematica, and we obtain the lower and upper bounds indicated by the blue curves in Figure~\ref{fig:no-selection}.

The upper and lower bounds exhibit an obvious gap. This arises from the infinitely many inequivalent Hilbert-space $Q$-sectors in the U(1) link algebra, as discussed in Section~\ref{subsec:sector-selection}. 
To select a specific sector, we impose the sector-selection positivity condition $M_Q^S\succeq 0$ given in \eqref{eq:u1sectorM}.   

Once $M^S\succeq 0$ is imposed, the upper and lower bounds collapse onto the exact energy. In Figure~\ref{fig:single-plaq}, we show the bootstrap result for $Q=0,\,\frac{1}{2},\,\frac{1}{3}$, corresponding to the green, red, and blue curves, respectively. They agree closely with the analytic solutions~\eqref{eq:u1-single-energy}--\eqref{eq:u1-single-analytic}. In particular, the upper and lower bounds without sector selection in Figure~\ref{fig:no-selection} correspond precisely to the ground-state energies of the $Q=\frac{1}{2}$ and $Q=0$ sectors, respectively.
\paragraph{SU(2) case.}

Next, we apply the bootstrap to the SU(2) single-plaquette model. Compared with the U(1) case, one complication is that the operators carry color indices, while an important simplification is that the SU(2) theory has a unique Hilbert space with no $Q$-sector degeneracy, as discussed in Section~\ref{subsec:sector-selection}.

\begin{figure*}[t]
    \centering
	\subfigure[Ground state energy in SU(2)]{%
    \includegraphics[width=0.48\textwidth]{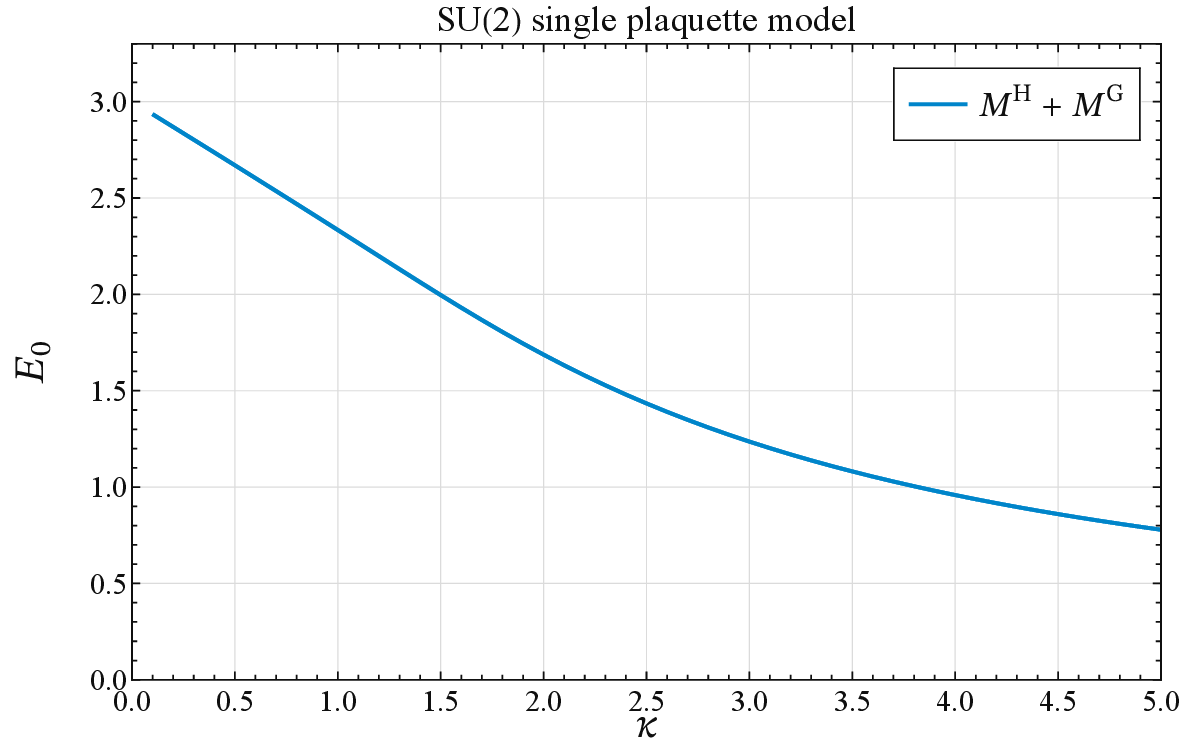}\label{fig:su2single-plaq}}%
  \hfill
  \subfigure[Errors of bounds: $\frac{\text{bound-analytic}}{\text{analytic}}$]{%
    \includegraphics[width=0.48\textwidth]{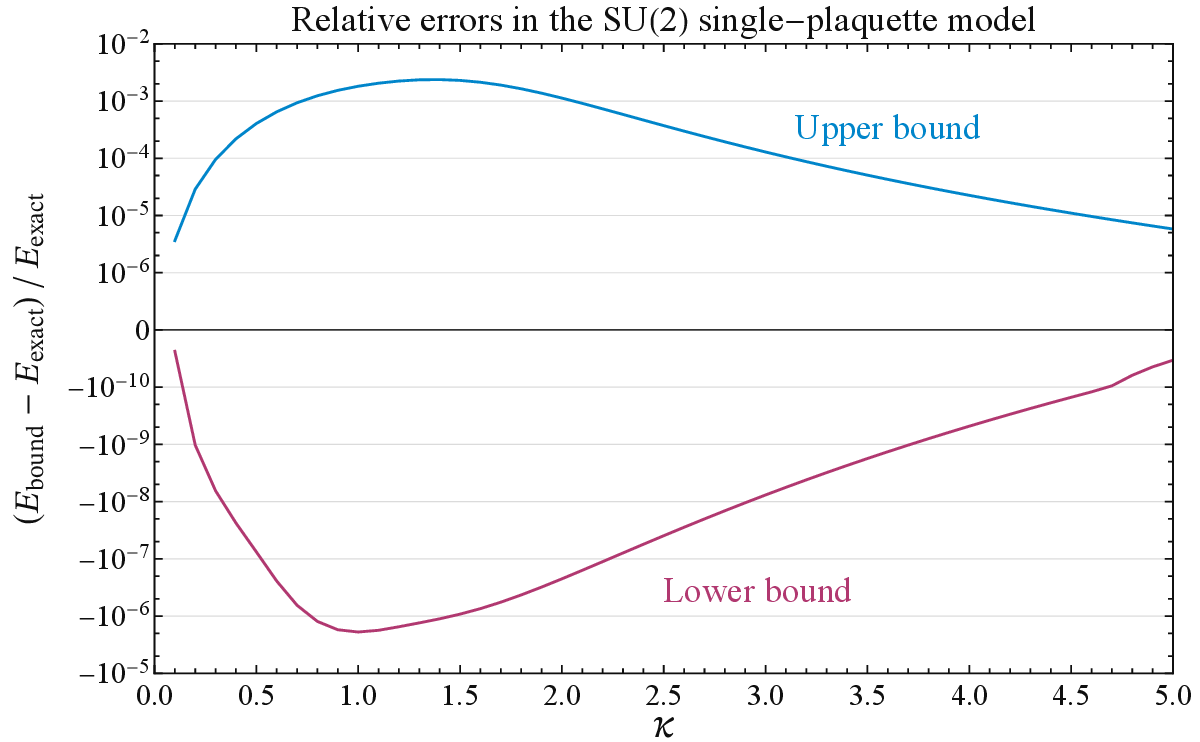}\label{fig:su2single-plaq-diff}}%
  \caption{Bootstrap results for the ground-state energy in SU(2) single-plaquette model.}
  \label{fig:result-su2-single-plaq}
\end{figure*}

We use the same 13 paths in \eqref{eq:u1path-SP} and impose the Hermitian and ground-state positivity conditions $M^H \succeq 0$ and $M^G \succeq 0$.
After applying all loop equations, six independent variables remain, and the resulting SDP is again readily solved in Mathematica~\cite{mathematica}.
The results are shown in Figure~\ref{fig:result-su2-single-plaq}. In Figure~\ref{fig:su2single-plaq}, the blue curves show the upper and lower bootstrap bounds: because the SU(2) theory has only a single sector, imposing $M^H \succeq 0$ and $M^G \succeq 0$ is already sufficient for the upper and lower bounds to collapse without any sector-selection matrix. The relative errors of the bounds in Figure~\ref{fig:su2single-plaq-diff} confirm excellent agreement with the exact analytic solution~\eqref{eq:su2-single-energy}.

\section{Bootstrap ground states: lattice YM theory}
\label{sec:general-lattice-YM}

In this section, we apply the bootstrap method to the U(1) and SU(2) lattice YM theories. 
We present the lower and upper bound results for the ground-state energy density under different combinations of constraints, and compare them with existing results.

\subsection{Path choice}
\label{subsec:path-choice}
In the application of the bootstrap method, it is necessary to make a truncation of the operator space. Practically, one constructs positivity matrices by sewing path operators. The truncation means that the positivity matrices are finite-dimensional, where the dimension is the number of paths.
It is crucial to choose the paths such that the dimensions of the matrices remain manageable, while the bootstrap results are relatively accurate. 

In this work, we use a simple strategy to generate paths iteratively by taking commutators with the Hamiltonian, $[H, P]$, starting from chosen seed paths.
We define the level-$L$ paths as the descendant paths generated after applying the commutator $L$ times.
A similar strategy has been used in the Euclidean formalism~\cite{Kazakov:2024ool,Guo:2025fii}.

According to the structure of the paths, we divide them into two types. 
The first is the closed paths $P_i(x\rightarrow x)$, where both ends of the path are the same. 
The second is the open paths, where the two ends of the path are different, $P_i(x\rightarrow y)$; in particular, we will consider $y= x + a$.

\paragraph{Closed paths.} 
\label{sec:closed-path}
We choose the single $E$ operator W$_P$[E(a)] as a seed path, also referred to as the level-0 path. Applying Hamiltonian equation to the seed path as in \eqref{eq:hameq-basic} generates a new path, the plaquette path W$_P$[a,b,-a,-b], which is the level-1 path. Next, applying the Hamiltonian equation to the plaquette path as in \eqref{eq:hameq-plaq}, we generate level-2 paths. This process is repeated iteratively to generate higher-level paths.
The first three levels of closed paths are:
\begin{align}
\text{Seed=Level 0:}\quad & \adjustbox{valign=c}{\begin{tikzpicture}[scale=0.7]
	\draw[red,->, >=Triangle] (0, 0)--(0.4, 0);
	\draw [fill=white,draw=black] (0, 0) circle (0.05);
	\draw [fill=white,draw=black] (0, 0.2) circle (0.05);
	\end{tikzpicture}}
\\
\text{Level 1:}\quad &	[H,\;\adjustbox{valign=c}{\begin{tikzpicture}[scale=0.7]
	\draw[red,->, >=Triangle] (0, 0)--(0.4, 0);
	\draw [fill=white,draw=black] (0, 0) circle (0.05);
	\draw [fill=white,draw=black] (0, 0.2) circle (0.05);
	\end{tikzpicture}}\;]\Rightarrow \left\{\;\WPb{midarrow} \;\right\}
\\
\text{Level 2:}\quad & [H,\;\WPb{midarrow}\;]\Rightarrow \Big\{\; \WPc{midarrow} \;,\;
\adjustbox{valign=c}{\begin{tikzpicture}[scale=0.7]
	\draw [midarrow] (0, 0)--(1, 0);
	\draw (1, 0)--(1, 1)--(0, 1)--(0, 0.2);
	\draw[red,->, >=Triangle](1, 0)--(1, 0.3);
	\draw [fill=white,draw=black] (0, 0) circle (0.05);
	\draw [fill=white,draw=black] (0, 0.2) circle (0.05);
\end{tikzpicture}} \;,\;
\adjustbox{valign=c}{\begin{tikzpicture}[scale=0.7]
	\draw [midarrow] (0, 0)--(1, 0);
	\draw (1, 0)--(1, 1)--(0, 1)--(0, 0.2);
	\draw[red,->, >=Triangle](1, 1)--(0.7, 1);
	\draw [fill=white,draw=black] (0, 0) circle (0.05);
	\draw [fill=white,draw=black] (0, 0.2) circle (0.05);
\end{tikzpicture}} \;,\;
\adjustbox{valign=c}{\begin{tikzpicture}[scale=0.7]
	\draw [midarrow] (0, 0)--(1, 0);
	\draw (1, 0)--(1, 1)--(0, 1)--(0, 0.2);
	\draw[red,->, >=Triangle](0, 1)--(0, 0.7);
	\draw [fill=white,draw=black] (0, 0) circle (0.05);
	\draw [fill=white,draw=black] (0, 0.2) circle (0.05);
\end{tikzpicture}}\;\Big\}
\\
\text{Level 3:}\quad & [H,\; \text{Level 2}\;]
\end{align}
The full set of level-4 path from $[H, \text{Level 3}]$ is a bit large so here we only consider the paths up to level 3.

To have a set of paths that is closed under the $D_4$ symmetry, we apply the $D_4$ symmetry to the above paths to generate all configurations.
We will denote the set of $D_4$-symmetric closed paths up to level $L$ as $P_{\text{cl}}^{(L)}$, which includes both the seed path and the identity path $\mathbf{1}=\WPa$.
The number of paths in $P_{\text{cl}}^{(L)}$ is:
\begin{equation}
	\begin{tabular}{c|ccc}
		L & 1 & 2 & 3  \\
		\hline
		\# $P_{\text{cl}}^{(L)}$ & 13 & 45 & 189 \\
	\end{tabular}
	\nonumber
\end{equation}

\paragraph{Open paths.}
\label{sec:open-path}
We start with the single link W$_P$[a] as a seed. We then apply Hamiltonian equation up to level 4 and the generated paths are:
\begin{align}
	\text{Seed=Level 0:}\quad & \adjustbox{valign=c}{\begin{tikzpicture}[scale=0.7]
		\draw[midarrow] (0,0) -- (1,0) ;
		\draw [fill=white,draw=black] (0, 0) circle (0.05);
		\draw [fill=white, draw=black] (1, 0) circle (0.05);
		\end{tikzpicture}}
	\\
	\text{Level 1:}\quad & [H,\;\adjustbox{valign=c}{\begin{tikzpicture}[scale=0.7]
		\draw[midarrow] (0,0) -- (1,0) ;
		\draw [fill=white,draw=black] (0, 0) circle (0.05);
		\draw [fill=white, draw=black] (1, 0) circle (0.05);
		\end{tikzpicture}}\;]\Rightarrow \left\{\; \adjustbox{valign=c}{\begin{tikzpicture}[scale=0.7]
		\draw[midarrow] (0,0) -- (1,0);
		\draw[red,->, >=Triangle] (0,0) -- (0.3,0);
		\draw [fill=white,draw=black] (0, 0) circle (0.05);
		\draw [fill=white, draw=black] (1, 0) circle (0.05);
		\end{tikzpicture}} \;\right\}
	\\
	\text{Level 2:}\quad & [H,\;
	    \adjustbox{valign=c}{\begin{tikzpicture}[scale=0.7]
		\draw[midarrow] (0,0) -- (1,0);
		\draw[red,->, >=Triangle] (0,0) -- (0.3,0);
		\draw [fill=white,draw=black] (0, 0) circle (0.05);
		\draw [fill=white, draw=black] (1, 0) circle (0.05);
		\end{tikzpicture}}\;]
		\Rightarrow 
		\left\{\; 
			\adjustbox{valign=c}{\begin{tikzpicture}[scale=0.7]
				\draw[midarrow] (0,0) -- (1,0);
				\draw[red,->, >=Triangle] (0,0) -- (0.3,0);
				\draw[red,->, >=Triangle] (0, 0)--(0.45, 0);
				\draw [fill=white,draw=black] (0, 0) circle (0.05);
				\draw [fill=white, draw=black] (1, 0) circle (0.05);
				\end{tikzpicture}} \;, \; 
			\adjustbox{valign=c}{\begin{tikzpicture}[scale=0.7]
				\draw[midarrow] (0, 0)--(0, 1);
				\draw (0, 1)--(1, 1)--(1, 0);
				\draw [fill=white,draw=black] (0, 0) circle (0.05);
				\draw [fill=white,draw=black] (1, 0) circle (0.05);
				\end{tikzpicture}} \;,\;
			\adjustbox{valign=c}{\begin{tikzpicture}[scale=0.7]
				\draw[midarrow] (0.2, 0)--(1.2, 0);
				\draw (1.2, 0)--(1.2, 1)--(0.2, 1)--(0.2, 0.2)--(1, 0.2);
				\draw [fill=white,draw=black] (0.2, 0) circle (0.05);
				\draw [fill=white,draw=black] (1, 0.2) circle (0.05);
				\end{tikzpicture}}\;
	    \right\}
	\\
	\text{Level 3:}\quad & [H,\; 
	\adjustbox{valign=c}{\begin{tikzpicture}[scale=0.7]
		\draw[midarrow] (0,0) -- (1,0);
		\draw[red,->, >=Triangle] (0,0) -- (0.3,0);
		\draw[red,->, >=Triangle] (0, 0)--(0.45, 0);
		\draw [fill=white,draw=black] (0, 0) circle (0.05);
		\draw [fill=white, draw=black] (1, 0) circle (0.05);
		\end{tikzpicture}} \;, \; 
	\adjustbox{valign=c}{\begin{tikzpicture}[scale=0.7]
		\draw[midarrow] (0, 0)--(0, 1);
		\draw (0, 1)--(1, 1)--(1, 0);
		\draw [fill=white,draw=black] (0, 0) circle (0.05);
		\draw [fill=white,draw=black] (1, 0) circle (0.05);
		\end{tikzpicture}} \;,\;
	\adjustbox{valign=c}{\begin{tikzpicture}[scale=0.7]
		\draw[midarrow] (0.2, 0)--(1.2, 0);
		\draw (1.2, 0)--(1.2, 1)--(0.2, 1)--(0.2, 0.2)--(1, 0.2);
		\draw [fill=white,draw=black] (0.2, 0) circle (0.05);
		\draw [fill=white,draw=black] (1, 0.2) circle (0.05);
		\end{tikzpicture}}\;]	
				\Rightarrow \\
&				\Big\{\;
				\adjustbox{valign=c}{\begin{tikzpicture}[scale=0.7]
					\draw[midarrow] (0, 0)--(1.15, 0);
					\draw[red,->, >=Triangle] (0, 0)--(0.24, 0);
					\draw[red,->, >=Triangle] (0, 0)--(0.38, 0);
					\draw[red,->, >=Triangle] (0, 0)--(0.52, 0);
					\draw [fill=white,draw=black] (0, 0) circle (0.05);
					\draw [fill=white,draw=black] (1.15, 0) circle (0.05);
				\end{tikzpicture}}\;,\;
				\adjustbox{valign=c}{\begin{tikzpicture}[scale=0.7]
					\draw[midarrow] (0, 0)--(0, 1);
					\draw (0, 1)--(1, 1)--(1, 0);
					\draw[red,->, >=Triangle] (0, 0)--(0.3, 0);
					\draw [fill=white,draw=black] (0, 0) circle (0.05);
					\draw [fill=white,draw=black] (1, 0) circle (0.05);
				\end{tikzpicture}}\;,\;
				\adjustbox{valign=c}{\begin{tikzpicture}[scale=0.7]
					\draw[midarrow] (0, 0)--(0, 1);
					\draw (0, 1)--(1, 1)--(1, 0);
					\draw[red,->, >=Triangle] (0, 0)--(0, 0.3);
					\draw [fill=white,draw=black] (0, 0) circle (0.05);
					\draw [fill=white,draw=black] (1, 0) circle (0.05);
				\end{tikzpicture}}\;, 
				\adjustbox{valign=c}{\begin{tikzpicture}[scale=0.7]
					\draw[midarrow] (0, 0)--(0, 1);
					\draw (0, 1)--(1, 1)--(1, 0);
					\draw[red,->, >=Triangle] (0, 1)--(0.3, 1);
					\draw [fill=white,draw=black] (0, 0) circle (0.05);
					\draw [fill=white,draw=black] (1, 0) circle (0.05);
				\end{tikzpicture}}\;,\;
				\adjustbox{valign=c}{\begin{tikzpicture}[scale=0.7]
					\draw[midarrow] (0, 0)--(0, 1);
					\draw (0, 1)--(1, 1)--(1, 0);
					\draw[red,->, >=Triangle] (1, 1)--(1, 0.7);
					\draw [fill=white,draw=black] (0, 0) circle (0.05);
					\draw [fill=white,draw=black] (1, 0) circle (0.05);
				\end{tikzpicture}}\;,\;
				\adjustbox{valign=c}{\begin{tikzpicture}[scale=0.7]
					\draw[midarrow] (0.2, 0)--(1.2, 0);
					\draw (1.2, 0)--(1.2, 1)--(0.2, 1)--(0.2, 0.2)--(1, 0.2);
					\draw[red,->, >=Triangle] (0.2, 0)--(0.5, 0);
					\draw [fill=white,draw=black] (0.2, 0) circle (0.05);
					\draw [fill=white,draw=black] (1, 0.2) circle (0.05);
				\end{tikzpicture}}\;,\;
				\adjustbox{valign=c}{\begin{tikzpicture}[scale=0.7]
					\draw[midarrow] (0.2, 0)--(1.2, 0);
					\draw (1.2, 0)--(1.2, 1)--(0.2, 1)--(0.2, 0.2)--(1, 0.2);
					\draw[red,->, >=Triangle] (1.2, 0)--(1.2, 0.3);
					\draw [fill=white,draw=black] (0.2, 0) circle (0.05);
					\draw [fill=white,draw=black] (1, 0.2) circle (0.05);
				\end{tikzpicture}}\;,\;
				\adjustbox{valign=c}{\begin{tikzpicture}[scale=0.7]
					\draw[midarrow] (0.2, 0)--(1.2, 0);
					\draw (1.2, 0)--(1.2, 1)--(0.2, 1)--(0.2, 0.2)--(1, 0.2);
					\draw[red,->, >=Triangle] (1.2, 1)--(0.9, 1);
					\draw [fill=white,draw=black] (0.2, 0) circle (0.05);
					\draw [fill=white,draw=black] (1, 0.2) circle (0.05);
				\end{tikzpicture}}\;,\;
				\adjustbox{valign=c}{\begin{tikzpicture}[scale=0.7]
					\draw[midarrow] (0.2, 0)--(1.2, 0);
					\draw (1.2, 0)--(1.2, 1)--(0.2, 1)--(0.2, 0.2)--(1, 0.2);
					\draw[red,->, >=Triangle] (0.2, 1)--(0.2, 0.7);
					\draw [fill=white,draw=black] (0.2, 0) circle (0.05);
					\draw [fill=white,draw=black] (1, 0.2) circle (0.05);
				\end{tikzpicture}}\;,\;
				\adjustbox{valign=c}{\begin{tikzpicture}[scale=0.7]
					\draw[midarrow] (0.2, 0)--(1.2, 0);
					\draw (1.2, 0)--(1.2, 1)--(0.2, 1)--(0.2, 0.2)--(1, 0.2);
					\draw[red,->, >=Triangle] (0.2, 0.2)--(0.5, 0.2);
					\draw [fill=white,draw=black] (0.2, 0) circle (0.05);
					\draw [fill=white,draw=black] (1, 0.2) circle (0.05);
				\end{tikzpicture}}\;
\Big\}	\nonumber
\\
\text{Level 4:}\quad & [H,\; \text{Level-3}\;]	
\end{align}
where we consider the full set of level-4 paths. 

We apply the ${Z}_2$ reflection symmetry across the axis joining the two endpoints ($b \leftrightarrow -b$) to generate all configurations.
We will denote the set of $Z_2$-symmetric open paths up to level $L$ as $P_{\text{op}}^{(L)}$, which includes the seed path.
The number of paths in $P_{\text{op}}^{(L)}$ is:
\begin{equation}
	\begin{tabular}{c|ccccc}
		L & 1 & 2 & 3 & 4 \\
		\hline
		\# $P_{\text{op}}^{(L)}$ & 2 & 7 & 28 & 127 \\
	\end{tabular}
\end{equation}

\paragraph{RP paths.}
In constructing the reflection-positivity matrices, one considers the subset of paths lying on one side of the mirror line.
For closed paths, we choose two mirror lines, $y=0$ and $y=x$, taking paths supported in the half-planes $y\geq 0$ and $y\geq x$, respectively.
For open paths $P(x\to x+a)$, only the $y=0$ mirror line can be used, since both endpoints must lie on the mirror line.
We denote the $y=0$ mirror line as R1 and the $y=x$ mirror line as R2, and the corresponding positivity matrices as RP1 and RP2.
Moreover, as discussed in Section~\ref{subsec:reflection-positivity}, we exclude paths with $E$ insertions on links lying along the mirror lines, for both closed and open paths.

In this way, we select the paths that are used to construct the RP matrices, which are denoted as $P_{\text{cl,RP1}}^{(L)}$, $P_{\text{cl,RP2}}^{(L)}$ and $P_{\text{op,RP1}}^{(L)}$. Their counts at different levels are:
\begin{equation}
	\begin{tabular}{c|ccc}
		L & 1 & 2 & 3 \\
		\hline
		\# $P_{\text{cl,RP1}}^{(L)}$ & 6 & 18 & 68 \\
	\end{tabular}
	\quad
	\begin{tabular}{c|ccc}
		L & 1 & 2 & 3 \\
		\hline
		\# $P_{\text{cl,RP2}}^{(L)}$ & 5 & 13 & 43 \\
	\end{tabular}
    \quad 
	\begin{tabular}{c|ccccc}
		L & 1 & 2 & 3 & 4 \\
		\hline
		\# $P_{\text{op,RP1}}^{(L)}$ & 1 & 3 & 9 & 35 \\
	\end{tabular}
\end{equation}

\paragraph{Further extended paths.}
To further improve the bounds, we include a small set of extended paths that probe longer-range correlations (displaced plaquettes and electric insertions at distance one or two from the base vertex). Although these paths do not appear at low commutator levels, they play a notable role in tightening the bounds. They are generated from:
\begin{align}
	P_{\text{cl,ex}}:\quad &\text{Seed 1:}\quad \left\{\; \Wseeda{midarrow}\;,\; \Wseedb{midarrow}\;,\; \Wseedc{midarrow}\;,\; \Wseedd{midarrow} \;\right\},\quad [H,\;\text{Seed 1}]\\
	&\text{Seed 2:}\quad \left\{\; \Wseedaa{midarrow}\;,\; \Wseedbb{midarrow}\;,\; \Wseedcc{midarrow}\;,\; \Wseeddd{midarrow} \;\right\} \nonumber\\
	P_{\text{op,ex}}:\quad &\text{Seed 1:}\quad \left\{\; \Wseedao{midarrow}\;,\; \Wseedbo{midarrow}\;,\; \Wseedco{midarrow}\;,\; \Wseeddo{midarrow} \;\right\},\quad [H,\;\text{Seed 1}]\\
	&\text{Seed 2:}\quad \left\{\; \Wseedaao{midarrow}\;,\; \Wseedbbo{midarrow}\;,\; \Wseedcco{midarrow} \;\right\} \nonumber
\end{align} 
together with their $D_4$ and $Z_2$ completions. We have $\#\,P_{\text{cl,ex}}=184$ and $\#\,P_{\text{op,ex}}=37$.

These paths will be used in the next subsections to construct the positivity matrices.

\subsection{U(1) lattice theory}
\label{subsec:U1-YM-ground}

We construct following positivity matrices:
\begin{itemize}
	\item $M^H$: Hermitian positivity matrices based on paths $P_{\text{cl}}^{(L)}$ and $P_{\text{op}}^{(L)}$;
	\item $M^G$: Ground-state positivity matrices based on paths $P_{\text{cl}}^{(L)}$ and $P_{\text{op}}^{(L)}$;
	\item $M^R$: Reflection positivity matrices based on paths $P_{\text{cl,RP}}^{(L)}$ and $P_{\text{op,RP}}^{(L)}$;
	\item $M^S$: Spectrum selection matrices based on paths $P_{\text{cl}}^{(L)}$ and $P_{\text{op}}^{(L)}$.
\end{itemize}
The paths can be further decomposed according to the lattice symmetry. In practice, we always choose lower-level path to 
construct the $M^S$. For example, we use $P_{\text{cl}}^{(3)}$ and $P_{\text{op}}^{(3)}$ to construct $M^H$ and $M^G$, but use $P_{\text{cl}}^{(2)}$ and $P_{\text{op}}^{(2)}$ to construct $M^S$. The reason is that constructing $M^S$ requires inserting two extra $E$ operators, which generate many more variables.  
However, this matrix is just for selecting the sector and a relatively smaller path set is sufficient.

\begin{figure*}[t]
  \centering
  \subfigure[Comparing different levels.]{%
    \includegraphics[width=0.48\textwidth]{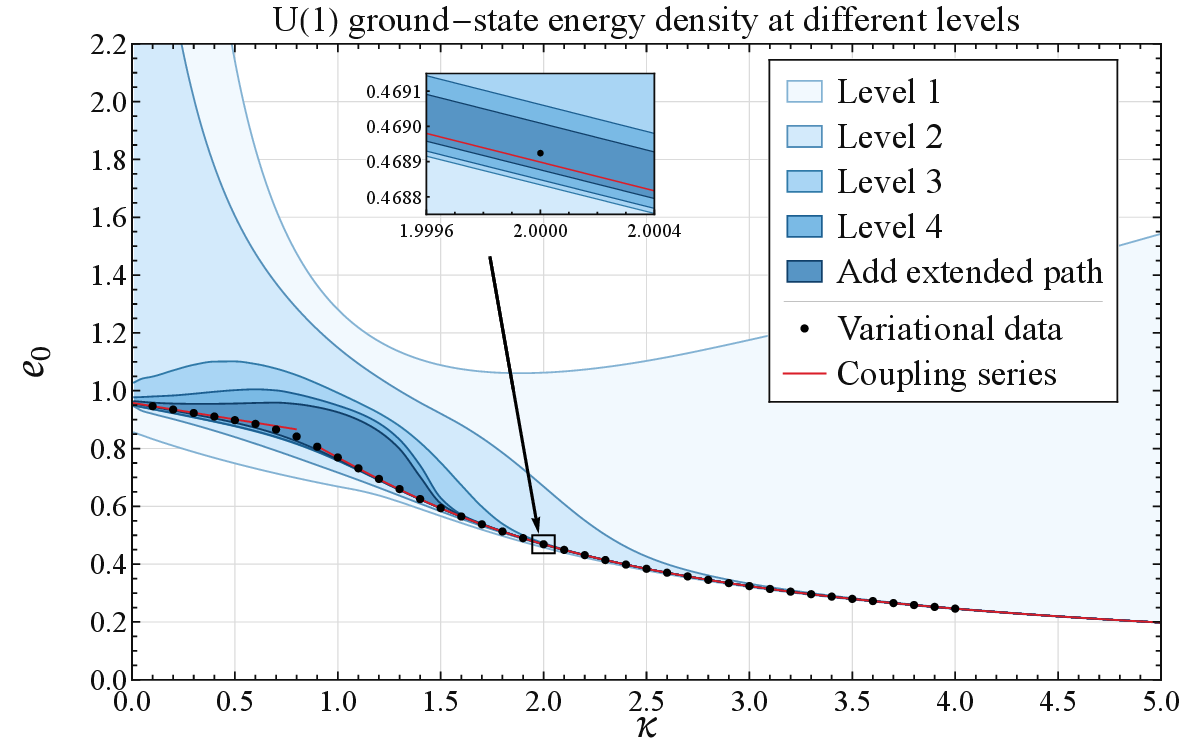}\label{fig:u1path-level}}%
\quad
  \subfigure[Comparing positivity matrices.]{%
    \includegraphics[width=0.48\textwidth]{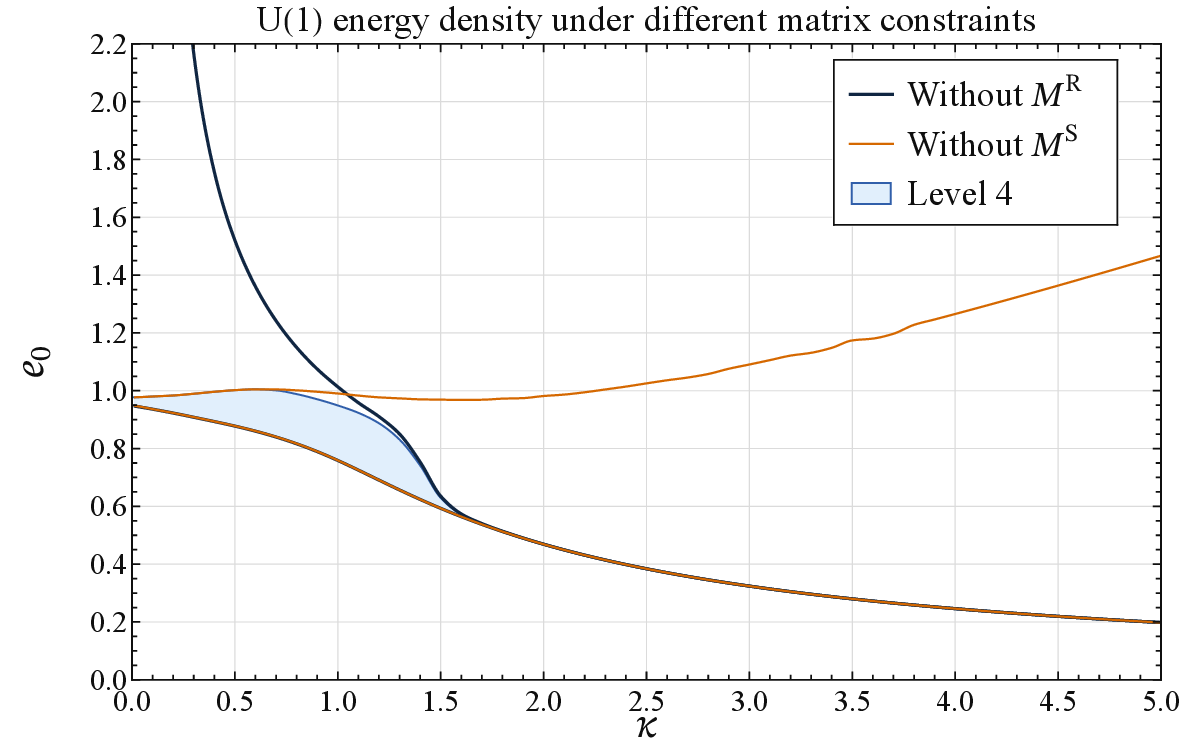}\label{fig:u1path-sector}}%
  \caption{Bounds on ground-state energy density in
    (2+1)D U(1) lattice YM theory.}
  \label{fig:U1GroundstateEnergy}
\end{figure*}

In Figure~\ref{fig:u1path-level}, we show how the bounds change as we increase the level $L$ of paths and add the extended paths. Clearly, the bounds show a pattern of convergence as the path set increases. Here, the level-4 paths are chosen as $\{P_{\text{cl}}^{(3)}, P_{\text{op}}^{(4)}, P_{\text{cl,RP1}}^{(3)}, P_{\text{cl,RP2}}^{(3)}, P_{\text{op,RP1}}^{(4)}\}$ (with $\{P_{\text{cl}}^{(2)}, P_{\text{op}}^{(3)}\}$ for $M^S$). 
After symmetry decomposition into the four 1D and one 2D irreducible representations of $D_4$ (the latter appearing with multiplicity two) and the two irreps of $Z_2$, the block dimensions are
\begin{equation}
	P_{\text{cl}}^{(3)} \; \xrightarrow{D_4}\; \{ 25, 23, 23, 24, 47 \} \,,
	\qquad
	P_{\text{op}}^{(4)}\; \xrightarrow{Z_2}\; \{ 66, 61 \} \,.
\end{equation}
After solving loop equations as discussed in Section~\ref{sec:loop-equations}, the number of independent variables is $961$. 
Upon adding the extended paths, the block dimensions and number of independent variables become
\begin{equation}
	P_{\text{cl}}^{(3)} \cup P_{\text{cl,ex}} \; \xrightarrow{D_4}\; \{49, 43, 43, 48, 91 \} \,,
	\quad
	P_{\text{op}}^{(4)} \cup P_{\text{op,ex}}\; \xrightarrow{Z_2}\; \{ 84, 76 \} \,,
	\quad
	\#\text{var}:7749\,.
\end{equation}
The bounds recieve a notable improvement with the extended paths added.

To understand the different roles of the positivity matrices, we compare different combinations of positivity matrices based on the level-4 paths, as shown in Figure~\ref{fig:u1path-sector}.
We can see that all positivity matrices contribute to improving the bounds.
A few patterns are observed:
\begin{itemize}
	\item The open paths $P_{\text{op}}^{(L)}$ are essential to improve the overall upper bound.
	\item The spectrum-selection matrices $M^S$ are essential to improve the upper bound at strong coupling.
	\item The reflection positivity matrices $M^R$ improve the upper bound at weak coupling.
\end{itemize}
Here we do not plot the upper bounds with only closed paths, because the upper bound is greater than 10, which is far from the exact value.
A clear observation is that the lower bounds have much better agreement than the upper bounds. This is a particular advantage of the bootstrap method. Other known methods, such as variational or coherent state methods, often give only upper bounds.
We give sample data points from our largest path set (level-4 plus extended paths, prior to the united-coupling constraints of Section~\ref{subsec:united-coupling}) compared with variational results~\cite{Bender:2020jgr}:
\begin{equation}
	\begin{tabular}{c|ccccccc}
		$\kappa$ & 0.1 & 0.5 & 1 & 1.5 & 2 & 3 & 4 \\ \hline
		variational method & 0.9466 & 0.8982 & 0.7691 & 0.5939 & 0.4689 & 0.3241 & 0.2461 \\
		lower bound & 0.9442 & 0.8893 & 0.7627 & 0.5934 & 0.4689 & 0.3241 & 0.2461 \\
		upper bound & 0.9588 & 0.9557 & 0.9257 & 0.6101 & 0.4690 & 0.3241 & 0.2461 \\
	\end{tabular}
	\nonumber
\end{equation}

At strong coupling, both lower and upper bounds are very precise; the gap in the range $\kappa\geq 3$ is less than $10^{-4}$. One can also directly compare the results with the variational data of black dots and strong and weak coupling expansions (red lines) \cite{Hamer:1992ic} in Figure~\ref{fig:u1path-level}.

We comment on the SDP solver used in this computation. For the level-1 and level-2 cases, the SDP system is simple and can be easily solved in \texttt{Mathematica} in few minutes. For the level-3 and level-4 cases, MOSEK \cite{mosek} can solve the problem in a few minutes. However, it encounters precision issues; in particular, the naive lower bounds in the weak-coupling region can exceed the weak-coupling expansion results, which is incorrect. It is interesting to note that such a precision problem of MOSEK was not encountered in bootstrapping Euclidean YM theory \cite{Kazakov:2024ool,Guo:2025fii}. To resolve this problem, we find that SDPB \cite{Simmons-Duffin:2015qma,Landry:2019qug} and SDPX \cite{Xu:2026frc} provide results with sufficient precision. We find that practically, SDPX is often $7\sim 8$ times faster than SDPB and uses only half of the memory.

\subsection{SU(2) lattice theory}
\label{sec:SU2Lattice}

We follow the same path choice as in the U(1) case. The dimensions of 
the matrices are the same as in Section~\ref{subsec:path-choice}. 
Before presenting the results we first point out some differences from U(1):
\begin{itemize}
	\item The operators have color indices and multi-trace operators appear in the system. The trace relation in Section~\ref{subsubsec:SU2adjugate} is used to reduce all variables to single trace ones.
	\item As in the single-plaquette model, the SU(2) gauge theory has a unique Hilbert space with no $Q$-sector degeneracy, so the spectral matrices $M^{S,\pm}$ in \eqref{eq:su2sectormatrix}--\eqref{eq:su2sectormatrix1} are not essential to improve the bounds at strong coupling. 
\end{itemize}

\begin{figure*}[t]
  \centering
  \subfigure[Comparing different levels.]{%
    \includegraphics[width=0.48\textwidth]{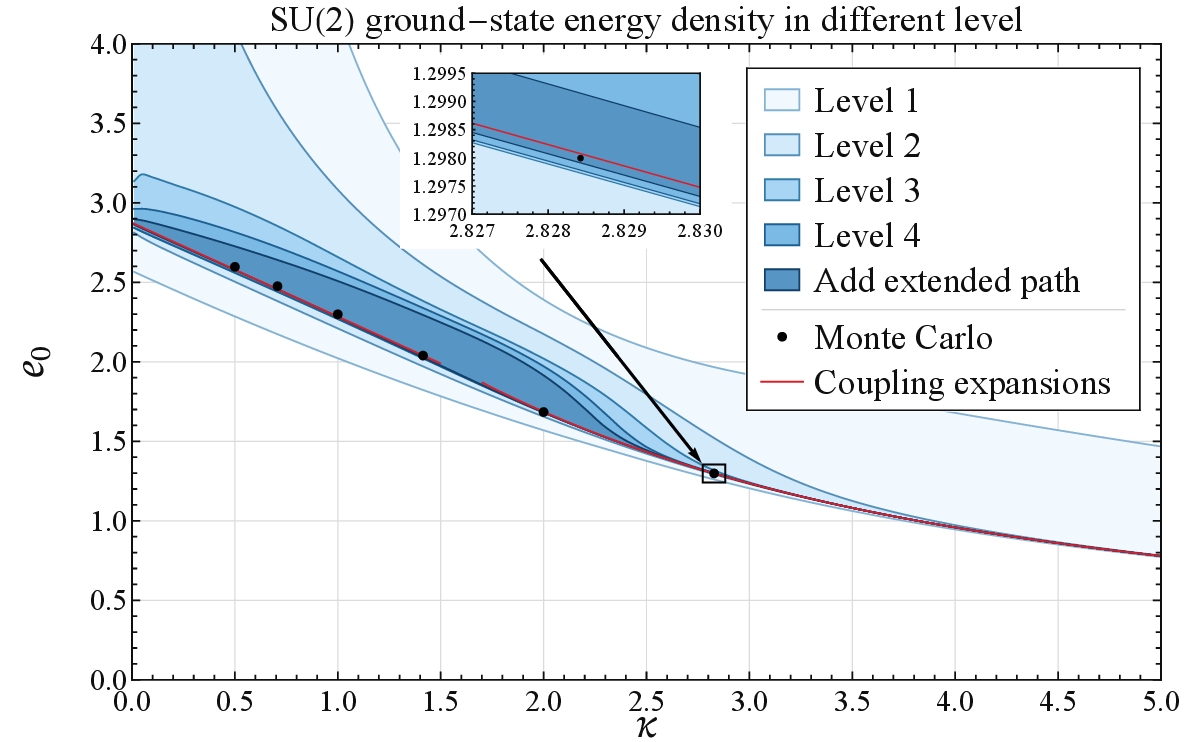}\label{fig:su2path1}}%
  \hfill
  \subfigure[Comparing positivity matrices.]{%
    \includegraphics[width=0.48\textwidth]{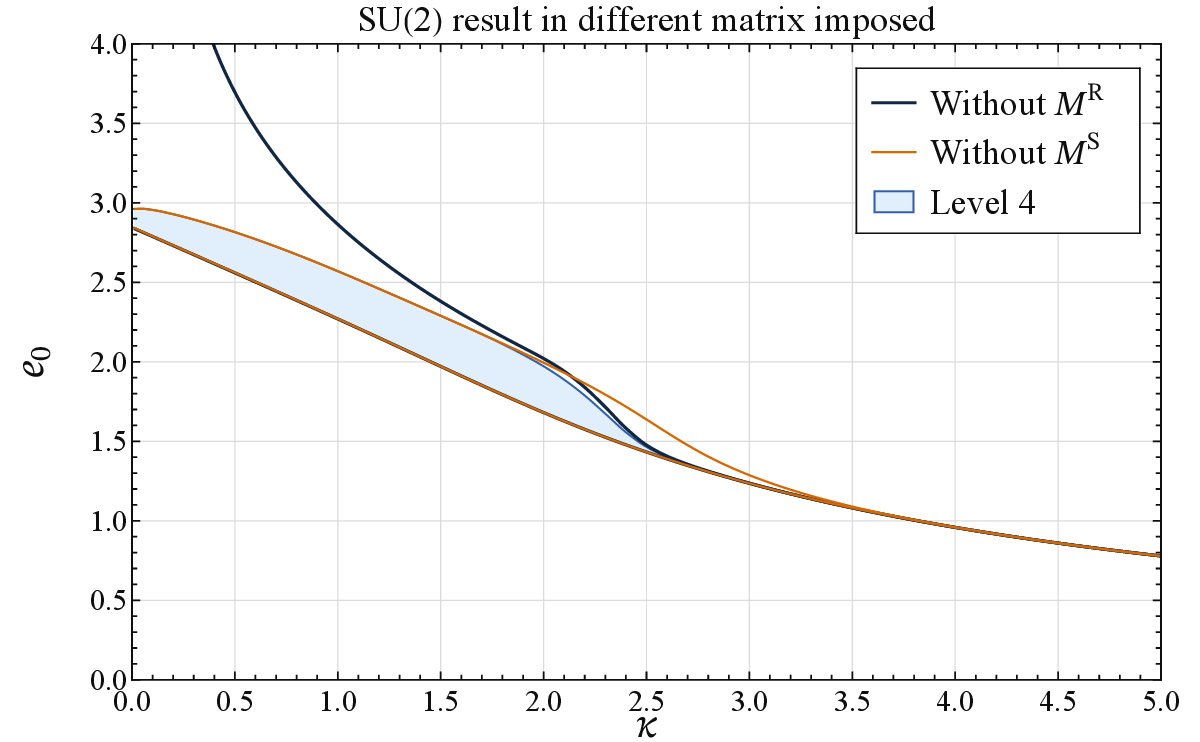} \label{fig:su2path2}}%
  \caption{Bounds on the ground-state energy density in
    (2+1)D SU(2) lattice gauge theory.}
  \label{fig:su2-plaquette-bounds}
\end{figure*}

In Figure~\ref{fig:su2path1}, we show how the bounds improve as we increase the paths. 
We also show the role of the positivity matrices in the SU(2) case in Figure~\ref{fig:su2path2}. Unlike in the U(1) case, the upper bound without $M^{S,\pm}$ is already very precise at strong coupling, although including $M^{S,\pm}$ still yields a noticeable improvement on the upper bound in the crossover region $2\leq\kappa\leq 3$.

The results are compared with the weak and strong-coupling expansions~\cite{Hamer:1992ic} (red lines), and the MC data~\cite{Hamer:1995zj} (black dots), 
with sample points from our level-4 plus extended path set (before united-coupling constraints) listed below:
\begin{equation}
	\begin{tabular}{c|cccccc}
		$\kappa$ & 0.5000 & 0.7071 & 1.0000 & 1.4142& 2.0000 & 2.8284 \\ \hline
		MC data & 2.5975 & 2.4756 & 2.2990 & 2.0392 & 1.6841 & 1.2980 \\
		lower bound & 2.5766 & 2.4558 & 2.2816 & 2.0290 & 1.6822 & 1.2979  \\
		upper bound & 2.7264 & 2.6408 & 2.5080 & 2.2946 & 1.9146 & 1.2992  \\
	\end{tabular}
	\nonumber
\end{equation}
The comparison shows that the lower bound is very precise, and the upper bound is precise at strong coupling. 

Practically, the complexity of the SDP system in SU(2) is similar to that in U(1), and they occupy similar memory and calculation time.

\subsection{United-coupling constraints}
\label{subsec:united-coupling}

In this subsection, we introduce a strategy to further improve the upper bound in the intermediate (non-perturbative) coupling region. The key idea is to unite the information of different couplings.

We first note that the Hamiltonian is a function of the coupling constant $\kappa$ and it can be separated into two parts:
\begin{align}
	H(\kappa)=\kappa V_E +\frac{1}{\kappa} V_M \,,
\end{align}
where $V_E$ and $V_M$ are the electric and magnetic operators of the Hamiltonian, respectively. The ground state and eigenvalue are also functions of $\kappa$: 
$\ket{\Omega(\kappa)}$ (normalized as $\langle\Omega(\kappa)|\Omega(\kappa)\rangle=1$) and $E_0(\kappa)=\bra{\Omega(\kappa)}H(\kappa)\ket{\Omega(\kappa)}$.

At a different coupling $\kappa' \neq \kappa$, the corresponding ground state is $\ket{\Omega(\kappa')}$, and we have
\begin{align}
	E_0(\kappa)=\bra{\Omega(\kappa)}H(\kappa)\ket{\Omega(\kappa)}
	\leq \bra{\Omega(\kappa')}H(\kappa)\ket{\Omega(\kappa')} \,,
\end{align}
since $\ket{\Omega(\kappa')}$ is in general not the ground state of $H(\kappa)$.
Introducing the reduced electric and magnetic densities as 
\begin{equation}
	w_E(\kappa)={1\over N_{\text{plaq}}}\bra{\Omega(\kappa)}V_E\ket{\Omega(\kappa)} \,, \qquad
	w_M(\kappa)={1\over N_{\text{plaq}}}\bra{\Omega(\kappa)}V_M\ket{\Omega(\kappa)} \,,
\end{equation}
we have
\begin{align}
	e_0(\kappa) = \kappa w_E(\kappa) +\frac{1}{\kappa} w_M(\kappa) \leq \kappa w_E(\kappa') +\frac{1}{\kappa} w_M(\kappa') \,,
	\label{eq:united-cons1}
\end{align}
which can be reorganized as
\begin{align}
	&e_0(\kappa) \leq {\kappa \over \kappa'} e_0(\kappa') + \kappa \Big(\frac{1}{\kappa^2}-\frac{1}{\kappa'^2}\Big) w_M(\kappa') \,, \label{eq:united-cons2}
	\\
	&e_0(\kappa) \leq{\kappa' \over \kappa} e_0(\kappa') - {1\over\kappa} \Big({\kappa'^2}-{\kappa^2}\Big) w_E(\kappa') \,.\label{eq:united-cons3}
\end{align}
This inequality connects the vacuum-energy density at different couplings; in particular, the results of $e_0(\kappa'), w_E(\kappa'), w_M(\kappa')$ provide information for the upper bound of $e_0(\kappa)$.

\begin{figure*}[t]
	\centering
	\subfigure[United constraints in U(1)]{%
	  \includegraphics[width=0.48\textwidth]{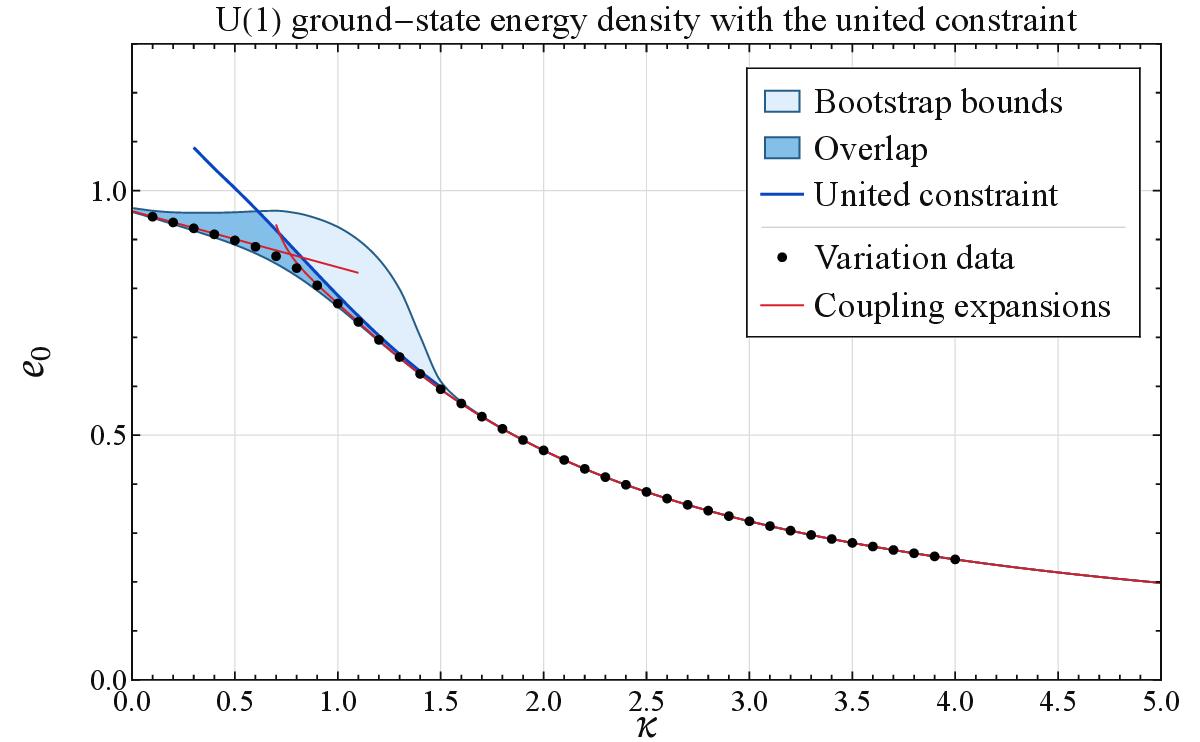}\label{fig:u1-united}}%
	\hfill
	\subfigure[United constraints in SU(2)]{%
	  \includegraphics[width=0.48\textwidth]{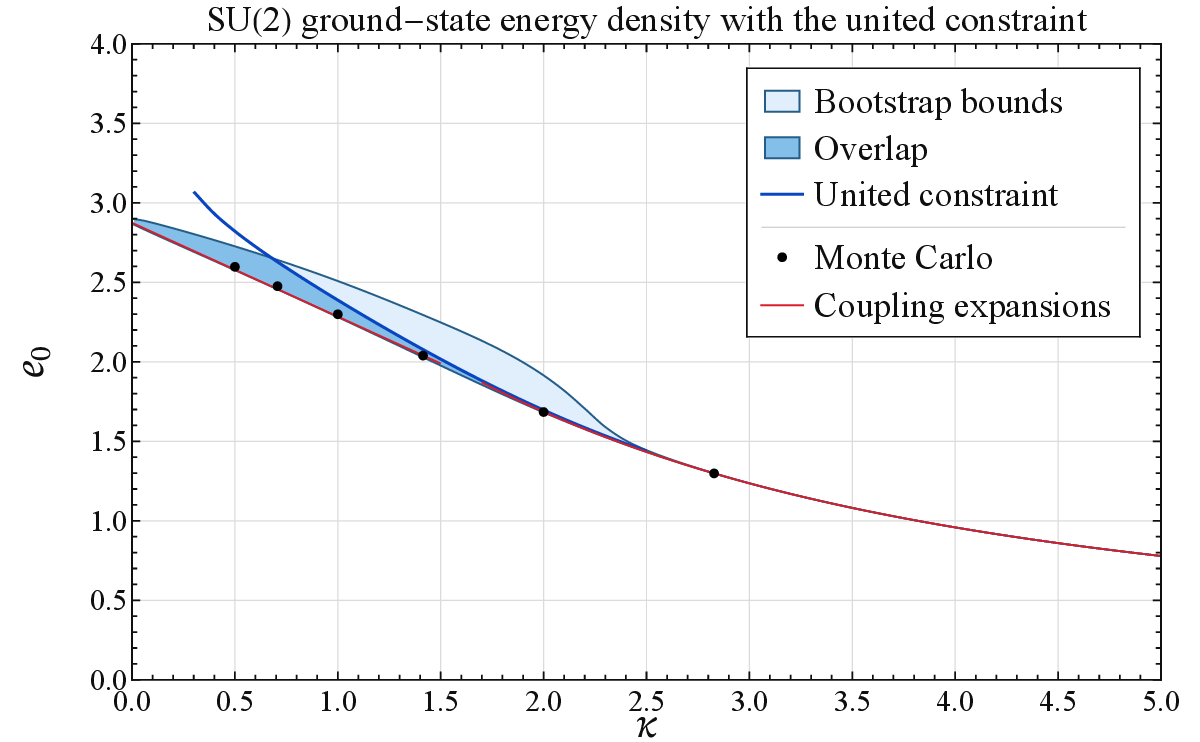} \label{fig:su2-united}}%
	\caption{Improved bounds by united-coupling constraints.}
	\label{fig:united-constraints}
  \end{figure*}

Since the bootstrap result is more precise in the strong-coupling limit, 
one can use a larger coupling point at $\kappa=\kappa_0$ to get the upper bound at smaller couplings $\kappa_n < \kappa_0$. In practice, this can be done as follows:
\begin{itemize}
\item
First, we choose a base point at strong coupling $\kappa_0$, which has a precise upper bound $e_0^{\rm up}(\kappa_0)$ on the ground state energy density $e_0(\kappa_0)$. 
\item 
Next, we consider a sequence of coupling points $\kappa\in\{\kappa_0, \kappa_{1}, \ldots, \kappa_n \}$, satisfying $\kappa_n < \ldots < \kappa_1 < \kappa_0$. For each coupling point $\kappa_i$ ($i=0,1,\ldots,n-1$), we generate the \emph{upper} bound $w_M^{\rm up}(\kappa_i)$ via bootstrap.
\item
The upper bound on $e_0(\kappa_1)$ can be obtained as follows:
\begin{align}
	e_0(\kappa_1) \leq {\kappa_1 \over \kappa_0} e_0^{\rm up}(\kappa_0)+{\kappa_1} \Big(\frac{1}{\kappa^2_{1}}- \frac{1}{\kappa^2_0}\Big)w_M^{\rm up}(\kappa_0) \mathrel \equiv e_0^{\rm up}(\kappa_1) \,,
\end{align}
where the inequality remains valid upon replacing the exact values $e_0(\kappa_0)$ and $w_M(\kappa_0)$ by their upper bounds because both coefficients $\kappa_1/\kappa_0$ and $\kappa_1(1/\kappa_1^2 - 1/\kappa_0^2)$ are positive for $\kappa_1 < \kappa_0$. Using $e_0^{\rm up}(\kappa_1)$ and $w_M^{\rm up}(\kappa_1)$ one similarly determines $e_0^{\rm up}(\kappa_2)$, and so on iteratively until $e_0^{\rm up}(\kappa_n)$. 
\item 
Combining this with the direct bootstrap upper bound $e_{0,{\rm boot}}^{\rm up}(\kappa_i)$, the overall valid upper bound at each $\kappa_i$ is $\min\!\big(e_{0,{\rm boot}}^{\rm up}(\kappa_i),\, e_0^{\rm up}(\kappa_i)\big)$.
\end{itemize}

In Figure~\ref{fig:united-constraints}, we show the bootstrap bounds from united constraints in U(1) and SU(2). The base point is chosen at $\kappa_0=2$ and $\kappa_0=2.5$ for U(1) and SU(2), respectively. One can see that the upper bounds are significantly improved in the intermediate coupling regions $0.6 \lesssim \kappa \lesssim 1.6$ for U(1) and $0.7 \lesssim \kappa \lesssim 2.5$ for SU(2) (whereas for larger $\kappa$ the direct bounds have already converged, and for smaller $\kappa$ the iterative bound exceeds the direct bootstrap upper bound due to the $1/\kappa$ amplification of the looseness in $w_M^{\rm up}$, so the direct bound remains tighter there).

Finally, we comment that in the above procedure, alternatively, one can compute the \emph{lower} bound $w_E^{\rm low}(\kappa_i)$ and use \eqref{eq:united-cons3}. The reason that both procedures give better bounds in the intermediate coupling region is as follows: because the plaquette operator is unitary and bounded, the bootstrap upper bound on $w_M(\kappa_i)$ (or equivalently the lower bound on $w_E(\kappa_i)$) is much tighter than the direct bootstrap upper bound on $e_0(\kappa_i)$, whose looseness mainly originates from the unbounded electric term $w_E$.

\section{Excited states: static-charge potential and mass gap}
\label{sec:bootstrap-excited-state}

In this section, we apply the bootstrap method to provide upper bounds on the static-charge potential and the mass gap as introduced in Section~\ref{sec:bootstrap-strategy}.

\subsection{Static-charge potential}
\label{subsec:static-charge-potential}

Although we consider pure gauge theories without matter fields, we can study the energy for a Wilson line $P(x\rightarrow y)$, which can be understood as the potential energy between \emph{static} charge particles at the endpoints of the Wilson line. 
In non-abelian gauge theory, this can be understood as the quark-antiquark potential. We denote the static charge potential as $\Delta_{q \bar q}$.

As discussed in Section~\ref{sec:bootstrap-strategy}, an upper bound on the static-charge potential is determined by \eqref{eq:Delta1-upper-bound-open}, which can be rewritten as a positivity condition:
\begin{equation}\label{eq:Delta-qqbar}
M_{ij}^{\Delta_{q \bar q}} : = \bra{\Omega} {\rm tr}(P_i^\dagger [H, P_j]) \ket{\Omega} - \Delta_{q \bar q} \, \bra{\Omega} {\rm tr}(P_i^\dagger P_j) \ket{\Omega} \,, \qquad M^{\Delta_{q \bar q}} \succeq 0 \,,
\end{equation}
where $\{P_i\}$ is a set of open paths. Note that this condition is a generalization (stronger condition) of the ground-state positivity \eqref{eq:M-G-psd}.

Depending on the choice of $P(x\rightarrow y)$, $\Delta_{q \bar q}$ is in general a function of $|y-x|$ which contains information about the spatial dependence of the potential. Below we focus on the potential for the sector of Wilson lines $P(x\rightarrow y)$ with $y-x=a$. 

\paragraph{Single-plaquette case.}

We begin with the solvable single-plaquette models.
As a first simple example, let us consider the single path $P=U_l$. We have:
\begin{align}
\text{U(1)}:\quad	&\bra{\Omega}U^\dagger_l U_l \ket{\Omega}=1
\,, \qquad\quad
\bra{\Omega}U^\dagger_l [H,U_l] \ket{\Omega}=\kappa \langle E_l\rangle+\frac{\kappa}{2} =\frac{\kappa}{2} \,,
\\
\text{SU(2)}:\quad &\frac{1}{2}\bra{\Omega}\text{tr}(U^\dagger_l U_l) \ket{\Omega}=1
\,,\quad
\frac{1}{2}\bra{\Omega}\text{tr}(U^\dagger_l [H,U_l] )\ket{\Omega}=\frac{\kappa }{2}\langle \text{tr}(E_l)\rangle+\frac{3\kappa}{8}=\frac{3\kappa}{8} \,.
\end{align}
Using \eqref{eq:Delta-qqbar}, we obtain the following bounds:
\begin{equation}\label{eq:rough-bound}
\text{U(1):\quad} \Delta_{q \bar q} \leq \frac{\kappa}{2}
\,,\qquad
\text{SU(2):\quad} \Delta_{q \bar q} \leq \frac{3\kappa}{8} \,.
\end{equation}
The above provides only a very rough bound.
To improve the bounds, we extend the set of open paths to:
\begin{equation}\label{eq:u1-open-path-sp}
\{P_i\}=\left\{
\begin{array}{@{}l@{}}
\adjustbox{valign=c}{\begin{tikzpicture}[scale=0.7]
  \draw[midarrow] (0,0)--(1,0);
  \draw[fill=white] (0,0) circle (0.05);
  \draw[fill=white] (1,0) circle (0.05);
\end{tikzpicture}},\quad
\adjustbox{valign=c}{\begin{tikzpicture}[scale=0.7]
  \draw[midarrow] (0,0)--(1,0);
  \draw[red,->,>=Triangle] (0,0)--(0.25,0);
  \draw[fill=white] (0,0) circle (0.05);
  \draw[fill=white] (1,0) circle (0.05);
\end{tikzpicture}},\quad
\adjustbox{valign=c}{\begin{tikzpicture}[scale=0.7]
  \draw[midarrow] (0,0)--(1,0);
  \draw[red,->,>=Triangle] (0,0)--(0.34,0);
  \draw[red,->,>=Triangle] (0,0)--(0.21,0);
  \draw[fill=white] (0,0) circle (0.05);
  \draw[fill=white] (1,0) circle (0.05);
\end{tikzpicture}},\quad
\adjustbox{valign=c}{\begin{tikzpicture}[scale=0.7]
  \draw (0,0)--(0,1);
  \draw[midarrow] (0,1)--(1,1);
  \draw (1,1)--(1,0);
  \draw[fill=white] (0,0) circle (0.05);
  \draw[fill=white] (1,0) circle (0.05);
\end{tikzpicture}},
\\[6pt]
\adjustbox{valign=c}{\begin{tikzpicture}[scale=0.7]
  \draw (0,0)--(0,1);
  \draw[midarrow] (0,1)--(1,1);
  \draw (1,1)--(1,0);
  \draw[red,->,>=Triangle] (0,0)--(0.25,0);
  \draw[fill=white] (0,0) circle (0.05);
  \draw[fill=white] (1,0) circle (0.05);
\end{tikzpicture}},\quad
\adjustbox{valign=c}{\begin{tikzpicture}[scale=0.7]
  \draw (0,0)--(0,1);
  \draw[midarrow] (0,1)--(1,1);
  \draw (1,1)--(1,0);
  \draw[red,->,>=Triangle] (0,0)--(0,0.25);
  \draw[fill=white] (0,0) circle (0.05);
  \draw[fill=white] (1,0) circle (0.05);
\end{tikzpicture}},\quad
\adjustbox{valign=c}{\begin{tikzpicture}[scale=0.7]
  \draw[midarrow] (0,0)--(1,0);
  \draw (1,0)--(1,1)--(0,1)--(0,0.18)--(0.84,0.18);
  \draw[fill=white] (0,0) circle (0.05);
  \draw[fill=white] (0.84,0.18) circle (0.05);
\end{tikzpicture}},\quad
\adjustbox{valign=c}{\begin{tikzpicture}[scale=0.7]
  \draw[midarrow] (0,0)--(1,0);
  \draw (1,0)--(1,1)--(0,1)--(0,0.18)--(0.84,0.18);
  \draw[red,->,>=Triangle] (0,0)--(0.25,0);
  \draw[fill=white] (0,0) circle (0.05);
  \draw[fill=white] (0.84,0.18) circle (0.05);
\end{tikzpicture}},\quad
\adjustbox{valign=c}{\begin{tikzpicture}[scale=0.7]
  \draw[midarrow] (0,0)--(1,0);
  \draw (1,0)--(1,1)--(0,1)--(0,0.18)--(0.84,0.18);
  \draw[red,->,>=Triangle] (0,0.18)--(0.25,0.18);
  \draw[fill=white] (0,0) circle (0.05);
  \draw[fill=white] (0.84,0.18) circle (0.05);
\end{tikzpicture}}
\end{array}
\right\} \,,
\end{equation}
and impose the positivity matrix $M^{\Delta_{q \bar q}} \succeq0$ as in \eqref{eq:Delta-qqbar}. This is combined with the Hermitian, ground-state and sector-selection matrices, and in total we have: 
\begin{equation}
M^H\succeq 0, \qquad M^G\succeq 0,\qquad M^{S}\succeq 0 , \qquad M^{\Delta_{q \bar q}} \succeq0 \,,
\end{equation}
where $M^H$, $M^G$ and $M^S$ follow the path choice in \eqref{eq:single-path-choice}, and $M^S_{Q=0}$ is only used for U(1) single-plaquette case.
We scan the value of $\Delta_{q \bar q}$ for the feasible region and obtain the upper bound of the static-charge potential.

\begin{figure*}[t]
    \centering
  \subfigure[$\Delta_{q \bar q}$ in U(1) single-plaquette]{%
    \includegraphics[width=0.48\textwidth]{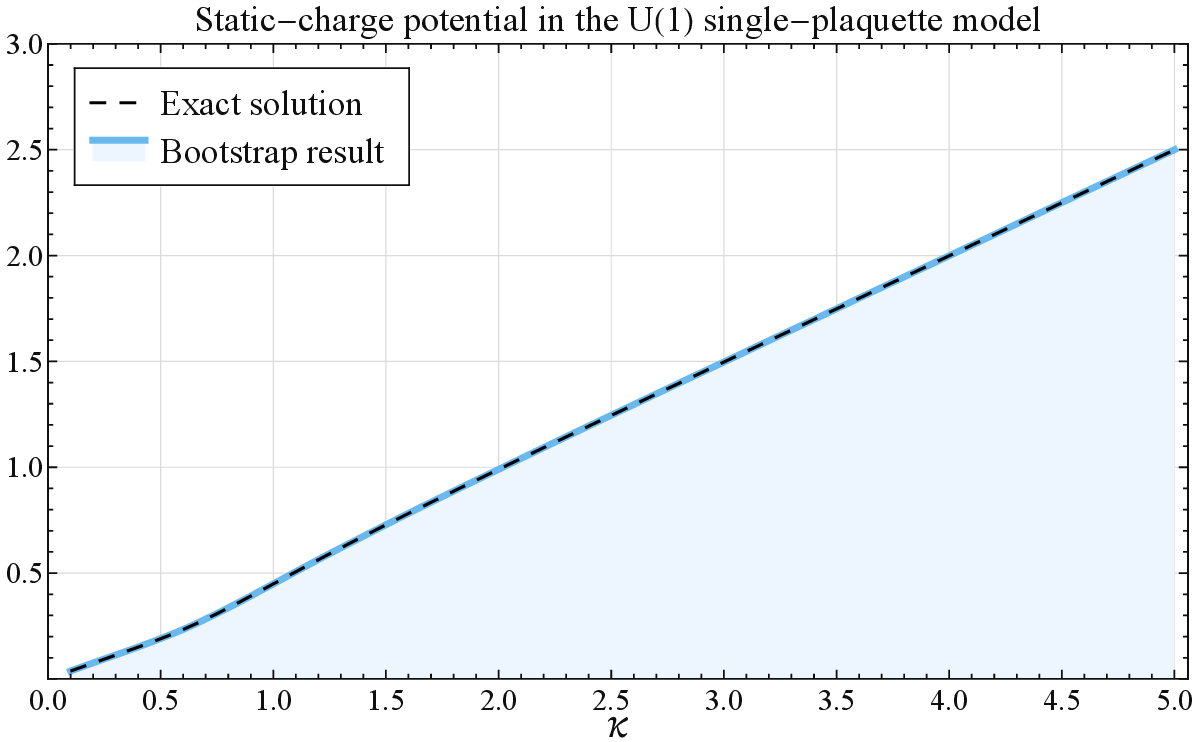}\label{fig:u1single-open-excited}}%
  \hfill
  \subfigure[$\Delta_{q \bar q}$ in SU(2) single-plaquette]{%
    \includegraphics[width=0.48\textwidth]{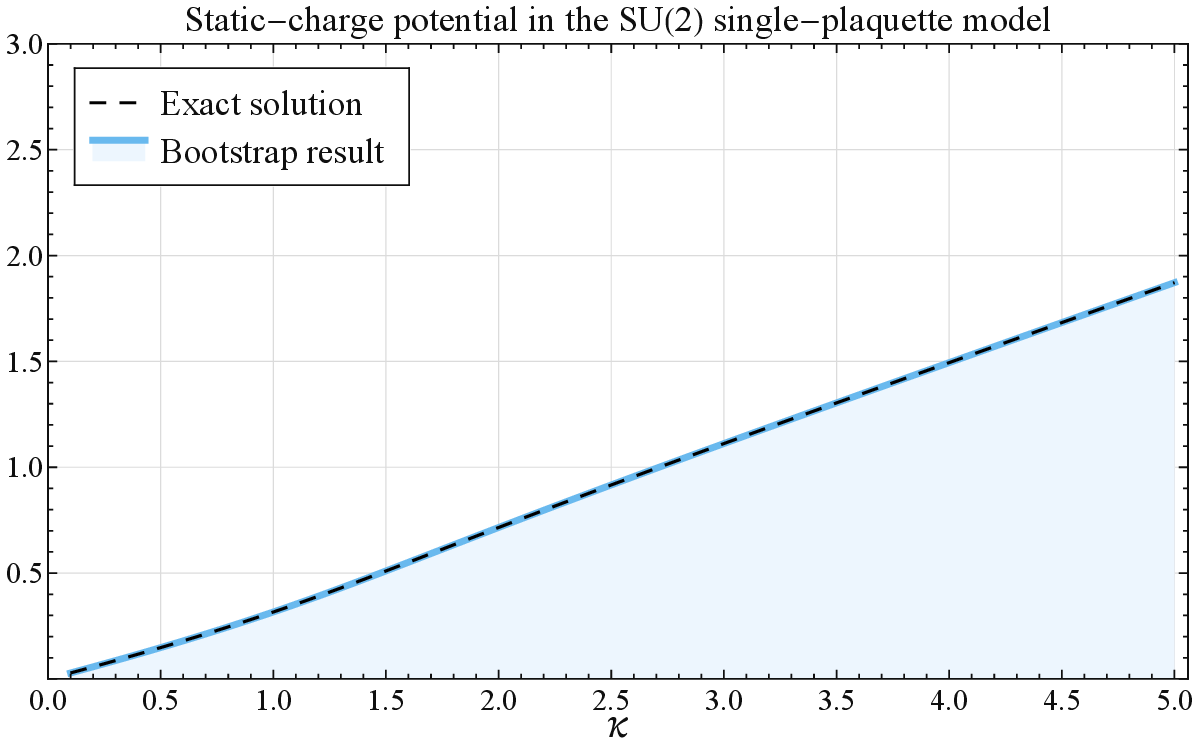}\label{fig:su2single-open-excited}}%
  \caption{Static-charge energy in U(1) and SU(2) single-plaquette cases.}
  \label{fig:single-plaquette-qqbar}
\end{figure*}

The upper bounds of the static-charge potential in U(1) and SU(2) are shown in Figure~\ref{fig:single-plaquette-qqbar}. 
We see they agree closely with the precise values (black dashed curves), see Appendix~\ref{app:single-plaquette-static-charge} for the discussion of precise values.

\paragraph{U(1) and SU(2) YM theory.}

Next we generalize the above procedure to YM theories. The path operators are as discussed in Section~\ref{subsec:path-choice}. Exactly following Section~\ref{subsec:U1-YM-ground} and \ref{sec:SU2Lattice}, we use the previous largest path set (level-4 plus extended paths) to construct the Hermitian, ground-state, reflection-positivity and sector-selection matrices:
\begin{equation}
M^H\succeq 0, \qquad M^G\succeq 0, \qquad M^R\succeq 0, \qquad M^S \succeq 0 \,.
\end{equation}
To construct the static potential positivity matrix $M^{\Delta_{q \bar q}}$ in \eqref{eq:Delta-qqbar}, we choose the set of open-path operators $P_{\text{op}}^{(4)} \cup P_{\text{op,ex}}$. 
Note that $M^{\Delta_{q \bar q}}\succeq 0$ automatically implies the open-path ground-state condition $ M^G|_{P^{(4)}_{\text{op}} \cup P_{\text{op,ex}}}\succeq 0$, so that latter can be excluded in practice.

\begin{figure*}[t]
    \centering
  \subfigure[$\Delta_{q \bar q}$ in U(1) YM]{%
    \includegraphics[width=0.48\textwidth]{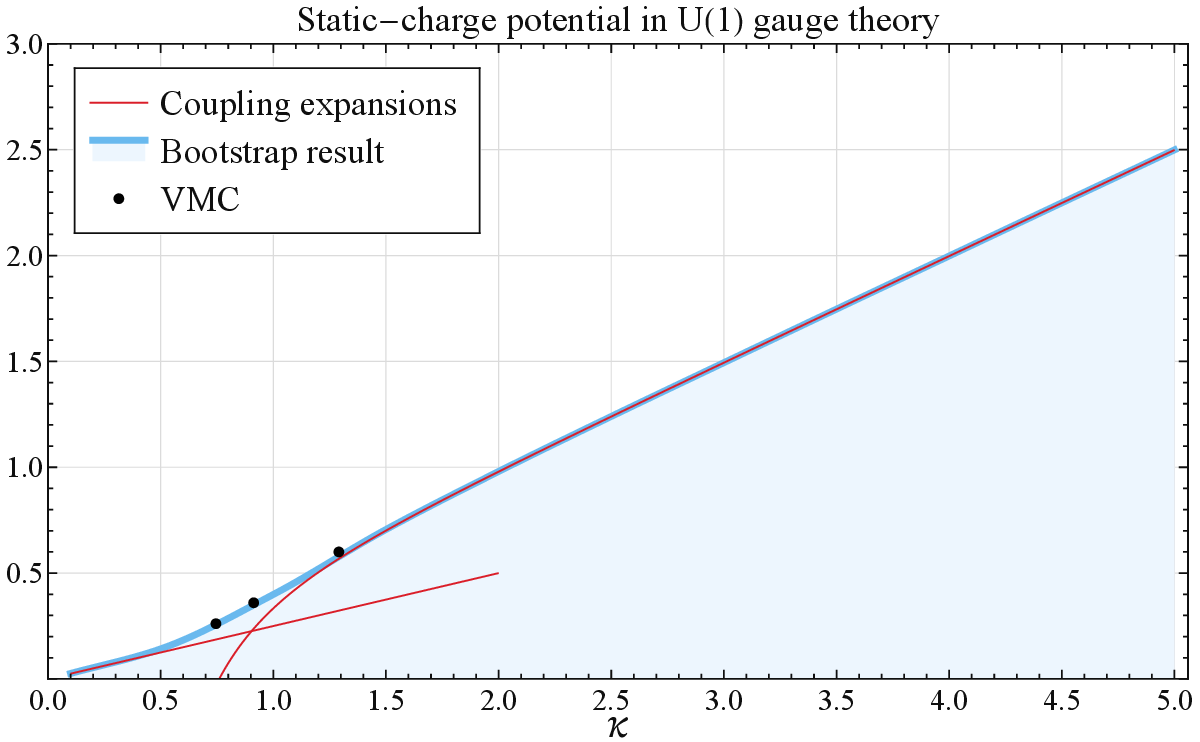}\label{fig:u1excited}}%
  \hfill
  \subfigure[$\Delta_{q \bar q}$ in SU(2) YM]{%
    \includegraphics[width=0.48\textwidth]{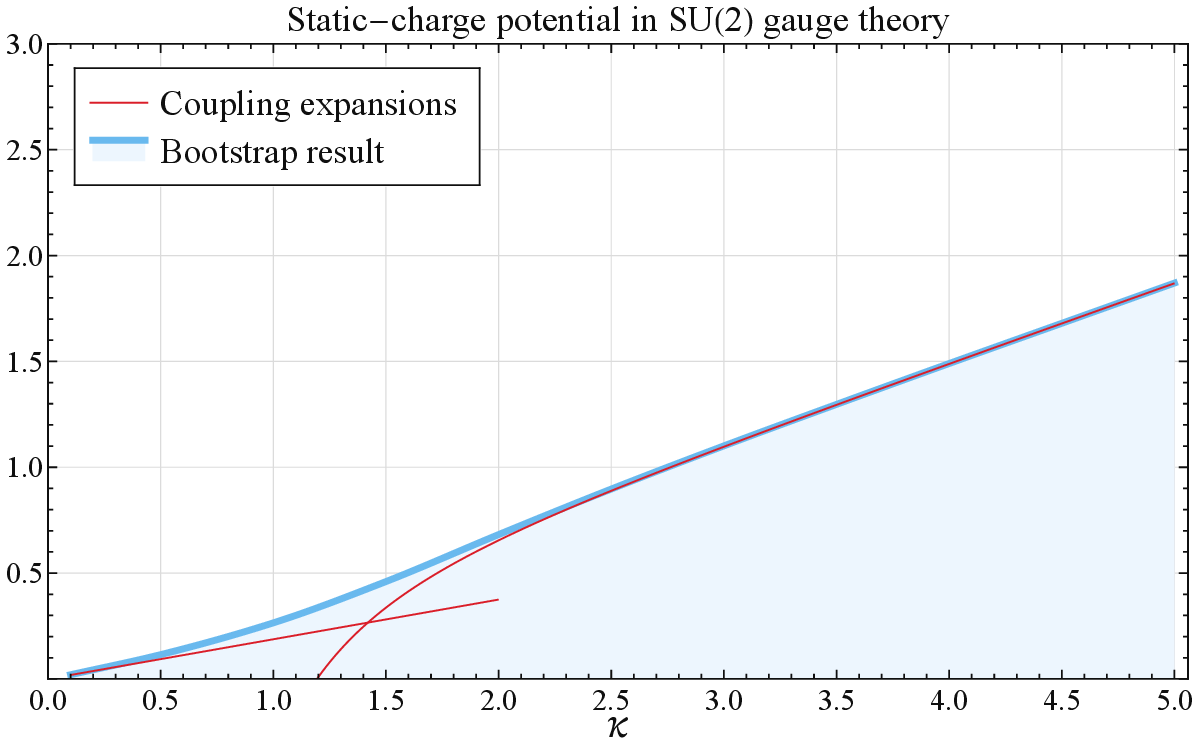}\label{fig:su2excited}}%
  \caption{Static-charge energy in U(1) and SU(2) YM theory.}
  \label{fig:u1su2-qqbar}
\end{figure*}

In Figure~\ref{fig:u1su2-qqbar}, we plot the upper bounds of $\Delta_{q \bar q}$ for both U(1) and SU(2) YM theories and compare them with the strong and weak coupling expansion (red lines); see Appendix~\ref{app:strong-weak-expansions}.
In the U(1) case, the black dots are the variational Monte Carlo (VMC) \cite{Koonin:1986cv} data.

\subsection{Mass gap: U(1) case}

The mass gap $\Delta_{\rm glueball}$ corresponding to gauge-singlet excitation as discussed in Section~\ref{sec:bootstrap-strategy}, and one needs to consider gauge-invariant operators. Using \eqref{eq:Delta1-upper-bound} we have the positivity matrix:
\begin{equation}\label{eq:massgap-psd}
M_{ij}^{\Delta_{\rm massgap}} : = \bra{\Omega} {\cal O}_i^\dagger [H, {\cal O}_j] \ket{\Omega}
- 	\Delta_{\rm massgap} \, \Big[\bra{\Omega} {\cal O}_i^\dagger {\cal O}_j \ket{\Omega} - \bra{\Omega} {\cal O}_i^\dagger \ket{\Omega}\bra{\Omega} {\cal O}_j \ket{\Omega} \Big] \,, \  M^{\Delta_{\rm massgap}} \succeq 0 \,,
\end{equation}
where ${\cal O}_i$ is a set of gauge-invariant operators.

Here a major inconvenience is the quadratic term $\bra{\Omega} {\cal O}_i^\dagger \ket{\Omega}\bra{\Omega} {\cal O}_j \ket{\Omega}$. 
One could use an approximate relaxation method to remove the quadratic term as in large-$N$ theory~\cite{Kazakov:2022xuh}.
Below we consider a different approach: by choosing the operators properly such that the quadratic term can be removed. 
As we will see, the U(1) and SU(2) require very different treatment, and in this subsection we consider the U(1) case.
We will first consider single-plaquette U(1) model as testing ground, then apply to the YM theory.

\paragraph{Single-plaquette U(1).}

In U(1), since there is no color index, the path operators are gauge invariant. Consider the operator choice in \eqref{eq:u1path-SP}.
They can be decomposed into two representations according to the parity: $\{{\cal O}^{+}, {\cal O}^{-}\}$  with dimensions \{7, 6\}, respectively. The first is the identity representation, while the second satisfies $\bra{\Omega} {\cal O}^{-}_i \ket{\Omega}=0$. 
To avoid quadratic terms in \eqref{eq:massgap-psd}, we consider only the ${\cal O}^{-}$ operators to construct the massgap matrix, giving
\begin{equation}\label{eq:massgap-psd-simple}
	M_{ij}^{\Delta^-_{\rm massgap}} : = \bra{\Omega} ({\cal O}^-_i)^\dagger [H, {\cal O}^-_j] \ket{\Omega}
	- 	\Delta_{\rm massgap} \, \Big(\bra{\Omega} ({\cal O}^-_i)^\dagger {\cal O}^-_j \ket{\Omega} \Big) \,,
\end{equation}
without quadratic terms.
Together, we also impose the Hermitian, ground-state and sector-selection positivity constraints $M^H, \ M^G, \ M^S \succeq 0$ as before.

\begin{figure*}[t]
    \centering
  \subfigure[Mass gap in U(1) single-plaquette]{%
    \includegraphics[width=0.48\textwidth]{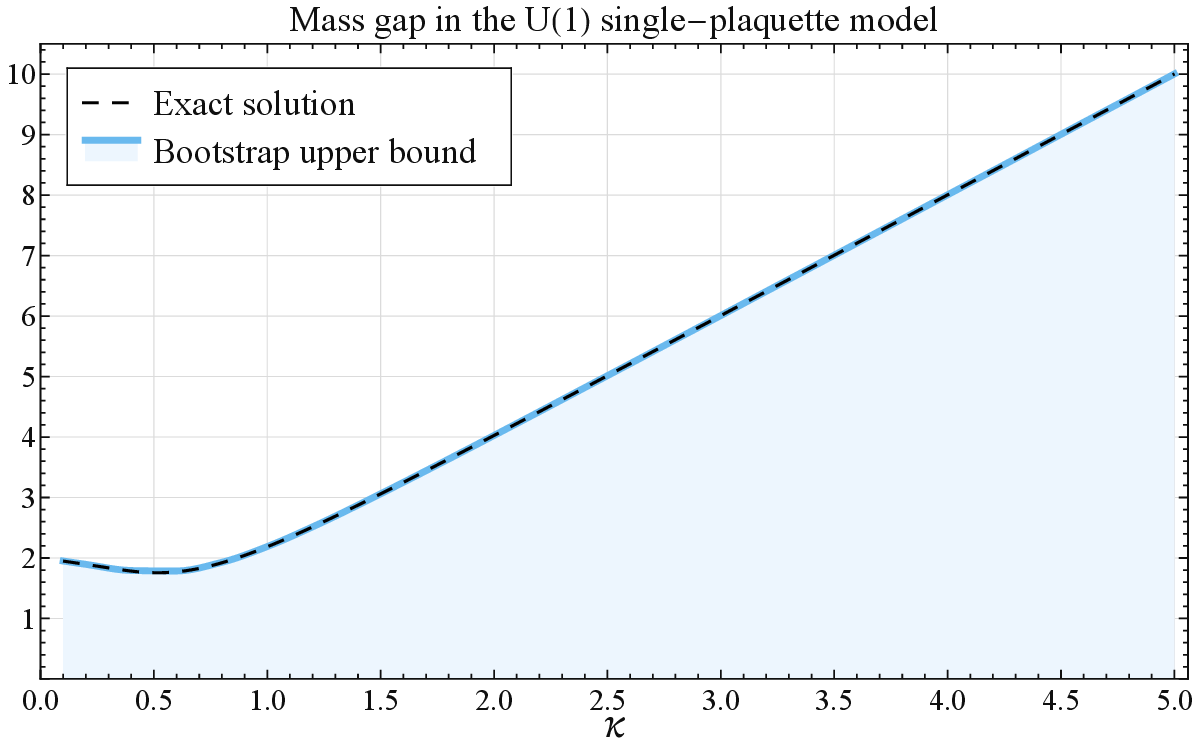}\label{fig:u1single-closed-excited}}%
  \hfill
  \subfigure[Mass gap in (2+1)D U(1) YM]{%
    \includegraphics[width=0.48\textwidth]{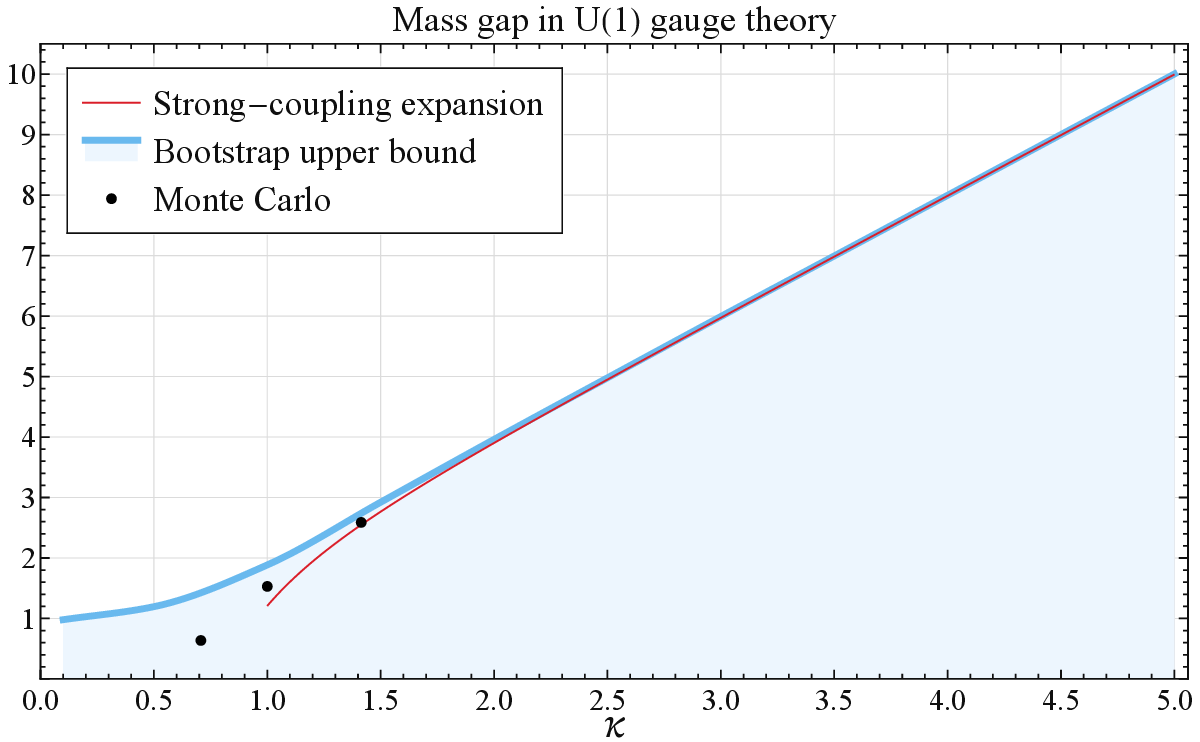}\label{fig:u1massgap}}%
  \caption{Upper bounds on the mass gap in the U(1) single-plaquette model and U(1) YM theory.}
  \label{fig:single-closed-excitedstate}
\end{figure*}

We scan the feasible region for the mass gap $\Delta_{\rm massgap}$ which provides an upper bound for the mass gap.
The resulting bound is shown in Figure~\ref{fig:u1single-closed-excited}. The blue shaded region gives the bootstrap result, and it matches nicely with the analytic solution (black dashed line), given by $E_{1,\mathrm{SP},Q=0}^{\mathrm{U(1)}}-E_{0,\mathrm{SP},Q=0}^{\mathrm{U(1)}}$ in \eqref{eq:u1-single-energy}.

\paragraph{U(1) YM theory.}

We apply the similar treatment as in the single-plaquette model.
Consider the closed path choice $P_{\text{cl}}^{(3)}$ as discussed in Section~\ref{sec:closed-path}. In U(1), these closed path operators are gauge invariant. After symmetry decomposition, we have the dimensions $\{25,23,23,24,47\}$. Except for the first (identity) representation, the remaining representations of dimensions $\{23,23,24,47\}$ all have zero vacuum expectation value. Thus we use these paths to construct the glueball matrices $M^{\Delta_{\rm massgap}}$ as in \eqref{eq:massgap-psd-simple}, without any quadratic term.

Together with the Hermitian, ground-state and sector-selection positivity constraints: $M^H, \ M^G, \ M^R, \ M^S \succeq 0$, using the previous largest path set (level-4 plus extended paths), we scan the feasible region of the mass gap $\Delta_{\rm massgap}$.
The resulting upper bound for the mass gap is shown in Figure~\ref{fig:u1massgap}. The red line is the strong coupling expansion given in \eqref{eq:u1-strong-massgap}, 
and black dots are MC data \cite{Hamer:2000iz}.
We observe a good match for the $\kappa >1.5$ region.

Before ending the U(1) case, an important comment is in order.
In the above analysis, we exclude the identity representation (${\cal O}^{+}$ in the single-plaquette model, or the trivial $D_4$ representation in YM theory) and retain only the non-trivial sectors with vanishing vacuum expectation value.  This is justified in (2+1)D U(1) because the lowest glueball excitation has $J^{PC}=0^{--}$~\cite{Polyakov:1976fu,Hamer:1992ic,Hamer:2000iz}, generated by antisymmetric operators such as $\mathcal{O}_A\propto U_{\Box}-U^\dagger_{\Box}$ (in the weak-coupling limit reducing to the single pseudoscalar magnetic field $B=F_{12}$), 
which lies in the ${\cal O}^{-}$ sector. 
In (2+1)D SU(2), by contrast, color confinement forbids a single-gluon physical state and pseudoreality implies ${\rm tr}(W)={\rm tr}(W^\dagger)$ (so all glueballs have $C=+1$); the lowest glueball excitation is $J^{PC}=0^{++}$~\cite{Hamer:1992ic,Teper:1998te,Athenodorou:2016ebg}, generated by the symmetric operator $\mathcal{O}_S\propto {\rm tr}(U_{\Box}+U^\dagger_{\Box})=2\,{\rm tr}(U_{\Box})$ in the identity representation. Consequently, restricting to non-trivial representations in SU(2) would only bound higher-symmetry sectors and cannot converge to the true mass gap.

\subsection{Mass gap: SU(2) case}

The SU(2) theory is more complicated than the U(1) case: besides the above mentioned sector issues of glueball excitation, the closed-path operators in SU(2) are not gauge invariant and the product of single-trace gauge-invariant operators gives rise to double-trace operators. 
To deal with these issues, we will use a different strategy.

We first resolve the issue of quadratic terms.
Rather than using \eqref{eq:Delta1-rel0}, we use the following relation:
\begin{equation}
	\bra{\Omega} [H,{\cal O}]^\dagger [H,{\cal O}] \ket{\Omega}
	- \Delta_1\,\bra{\Omega} {\cal O}^\dagger [H,{\cal O}] \ket{\Omega}
	= \sum_{n=1}^{\infty} (E_n-E_0)(E_n-E_0-\Delta_1)\,|\bra{\psi_n}{\cal O}\ket{\Omega}|^2
	\geq 0 \,,
\end{equation}
in which the vacuum ($n=0$) contribution vanishes identically, so no quadratic subtraction term $|\bra{\Omega}{\cal O}\ket{\Omega}|^2$ appears.
Expanding ${\cal O} = \sum_i c_i {\cal O}_i$ in a basis of gauge-invariant operators $\{{\cal O}_i\}$ gives the linear positivity matrix (denoted by $\widetilde{M}^{\Delta_{\rm massgap}}$)
\begin{equation}\label{eq:massgap-linear-general}
	\big(\widetilde{M}^{\Delta_{\rm massgap}}\big)_{ij}
	:= \bra{\Omega} [H,{\cal O}_i]^\dagger [H,{\cal O}_j] \ket{\Omega}
	- \Delta_{\rm massgap}\,\bra{\Omega} {\cal O}_i^\dagger [H,{\cal O}_j] \ket{\Omega} \,,
	\quad
	\widetilde{M}^{\Delta_{\rm massgap}} \succeq 0 \,.
\end{equation}

Next, given single-trace gauge-invariant operators ${\cal O}_i$, there are naturally double-trace operators in \eqref{eq:massgap-linear-general}. 
Our idea is to rewrite \eqref{eq:massgap-linear-general} in a single-trace path-sewing form, analogous to the matrix \eqref{eq:Delta-qqbar}.
To achieve this, we use the SU(2) adjugate relation ${\rm tr}(A)\mathds{1} = A + {\rm adj}(A)$ in \eqref{eq:adj_identity2}, where $A$ is a closed path operator. 
A given set of closed-path operators $\{P_{i}\}$ carry open color indices and the corresponding gauge-invariant single-trace operators are ${\cal O}_i := {\rm tr}(P_{i})$.
Using the color-invariance property of $H$ (${\rm tr}([H,P_{i}]) = [H,{\rm tr}(P_{i})]$), we define
\begin{align}
	\widetilde{P}_i &:= P_{i} + {\rm adj}(P_{i}) = {\cal O}_i\,\mathds{1} \,, \\
	{\cal P}_i &:= [H,P_{i}] + {\rm adj}([H,P_{i}]) = [H,\widetilde{P}_i] = [H,{\cal O}_i]\,\mathds{1} \,. \label{eq:calP-def}
\end{align}
Since both $\widetilde{P}_i$ and ${\cal P}_i$ are proportional to the $2\times 2$ identity matrix $\mathds{1}$, taking the color trace gives
\begin{align}
	&{\rm tr}({\cal P}_i^\dagger {\cal P}_j)
	= 2\,[H,{\cal O}_i]^\dagger [H,{\cal O}_j] \,, \\
	&{\rm tr}\big(\widetilde{P}_i^\dagger [H,\widetilde{P}_j]\big)
	= {\rm tr}(\widetilde{P}_i^\dagger {\cal P}_j)
	= 2\,{\rm tr}(P_{i}^\dagger {\cal P}_j)
	= 2\,{\cal O}_i^\dagger [H,{\cal O}_j] \,.
\end{align}
The matrix \eqref{eq:massgap-linear-general} can be rewritten as the single-trace positivity matrix:
\begin{align}\label{eq:Delta-massgap-direct}
	\big(\widetilde{M}^{\Delta_{\rm massgap}}\big)_{ij}
	&:= {1\over2}\bra{\Omega} {\rm tr}({\cal P}_i^\dagger {\cal P}_j) \ket{\Omega}
	- {1\over2}\Delta_{\rm massgap}\,\bra{\Omega} {\rm tr}\big(\widetilde{P}_i^\dagger [H,\widetilde{P}_j]\big) \ket{\Omega} \nonumber\\
	&\phantom{:}= {1\over2}\bra{\Omega} {\rm tr}({\cal P}_i^\dagger {\cal P}_j) \ket{\Omega}
	- \Delta_{\rm massgap}\,\bra{\Omega} {\rm tr}(P_{i}^\dagger {\cal P}_j) \ket{\Omega} \,.
\end{align}
We also define the new ground-state positivity matrix  
\begin{equation}
(\widetilde{M}^G)_{ij} = \bra{\Omega}{\rm tr}(P_{i}^\dagger {\cal P}_j)\ket{\Omega}\,, 
\qquad \widetilde{M}^G \succeq 0\,,
\end{equation}
which is Hermitian once the Hamiltonian loop equations $\bra{\Omega}[H,\cdot]\ket{\Omega}=0$ are imposed, or can be manifestly symmetrized as ${1\over2}(\bra{\Omega}{\rm tr}(P_{i}^\dagger {\cal P}_j + {\cal P}_i^\dagger P_{j})\ket{\Omega}$).
Note that $\widetilde{M}^{\Delta_{\rm massgap}}\succeq 0$ does not imply $\widetilde{M}^G\succeq 0$; imposing $\widetilde{M}^G\succeq 0$ is necessary whenever $\widetilde{P}_i = P_i + {\rm adj}(P_i)$ is not contained in the span of the closed-path basis of $M^G$.

Imposing $\widetilde{M}^{\Delta_{\rm massgap}}, \widetilde{M}^G \succeq 0$ alongside the other positivity bootstrap constraints and scanning $\Delta_{\rm massgap}$ then yields a linear SDP upper bound on the mass gap, in direct analogy with the open-path construction \eqref{eq:Delta-qqbar}.

Again, below we first test the idea with single-plaquette model and then apply to SU(2) YM theory.

\paragraph{Single-plaquette SU(2).}
\label{par:single-su2}

\newcommand{\OZeroEnds}{%
  \draw[fill=white,draw=black] (0,0) circle (0.05)
    (0,0.2) circle (0.05);
}
\newcommand{\OZeroElectric}{%
  \draw[red,->,>=Triangle] (0,0)--(0.25,0);
}
\newcommand{\OZeroElectricPair}{%
  \draw[red,->,>=Triangle] (0,0)--(0.25,0);
  \draw[red,->,>=Triangle] (0,0)--(0.4,0);
}
\newcommand{\OZeroSingle}[1]{%
  \adjustbox{valign=c}{%
    \begin{tikzpicture}[scale=0.7]
      \draw[midarrow] (0,0)--(1,0);
      \draw (1,0)--(1,1)--(0,1)--(0,0.2);
      #1%
      \OZeroEnds
    \end{tikzpicture}%
  }%
}
\newcommand{\OZeroDouble}[1]{%
  \adjustbox{valign=c}{%
    \begin{tikzpicture}[scale=0.7]
      \draw[midarrow] (0,0)--(1.2,0);
      \draw (1.2,0)--(1.2,1.2)--(0.2,1.2)--(0.2,0.2)
        --(1,0.2)--(1,1)--(0,1)--(0,0.2);
      #1%
      \OZeroEnds
    \end{tikzpicture}%
  }%
}
\newcommand{\OZeroTriple}[1]{%
  \adjustbox{valign=c}{%
    \begin{tikzpicture}[scale=0.7]
      \draw[midarrow] (0,0)--(1.4,0);
      \draw (1.4,0)--(1.4,1.4)--(0.4,1.4)--(0.4,0.4)
        --(1.2,0.4)--(1.2,1.2)--(0.2,1.2)--(0.2,0.2)
        --(1,0.2)--(1,1)--(0,1)--(0,0.2);
      #1%
      \OZeroEnds
    \end{tikzpicture}%
  }%
}

\newcommand{\eepath}{%
 \adjustbox{valign=c}{\begin{tikzpicture}[scale=0.7]
	\draw[red,->, >=Triangle] (0, 0)--(0.3, 0);
	\draw[red,->, >=Triangle] (0, 0)--(0.45, 0);
	\draw [fill=white,draw=black] (0, 0) circle (0.05);
	\draw [fill=white,draw=black] (0, 0.2) circle (0.05);
	\end{tikzpicture}}
}

\begin{figure*}[t]
    \centering
  \subfigure[Mass gap in SU(2) single-plaquette]{%
    \includegraphics[width=0.48\textwidth]{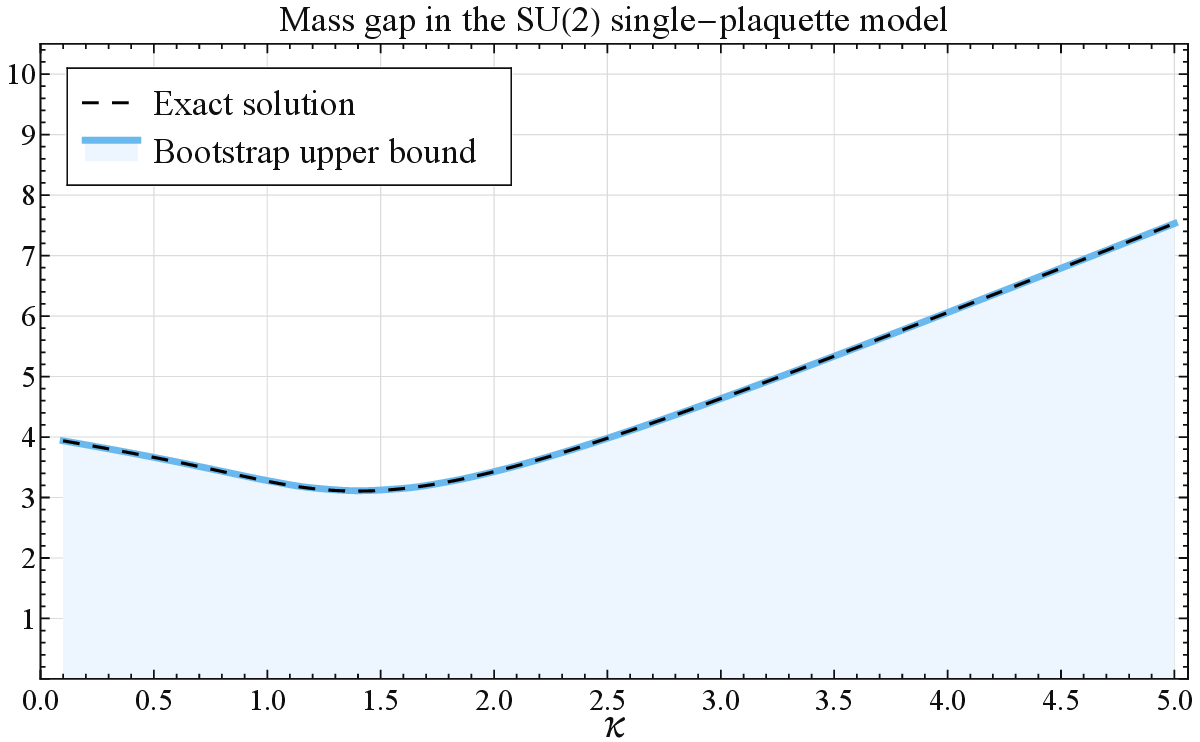}\label{fig:su2single-closed-excited}}%
  \hfill
  \subfigure[Mass gap in (2+1)D SU(2) YM]{%
    \includegraphics[width=0.48\textwidth]{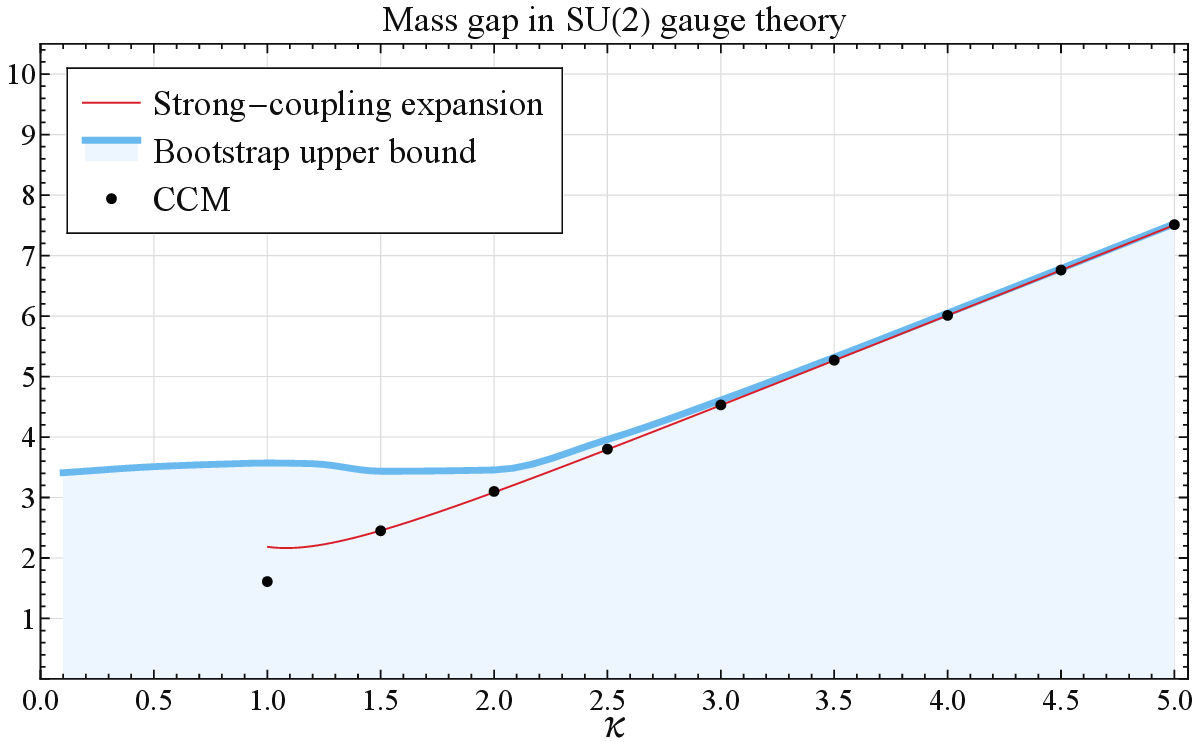}\label{fig:su2massgap}}%
  \caption{Upper bounds on the mass gap in the SU(2) single-plaquette model and SU(2) YM theory.}
  \label{fig:mass-gap}
\end{figure*}

For the SU(2) single-plaquette model, we choose $\{P_{i}\}$ as follows: 
\begin{align}
P_{i}
  &= \left\{\,
    \OZeroSingle{},\quad
	\eepath,\quad
    \OZeroSingle{\OZeroElectric},\quad
    \OZeroDouble{},\quad
    \OZeroSingle{\OZeroElectricPair},\quad
    \OZeroDouble{\OZeroElectric},\quad
    \OZeroTriple{}
  \,\right\} \,,
\label{eq:path-choice-gap}
\end{align}
which are used to generate ${\cal P}_i$ in \eqref{eq:calP-def}.
The positivity matrices we impose are:
\begin{align}
M^H, \quad M^G, \quad \widetilde{M}^G, \quad \widetilde{M}^{\Delta_{\rm massgap}} \succeq 0 \,,
\label{eq:su2gap-impose-singleplaq}
\end{align}
where $M^H, M^G$ use the closed-path set \eqref{eq:single-path-choice}. 
The resulting upper bound is shown in Figure~\ref{fig:su2single-closed-excited}, which matches closely with the analytic solutions $E_{1,\mathrm{SP}}^{\mathrm{SU(2)}} - E_{0,\mathrm{SP}}^{\mathrm{SU(2)}}$ from \eqref{eq:su2-single-energy}.

\paragraph{SU(2) YM theory.}

For the YM case, we choose the seed set $\{P_i\}$ for $\widetilde{M}^{\Delta_{\rm massgap}}$ to be the paths in \eqref{eq:path-choice-gap} together with their $D_4$-symmetry completion, combined with the level-2 closed-path set $P^{(2)}_{\rm cl}$ 
excluding the identity operator $\mathds{1}$ and $E_l$ (since $[H, \mathds{1}]=0$ and $\text{tr}(E_l)=0$).
After symmetry decomposition, the block dimensions of $\widetilde{M}^G$, $\widetilde{M}^{\Delta_{\rm massgap}}$ are $\{10, 9, 10, 9, 19\}$. 
The full set of positivity matrices we impose are:
\begin{align}
M^H, \quad M^G, \quad M^R, \quad M^{S,\pm}, \quad \widetilde{M}^G, \quad \widetilde{M}^{\Delta_{\rm massgap}} \succeq 0 \,,
\label{eq:su2gap-impose-YM}
\end{align}
where $M^H, \ M^G, \ M^R, \ M^S \succeq 0$ use the previous largest path set (level-4 plus extended paths).
Together with the loop equation constraints, we perform SDP scan for the $\Delta_{\text{massgap}}$.

The resulting upper bound is shown in Figure~\ref{fig:su2massgap}, where the red line is the strong-coupling expansion in \eqref{eq:su2-strong-massgap}, and the black dots are results from the coupled-cluster method (CCM) \cite{Wichmann:2001hv}.

Finally, we note the contrast between the weak-coupling behavior of the static-charge bounds (Figure~\ref{fig:u1su2-qqbar}) and the mass-gap bounds (Figures~\ref{fig:u1massgap} and~\ref{fig:su2massgap}).
For the nearest-neighbor static-charge potential $\Delta_{q\bar q}(a)$, the two external charges are pinned one lattice spacing apart, so the excitation remains localized at the lattice scale even as $\kappa \to 0$, and our finite local path basis yields bounds consistent with the expected strong- and weak-coupling behavior.
For the massgap, the closed-path operators used here are localized within a few lattice spacings around a single vertex, the excitations they create inevitably carry $\mathcal{O}(1)$ lattice momenta and therefore produce a finite $\mathcal{O}(1)$ plateau as $\kappa \to 0$, whereas the true mass gap vanishes (exponentially in U(1) and linearly as $\Delta_{\rm SU(2)} \simeq 1.586\,\kappa$ in SU(2); see Appendix~\ref{app:strong-weak-expansions}).
Tightening the weak-coupling mass-gap bounds thus requires incorporating spatially larger loops and correlations at larger separations to resolve the long-wavelength excitations.

\section{Summary and outlook}
\label{sec:discussion}

In this work, we have developed a systematic bootstrap framework for lattice Yang--Mills theory in the Hamiltonian (Kogut--Susskind) formalism. Unlike the Euclidean bootstrap, the Hamiltonian formulation introduces electric-field operators $E_l$ and non-trivial quantum commutation relations among the fundamental variables. To handle these features, we introduced letter and graphical representations together with canonical operator forms.

We implemented the loop equations, including the Hamiltonian equations, Gauss-law constraints, and, in particular, the odd-$E$ reduction relations, which eliminate all operators with an odd number of electric insertions.
For SU(2), we further generalized the trace identity to an adjugate relation, reducing all multi-trace operators to single-trace ones.

For the positivity constraints, Euclidean reflection positivity splits into Hermitian positivity and (spatial) reflection positivity, which are combined with ground-state positivity and electric-spectrum sector-selection constraints. 

Our formulation operates directly on the operator algebra on an infinite spatial lattice: it requires neither a cutoff on the infinite-dimensional local Hilbert space nor a finite-volume extrapolation, and yields rigorous two-sided bounds within a unified SDP framework.

We benchmarked the method on solvable U(1) and SU(2) single-plaquette models, reproducing both the ground-state and lowest excited-state energies to high precision. 
We then applied the method to (2+1)-dimensional U(1) and SU(2) lattice gauge theories, observing clear convergence as the path truncation is enlarged. 
For the ground-state energy density, the lower bounds are tight across the entire range of couplings (within about one percent of available variational and Monte Carlo estimates), while the upper bounds are precise at strong coupling.
We also introduced united-coupling constraints, which can substantially improve the upper bounds in the intermediate-coupling regime.

We also obtained rigorous upper bounds on the nearest-neighbor static-charge potential $\Delta_{q\bar q}(a)$ across all couplings using open Wilson lines, as well as upper bounds on the glueball mass gap. 
For the mass gap, we introduced different treatments for the U(1) and SU(2) cases to remove quadratic terms in the positivity matrices: in U(1), we selected non-trivial representation path sectors (where the lightest excitation lies) with vanishing vacuum expectation value; in SU(2), the lightest glueball lies in the identity sector and we resolved the resulting quadratic subtraction and double-trace issues through a linearized single-trace matrix built from $[H,\mathcal{O}]$ and the SU(2) adjugate identity.

The primary goal of this work is to establish the framework.  
All calculations presented here can be efficiently carried out on a MacBook laptop: with the most demanding cases (for a single coupling point using SDPX~\cite{Xu:2026frc}) running on 10 cores in parallel within an hour and consuming less than 10\,GB of memory. 
We note a numerical subtlety absent in the Euclidean lattice bootstrap: at higher truncation levels in the weak-coupling regime, standard double-precision solvers such as MOSEK \cite{mosek} encounter precision issues, making high-precision solvers such as SDPB \cite{Simmons-Duffin:2015qma,Landry:2019qug} and SDPX essential.
There is considerable room to extend the SDP system to further tighten the bounds and obtain more precise physical predictions. It is also important to develop good operator-selection strategies to control the growth of SDP system and access longer-range correlations, for instance via renormalization-group or coarse-graining ideas~\cite{Kull:2022wof, Cho:2024owx}.

Finally, the framework opens up many avenues for generalizations. The operator representation and loop equations extend straightforwardly to higher-dimensional lattices, and our preliminary results for (3+1)-dimensional U(1) and SU(2) Yang--Mills theories yield similar bounds. 
For general SU($N$) gauge groups with $N\geq 3$, multi-trace operators must be retained as independent variables as in the Euclidean SU(3) study~\cite{Guo:2025fii}, unless one takes the large-$N$ limit, where factorization restores single-trace closure at the price of quadratic constraints~\cite{Kazakov:2022xuh}.
Beyond the energy spectrum, the Hamiltonian bootstrap  offers a promising avenue for studying real-time dynamics, general correlation functions, and finite-temperature physics. It is certainly interesting to generalize to gauge theories coupled to dynamical matter fields such as lattice QED or QCD.

\paragraph{Note added.}
While preparing to submit this manuscript, we became aware of
the work of Guerrieri, Miscioscia, and
Rastelli~\cite{Guerrieri:2026ztr}, which develops a
related Hamiltonian bootstrap approach to lattice gauge
theories, focusing primarily on the hadron spectrum
at large $N$.

\acknowledgments

It is a pleasure to thank Xinyu Chen, Feng-Kun Guo, Yunfeng Jiang, Zhijin Li, Jiaxin Qiao, Yuan Xin, Yongjun Xu, Yi-Bo Yang, and Guorui Zhu for discussions.
Part of this work has been presented in the Bootstrap Workshop at SIMIS, Shanghai (Nov 22--24, 2026), and we thank the participants for stimulating discussions. 

The main formulation, analytic derivation, and core code of this work, as well as most of the writing, were carried out without using AI, which was used mainly at a later stage to cross-check results, assist comparison with known results, search the literature, and refine the manuscript. That said, the authors have verified all details and take full responsibility for the entire work.

This work is supported by the National Natural Science Foundation of
China (Grants No.~12425504, 12447101, 12247103) and by the Chinese
Academy of Sciences (Grant No.~YSBR-101).
We also acknowledge the support of the HPC Cluster of ITP-CAS.

\appendix

\section{Details of odd-$E$ reduction}
\label{app:su2-odd-e-reduction}

In this appendix, we present some technical details of the odd-$E$ reduction introduced in Section~\ref{subsec:odd-e-reduction}, which we recall here:
\begin{equation}
\begin{aligned}
	k\text{ odd}:&\quad
	\langle\mathcal O\rangle
	  =\frac12\langle\mathcal O-{\cal R}_{\rm op}(\mathcal O)\rangle,\\
	k\text{ even}:&\quad
	\langle\mathcal O-{\cal R}_{\rm op}(\mathcal O)\rangle=0.
	\end{aligned}
	\label{eq:SU2odd-master-app}
\end{equation} 
The main task is to evaluate the operator-reverse operation ${\cal R}_{\rm op}(\mathcal O)$ by reordering the operators via their commutation relations. 
We first explain the simple U(1) case where a closed formula can be obtained, and then we consider the SU(2) case where a more systematic approach is needed. 

\subsection{U(1) case with closed formulas}
\label{subapp:u1oddE-closed-formulas}

For the U(1) theory, since there are no color indices, one only needs to consider the operator ordering. This simplifies the treatment of the odd-$E$ reduction greatly and one can obtain closed formulas in this case. 

\paragraph{Single-$E$ reduction.} 

For a single-$E$ insertion $W[E_l, \Phi]$, where $\Phi$ is a pure-link word,
the reverse operation simply moves $E_l$ to the end and gives
\begin{equation}
	{\cal R}_{\rm op}(W[E_l, \Phi]) = W[\Phi, E_l] \,.
\end{equation}
Moving $E_l$ back to the first position using the U(1) commutators \eqref{eq:U1-commutator}, we have
\begin{equation}\label{eq:U1singleE-reverse}
	{\cal R}_{\rm op}(W[E_l, \Phi]) = W[E_l, \Phi] - \bigl(n_l(\Phi)-n_{\bar l}(\Phi)\bigr){W[\Phi]} \,.
\end{equation}
where $n_l(\Phi)$ and $n_{\bar l}(\Phi)$ count the overlapping links of $l$ and $\bar l$ in $\Phi$:
\begin{equation}
	n_l(\Phi)
	=\#\{\text{$l$ in $\Phi$}\},
	\qquad
	n_{\bar l}(\Phi)
	=\#\{\text{$\bar l$ in $\Phi$}\}.
	\label{eq:U1min-link-counts}
\end{equation}
Substituting \eqref{eq:U1singleE-reverse} into the $k=1$ case of \eqref{eq:SU2odd-master-app}, we obtain the reduction formula:
\begin{equation}
\expval{W[E_l, \Phi]}
=
{1\over2}\bigl(n_l(\Phi)-n_{\bar l}(\Phi)\bigr)\expval{W[\Phi]}.
\label{eq:U1singleEreduction}
\end{equation}

\paragraph{General-$E$ reduction.}
For a general operator with $k$ $E$ insertions:
\begin{equation}
\mathcal O
=
W[E_{l_1}, \Phi_1,E_{l_2},\Phi_2,\ldots,E_{l_k},\Phi_k],
\end{equation}
a similar formula can be obtained by considering commutations between $E_l$ and $U_l$ variables.
Since all $E$'s commute with one another and all $U$'s commute with one another in U(1), ${\cal R}_{\rm op}(\mathcal O)$ reverses the relative order between each $E_{l_i}$ and the link blocks $\Phi_r$: to restore the original ordering of $\mathcal O$, each $E_{l_i}$ must move left across $\Phi_i\cdots\Phi_k$ (picking up $-n_i$) and right across $\Phi_1\cdots\Phi_{i-1}$ (picking up $+n_i$).
The reverse operation thus gives
\begin{equation}
	{\cal R}_{\rm op}(\mathcal O)
=
\mathcal O \big|_{E_{l_i} \rightarrow (E_{l_i} - \delta_i)} \,,
\label{eq:U1-kE-product}
\end{equation}
where the replacement applies independently to the $i$-th electric insertion ($i=1,\ldots,k$, even if multiple insertions share the same link), and
\begin{equation}
\delta_i
	\equiv
	n_i(\Phi_i\cdots\Phi_k)
	-
	n_i(\Phi_1\cdots\Phi_{i-1}),
\qquad 
n_i(\Phi)
\equiv
n_{l_i}(\Phi)-n_{\bar l_i}(\Phi) .
\label{eq:U1genE-ni} 
\end{equation}
with the empty product understood as $n_i(\varnothing)=0$.

In the $k=1$ case, we have $\delta_1=n_{l_1}(\Phi_1)-n_{\bar l_1}(\Phi_1)$, reproducing \eqref{eq:U1singleE-reverse}.
Depending on the parity of $k$, it gives:
\begin{align}
k\text{ odd:}
&\qquad
\expval{\mathcal O}
=
\frac12\expval{
\mathcal O - \mathcal O \big|_{E_{l_i} \rightarrow (E_{l_i} - \delta_i)}
},
\label{eq:U1-oddE-general}\\
k\text{ even:}
&\qquad
\expval{
\mathcal O - \mathcal O \big|_{E_{l_i} \rightarrow (E_{l_i} - \delta_i)}
}
=0.
\label{eq:U1-evenE-general}
\end{align} 
This structure is special to U(1). In the non-Abelian case, the $E$ matrices do not commute and color contractions also enter; we discuss the SU(2) case in the next subsection.

\subsection{SU(2) case}
\label{subapp:oddE-non-abelian-cases}

Comparing the simpler U(1) case, the challenge in the non-Abelian theory is that one needs to take into account both the operator ordering and the color ordering, making the reverse operation \eqref{eq:reverse-operator-ordering} much more complicated.
Moreover, the non-abelian case involves multi-trace operators, whereas in the SU(2) case, it turns out that all operators can be reduced to single-trace operators.
Below we first decompose the reversal operation into a product of local reversal operations, and then we apply it to the SU(2) case where further simplication can be achieved.

\paragraph{Reversal operation.}

For an operator $\mathcal{O}={\rm tr}(X_1,\ldots,X_m)$, we introduce $\Delta_p^{(j)} \mathcal O$ as the commutator of slot $p$ with contiguous segment of slots $p+1,\ldots,j$:
\begin{align}
\Delta_p^{(j)}\mathcal{O}
&= x_1\cdots x_{p-1}\,[x_p,x_{p+1}\cdots x_j]\,x_{j+1}\cdots x_m \nonumber\\
&=\sum_{h=p+1}^{j}\Big(x_1\cdots x_{p-1}\,x_{p+1}\cdots x_{h-1}\,[x_p,x_h]\,x_{h+1}\cdots x_m\Big) \,,
\label{eq:ins-Delta}
\end{align}
where $x_r=(X_r)_{\alpha_r \alpha_{r+1}}$, and all the color contractions are the same as ${\rm tr}(X_1,\ldots,X_m)$.
By construction, acting with $(1-\Delta_p^{(j)})$ moves $x_p$ past the block $x_{p+1}\cdots x_j$ to slot $j$ while keeping all color contractions unchanged, since $x_p(x_{p+1}\cdots x_j) - [x_p, x_{p+1}\cdots x_j] = (x_{p+1}\cdots x_j)x_p$.

For a contiguous segment $[i,j]$, let ${\cal R}_{[i,j]}$ reverse the operator order of the letters in slots $i,\ldots,j$, with all other letters unchanged.
Applying $(1-\Delta_p^{(j)})$ sequentially from right to left—first moving slot $j-1$ past $j$, then $j-2$ past $(j-1,j)$, and so on up to $i$—gives
\begin{equation}
	{\cal R}_{[i,j]}\,{\mathcal O}=(1-\Delta_i^{(j)})\,(1-\Delta_{i+1}^{(j)})\cdots(1-\Delta_{j-1}^{(j)})\;{\mathcal O}\,,
\label{eq:ins-segment}
\end{equation}
where the right-most factor acts first.
Since each commutator deletes a letter inside $[i,j]$, each subsequent $\Delta_p^{(j)}$ is understood to act on all remaining slots of the segment to the right of slot $p$ (acting trivially if no such slots remain).

Setting ${\cal R}_{\rm op}={\cal R}_{[1,m]}$ and writing $\Delta_p =\Delta_p^{(m)}$ (which commutes slot $p$ with all remaining slots to its right), we have the reduction formula:
\begin{equation}
	\begin{aligned}
	&{\cal R}_{\rm op}(\mathcal O)=(1-\Delta_1)(1-\Delta_2)\cdots(1-\Delta_{m-1})\mathcal O \,,\\
	&k\text{ odd}:\quad\langle\mathcal O\rangle
	=\tfrac12\langle\mathcal O-{\cal R}_{\rm op}(\mathcal O)\rangle \,,\\
	&k\text{ even}:\quad\langle\mathcal O-{\cal R}_{\rm op}(\mathcal O)\rangle=0 \,.
	\end{aligned}
	\label{eq:ins-main}
\end{equation}

The above discussion applies for general non-Abelian theory. However, the practical application is still subtle when evaluating the commutators and keeping track of the correct color contractions. Moreover, multi-trace operators are generally involved. A major simplification occurs in the SU(2) theory, where all operators can be reduced to single-trace operators. 
Below we focus on the SU(2) case.

\paragraph{Odd-$E$ reduction for SU(2) case.}

We recall the $SU(2)$ commutation relations \eqref{eq:basicComm-2} (with $N=2$, writing $E_{\alpha\beta}(l)\equiv (E_l)_{\alpha\beta}$ and $U_{\rho\sigma}(l)\equiv (U_l)_{\rho\sigma}$):
\begin{align}
 [E_{\alpha\beta}(l),U_{\rho\sigma}(l)]
 &=\frac12\delta_{\rho\beta}U_{\alpha\sigma}(l)
   -\frac14\delta_{\alpha\beta}U_{\rho\sigma}(l),\nonumber\\
 [E_{\alpha\beta}(l),U_{\rho\sigma}(\bar l)]
 &=-\frac12\delta_{\alpha\sigma}U_{\rho\beta}(\bar l)
   +\frac14\delta_{\alpha\beta}U_{\rho\sigma}(\bar l),\nonumber\\
 [E_{\alpha\beta}(l),E_{\rho\sigma}(l)]
 &=\frac12\bigl(\delta_{\rho\beta}E_{\alpha\sigma}(l)
              -\delta_{\alpha\sigma}E_{\rho\beta}(l)\bigr).
 \label{eq:SU2odd-kernels}
\end{align}
Fields on different physical links commute, and
$[E_{\alpha\beta}(l),E_{\rho\sigma}(\bar l)]=0$ because the two
orientations generate left and right actions.  

A non-trivial commutator can only occur for two letters on the same link. Thus the contraction associated with the commutator can do one of two things:
(1) it pinches off a closed sub-loop $\Gamma$ at the site of the electric letter (the $\pm\frac12\,\delta U$ or $\pm\frac12\,\delta E$ terms), thus producing a double-trace contribution, or (2) it deletes the electric letter (the $\mp\frac14\,\delta U$ term).

Let $\Gamma=(x_i,\ldots,x_j)$ be a contiguous block forming a closed sub-loop inside $\mathcal O=\operatorname{tr}(A\,\Gamma\,B)$.
The pinched color contraction replaces the matrix block $\Gamma$ by $\operatorname{tr}(\Gamma)\,\mathds{1}$ at the same operator position between $A$ and $B$.
The pinched color contraction yields the double-trace operator $\operatorname{tr}(\Gamma) {\rm tr}(\Gamma')$.
For SU(2), this double-trace factor can be removed via the adjugate identity from Section~\ref{subsubsec:SU2adjugate}:
\begin{equation}
\operatorname{tr}(\Gamma)\,\mathds{1}=\Gamma+\operatorname{adj}(\Gamma)\,,\qquad
\operatorname{adj}(X_1\cdots X_r)=(-1)^{n_E}\,{\cal R}_{\rm op}\big(\,\bar X_r\cdots\bar X_1\,\big)\,,
\label{eq:ins-flip-identity}
\end{equation}
which holds for $2\times2$ matrices with \emph{operator} entries, where $\bar U_l=U_{\bar l}$ and $\bar E_l=E_l$.

To incorporate $\operatorname{adj}(\Gamma)$, we define a \emph{sub-loop-flip} operation on ${\cal O}$ as:
\begin{equation}
\mathcal F_\Gamma\,\mathcal O:=(-1)^{n_E(\Gamma)}\,{\cal R}_{\bar \Gamma}\big(\mathcal O|_{\Gamma\to\bar \Gamma}\big)\,,
\qquad
\bar \Gamma:=(\bar x_j,\ldots,\bar x_i)\,,
\label{eq:ins-flip}
\end{equation}
with the convention $\mathcal F_\varnothing\,\mathcal O:=\mathcal O$ when $\Gamma$ is empty (reflecting $\operatorname{tr}(\mathds{1})\,\mathds{1}=\mathds{1}+\mathds{1}$).
Inserting \eqref{eq:ins-flip-identity} at the operator position of $\Gamma$ then eliminates the double trace while preserving the operator ordering of $A$ and $B$:
\begin{equation}
\operatorname{tr}\!\big(A\,\operatorname{tr}(\Gamma)\,B\big)
=
\operatorname{tr}(A\,\Gamma\,B) + \operatorname{tr}\!\big(A\,\operatorname{adj}(\Gamma)\,B\big)
=
\mathcal O + \mathcal F_\Gamma\,\mathcal O \,.
\end{equation}

In the simple case that $\Gamma$ consists of pure-link words, we have
\begin{equation}
\mathcal F_\Gamma\,\mathcal O= \mathcal O|_{\Gamma\to\bar \Gamma} \,,
\end{equation}
which simply means that the flip of a pure-link segment simply reverses its path orientation.

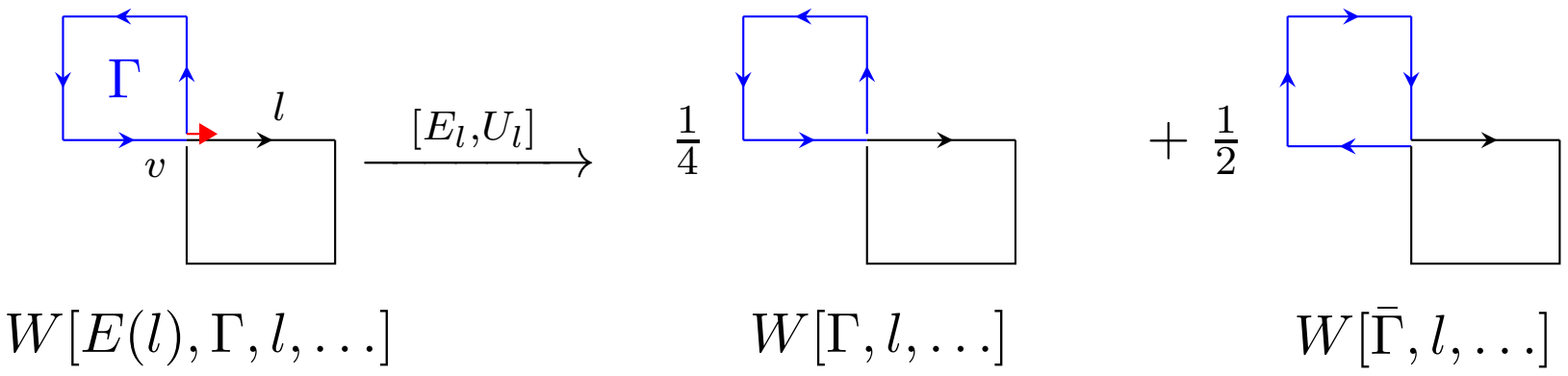
\begin{figure}[t]
	\centering
	\begin{tikzpicture}[scale=0.85]
	\begin{scope}
	\draw[blue, midarrow] (0,0.05) -- (0,1); \draw[blue, midarrow] (0,1) -- (-1,1);
	\draw[blue, midarrow] (-1,1) -- (-1,0); \draw[blue, midarrow] (-1,0) -- (0,0);
	\draw[midarrow] (0,0) -- (1.2,0); \draw (1.2,0) -- (1.2,-1) -- (0,-1) -- (0,-0.05);
	\draw[red, ->, >=Triangle] (0,0.05) -- (0.25,0.05);
	\node[blue] at (-0.5,0.5) {$\Gamma$}; \node[below left] at (0,0) {\scriptsize $v$};
	\node[above] at (0.75,0) {\scriptsize $l$};
	\node at (0.1,-1.6) {$W[E(l),\Gamma,l,\ldots]$};
	\end{scope}
	\node at (2.35,0) {$\xrightarrow{\ \ [E_l,U_l]\ \ }$};
	\begin{scope}[xshift=5.5cm]
	\node at (-1.45,0) {$\tfrac14$};
	\draw[blue, midarrow] (0,0.05) -- (0,1); \draw[blue, midarrow] (0,1) -- (-1,1);
	\draw[blue, midarrow] (-1,1) -- (-1,0); \draw[blue, midarrow] (-1,0) -- (0,0);
	\draw[midarrow] (0,0) -- (1.2,0); \draw (1.2,0) -- (1.2,-1) -- (0,-1) -- (0,-0.05);
	\node at (0.1,-1.6) {$W[\Gamma,l,\ldots]$};
	\end{scope}
	\begin{scope}[xshift=9.9cm]
	\node at (-1.75,0) {$+\ \tfrac12$};
	\draw[blue, midreversearrow] (0,0) -- (0,1); \draw[blue, midreversearrow] (0,1) -- (-1,1);
	\draw[blue, midreversearrow] (-1,1) -- (-1,-0.05); \draw[blue, midreversearrow] (-1,-0.05) -- (0,-0.05);
	\draw[midarrow] (0,0) -- (1.2,0); \draw (1.2,0) -- (1.2,-1) -- (0,-1) -- (0,-0.05);
	\node at (0.1,-1.6) {$W[\bar\Gamma,l,\ldots]$};
	\end{scope}
	\end{tikzpicture}
	\caption{The SU(2) $[E_l,U_l]$ commutator contribution for a pure-link sub-loop $\Gamma$.
	The sub-loop $\Gamma$ between $E_l$ and $U_l$ is pinched off at the site $v$ and glued back in either orientation, while $E_l$ is deleted.
	For $\Gamma=\varnothing$ the two terms add up to $\tfrac34\,W[l,\ldots]$.}
	\label{fig:ins-pinch}
\end{figure}

In this case, the pinch contribution is structurally similar to the Euclidean SU(2) trace-reduction formula. For example, the $[E_l, U_l]$ commutator contribution to $\Delta_1 W[E_l,\Gamma,U_l,\Phi]$ is (see Figure~\ref{fig:ins-pinch})
\begin{equation}
	W[E_l,\Gamma,U_l,\Phi] \xrightarrow{\ [E_l,U_l]\ } \frac14\, W[\Gamma,U_l,\Phi] + \frac12\, W[\bar\Gamma,U_l,\Phi]\,,
\end{equation}
where $E_l$ commutes with the pure-link sub-loop $\Gamma$. If $E_l$ also commutes with the remaining pure-link segment $\Phi$, substituting into \eqref{eq:ins-main} gives the expectation-value reduction 
\begin{equation}
	\langle W[E_l,\Gamma,U_l,\Phi]\rangle = \frac18\langle W[\Gamma,U_l,\Phi]\rangle + \frac14\langle W[\bar\Gamma,U_l,\Phi]\rangle \,,
\end{equation}
which reduces to $\frac38\langle W[U_l,\Phi]\rangle$ for $\Gamma=\varnothing$.

\paragraph{Dictionary of commutators in SU(2).}

For more general cases, one needs to consider the commutators when performing ${\cal R}_{\bar \Gamma}$ (and, recursively, when evaluating $\Delta_p\mathcal O$ in \eqref{eq:ins-main}). This can be systematically done using a dictionary of commutators, as shown in Table~\ref{tab:ins-kernels}.
The recursion always terminates because every commutator in Table~\ref{tab:ins-kernels} lowers the number of $E$ insertions by one, and any nested $\Delta_p^{[\Gamma]}$ or ${\cal R}_{\bar\Gamma}$ acts on a strictly shorter block.

Let $x_p$ and $x_h$ ($p<h$) sit on the same physical link and fail to commute.
Let $v$ be the site of the electric letter of the pair, and let $\Gamma=(x_{p+1},\ldots,x_{h-1})$ be the intermediate block between them, which remains contiguous after deleting either slot $p$ or slot $h$.
Write $\mathsf d_r$ for the deletion of slot $r$.
A link letter is ``same'' ($U_l$) if it starts at $v$ (matching the orientation of $E_l$) and ``opposite'' ($U_{\bar l}$) if it ends at $v$.
The contribution of the $(p,h)$ pair in \eqref{eq:ins-Delta} to $\Delta_p\mathcal O$ is listed in Table~\ref{tab:ins-kernels}.

\begin{table}[t]
	\centering
	\renewcommand{\arraystretch}{1.55}
	\begin{tabular}{|c|c|l|c|}
	\hline
	slot $p$ (moving) & slot $h$ & \hfil commutator & $U(1)$\\ \hline
	$E_l$ & $U_l$ \ (same) & $\phantom{-}\tfrac14\, {\mathcal O}'+\tfrac12\,\mathcal F_{\Gamma}\, {\mathcal O}'$, \hfill ${\mathcal O}'=\mathsf d_p {\mathcal O}$ & $+\mathsf d_p{\mathcal O}$\\
	$E_l$ & $U_{\bar l}$ \ (opp.) & $-\tfrac14\, {\mathcal O}'-\tfrac12\,\mathcal F_{\Gamma x_h}\,{\mathcal O}'$, \hfill ${\mathcal O}'=\mathsf d_p {\mathcal O}$ & $-\mathsf d_p {\mathcal O}$\\
	$E_l$ & $E_l$ & $\phantom{-}\tfrac12\,\mathcal F_{\Gamma}\,{\mathcal O}'-\tfrac12\,\mathcal F_{\Gamma x_h}\,{\mathcal O}'$, \hfill ${\mathcal O}'=\mathsf d_p {\mathcal O}$ & $0$\\
	$U_l$ \ (same) & $E_l$ & $-\tfrac14\big(1-\Delta_p^{[\Gamma]}\big)\, {\mathcal O}'-\tfrac12\,\mathcal F'_{x_p \Gamma}\,{\mathcal O}'$, \ \quad ${\mathcal O}'=\mathsf d_h {\mathcal O}$ & $-\mathsf d_h {\mathcal O}$\\
	$U_{\bar l}$ \ (opp.) & $E_l$ & $\big(1-\Delta_p^{[\Gamma]}\big)\big(\tfrac14\, {\mathcal O}'+\tfrac12\,\mathcal F_{\Gamma}\,{\mathcal O}'\big)$, \qquad ${\mathcal O}'=\mathsf d_h {\mathcal O}$ & $+\mathsf d_h {\mathcal O}$\\ \hline
	\end{tabular}
	\caption{Dictionary of $SU(2)$ commutators. $E_{\bar l}$ is treated like $E_l$ with $l\leftrightarrow\bar l$; $E_l$ and $E_{\bar l}$ commute.
	$\Delta_p^{[\Gamma]}$ is $\Delta_p$ restricted to the block that follows slot $p$ (i.e.\ $\Gamma$, or what has become of it after the flip).
	$\mathcal F'_{x_p \Gamma}$ replaces $(x_p,\Gamma)\to(\bar \Gamma,\bar x_p)$, multiplies by $(-1)^{n_E(\Gamma)}$, and applies ${\cal R}_{\bar \Gamma}$ to $\bar \Gamma$ only.
	The last column is the $U(1)$ case for comparision.}
	\label{tab:ins-kernels}
\end{table}

To see how the entries in Table~\ref{tab:ins-kernels} arise, note that in \eqref{eq:ins-Delta}, the $(p,h)$ term is 
$$x_1\cdots x_{p-1}\,\Gamma\,[x_p,x_h]\,x_{h+1}\cdots x_m \,,$$
where in color order $x_p=(X_p)_{\alpha\beta}$ is followed by $\Gamma_{\beta\rho}$ and $x_h=(X_h)_{\rho\sigma}$, while the remaining trace factor carries color indices $(\sigma,\alpha)$ and $\Gamma$ sits to the left of $[x_p,x_h]$ in operator order.
We need to consider different cases, depending on what types of operators are in slots $p$ and $h$. The five cases are summarized in Table~\ref{tab:ins-kernels}. Below we briefly explain the derivation of each entry:
\begin{itemize}
\item \emph{$E_l$ in slot $p$, $U_l$ in slot $h$.}
By \eqref{eq:SU2odd-kernels}, $[E_{\alpha\beta}(l),U_{\rho\sigma}(l)]=\frac12\delta_{\rho\beta}U_{\alpha\sigma}(l)-\frac14\delta_{\alpha\beta}U_{\rho\sigma}(l)$.
The $\delta_{\rho\beta}$ term closes $\Gamma$ into $\operatorname{tr}(\Gamma)$, a loop at $v$, and leaves $U_l$ in slot $h$ (behind $\Gamma$ in operator order, matching $\mathcal O'=\mathsf d_p\mathcal O$).
By \eqref{eq:ins-flip-identity} and \eqref{eq:ins-flip}, replacing $\operatorname{tr}(\Gamma)\mathbf 1=\Gamma+\operatorname{adj}(\Gamma)$ yields $\frac12(\mathcal O'+\mathcal F_\Gamma\mathcal O')$.
The $\delta_{\alpha\beta}$ term deletes $E_l$ directly and gives $-\frac14\mathcal O'$ (Figure~\ref{fig:ins-pinch}).
Combining the two gives $\frac14\mathcal O'+\frac12\mathcal F_\Gamma\mathcal O'$.
\item \emph{$E_l$ in slot $p$, $U_{\bar l}$ in slot $h$.}
By \eqref{eq:SU2odd-kernels}, $[E_{\alpha\beta}(l),U_{\rho\sigma}(\bar l)]=-\frac12\delta_{\alpha\sigma}U_{\rho\beta}(\bar l)+\frac14\delta_{\alpha\beta}U_{\rho\sigma}(\bar l)$.
Because $U_{\bar l}$ ends at $v$, the $\delta_{\alpha\sigma}$ term closes the contiguous block $\Gamma x_h$ into $\operatorname{tr}(\Gamma x_h)$ at $v$, giving $-\frac12(\mathcal O'+\mathcal F_{\Gamma x_h}\mathcal O')$ with $\mathcal O'=\mathsf d_p\mathcal O$.
Combining with $+\frac14\mathcal O'$ from the $\delta_{\alpha\beta}$ term yields $-\frac14\mathcal O'-\frac12\mathcal F_{\Gamma x_h}\mathcal O'$.
\item \emph{$E_l$ in slot $p$, $E_l$ in slot $h$.}
By \eqref{eq:SU2odd-kernels}, $[E_{\alpha\beta}(l),E_{\rho\sigma}(l)]=\frac12\big(\delta_{\rho\beta}E_{\alpha\sigma}(l)-\delta_{\alpha\sigma}E_{\rho\beta}(l)\big)$.
With $\mathcal O'=\mathsf d_p\mathcal O$, the $\delta_{\rho\beta}$ term closes $\Gamma$ into $\operatorname{tr}(\Gamma)$ and leaves $E_l$ in slot $h$, giving $\frac12(\mathcal O'+\mathcal F_\Gamma\mathcal O')$, whereas the $\delta_{\alpha\sigma}$ term closes $\Gamma x_h$ into $\operatorname{tr}(\Gamma x_h)$, giving $-\frac12(\mathcal O'+\mathcal F_{\Gamma x_h}\mathcal O')$.
The two unflipped $\mathcal O'$ terms cancel, leaving $\frac12\mathcal F_\Gamma\mathcal O'-\frac12\mathcal F_{\Gamma x_h}\mathcal O'$.
\item \emph{Link letter in slot $p$, $E_l$ in slot $h$ (moving link).}
Here $\mathcal O'=\mathsf d_h\mathcal O$ deletes $E_l$ at slot $h$, so $x_p$ sits in front of $\Gamma$ in operator order.
In \eqref{eq:ins-Delta}, however, the surviving link letter is produced at slot $h$ and therefore sits \emph{behind} $\Gamma$ in operator order.
If $\Gamma$ contains electric letters on the same link, moving $x_p$ behind $\Gamma$ in operator order while keeping the color contractions unchanged acts on $\mathcal O'$ as $(1-\Delta_p^{[\Gamma]})$, where $\Delta_p^{[\Gamma]}\equiv\Delta_p^{(h-1)}$ is restricted to the block following slot $p$.
There are two cases to consider. 

For $x_p=U_l$ (same), $[U_{\alpha\beta}(l),E_{\rho\sigma}(l)]=-\frac12\delta_{\alpha\sigma}U_{\rho\beta}(l)+\frac14\delta_{\rho\sigma}U_{\alpha\beta}(l)$.
The $\delta_{\rho\sigma}$ term gives $+\frac14(1-\Delta_p^{[\Gamma]})\mathcal O'$.
The $\delta_{\alpha\sigma}$ term pinches $x_p\Gamma$ into $\operatorname{tr}(x_p\Gamma)$ at $v$, while in operator order $\Gamma$ sits to the left of $x_p$.
Applying the $2\times 2$ identity $\operatorname{tr}(x_p\Gamma)\mathbf 1 - x_p\Gamma = \operatorname{adj}(\Gamma)\operatorname{adj}(x_p)$ with $\Gamma$ kept to the left of $x_p$ in operator order, the unflipped $x_p\Gamma$ piece gives $-\frac12(1-\Delta_p^{[\Gamma]})\mathcal O'$ (combining with $+\frac14$ to $-\frac14(1-\Delta_p^{[\Gamma]})\mathcal O'$), while the adjugate piece reverses the color order to $(\bar\Gamma,\bar x_p)$ with sign $(-1)^{n_E(\Gamma)}$ and applies ${\cal R}_{\bar\Gamma}$ to $\bar\Gamma$ only, leaving $\bar x_p$ behind $\bar\Gamma$ in operator order; this yields $-\frac12\mathcal F'_{x_p\Gamma}\mathcal O'$.
This is the only case where $\mathcal F'_{x_p\Gamma}$ differs from $\mathcal F_{x_p\Gamma}$, and it has no $U(1)$ counterpart.

For $x_p=U_{\bar l}$ (opposite), $[U_{\alpha\beta}(\bar l),E_{\rho\sigma}(l)]=\frac12\delta_{\rho\beta}U_{\alpha\sigma}(\bar l)-\frac14\delta_{\rho\sigma}U_{\alpha\beta}(\bar l)$.
The $\delta_{\rho\beta}$ term closes $\Gamma$ into $\operatorname{tr}(\Gamma)$ at $v$ with $U_{\bar l}$ behind $\Gamma$ (or behind $\bar\Gamma$ after the flip) in operator order, yielding $\frac12(1-\Delta_p^{[\Gamma]})(\mathcal O'+\mathcal F_\Gamma\mathcal O')$; adding $-\frac14(1-\Delta_p^{[\Gamma]})\mathcal O'$ from the $\delta_{\rho\sigma}$ term gives $(1-\Delta_p^{[\Gamma]})(\frac14\mathcal O'+\frac12\mathcal F_\Gamma\mathcal O')$.

\end{itemize}

\section{A proof of reflection positivity}
\label{app:proofRP}

Below we give a proof of reflection positivity condition \eqref{eq:refPositivity} introduced in Section~\ref{subsec:reflection-positivity}.
As in the Euclidean case, the rough idea of the derivation is to factorize the expression into two parts and rewrite it in a modular square form:
\begin{equation}
\bra{\Omega} \Theta(\mathcal{O}) \mathcal{O} \ket{\Omega} \ \rightarrow \ \Big|\int \mathcal{D}U f(U,E)\Big|^2 \geq 0 \,.
\end{equation} 
We focus on the reflection plane $x=0$ in Figure~\ref{fig:RP1}, where $R(l)=l$ for all $l\in\Gamma_0$ and no plaquette crosses $\Gamma_0$.
Since the Hilbert space of lattice gauge theory is 
\begin{equation}
	\mathcal{H}= \bigotimes_{l \in \Gamma} L^2(G),
\end{equation}
where $G$ is the gauge group and $L^2(G)$ is the space of square-integrable functions on $G$,
we can then divide the Hilbert space into three parts corresponding to $\Gamma_+$, $\Gamma_0$, and $\Gamma_-$:
\begin{equation}
	\mathcal{H} = \mathcal{H}_+ \otimes \mathcal{H}_0 \otimes \mathcal{H}_-.
\end{equation}

Let the operator $\mathcal{O}=\mathcal{O}_+$ is supported on $\Gamma_+\cup\Gamma_0$ (with no $E_l$ insertions on $\Gamma_0$), then the reflection $R$ maps $\mathcal{O}_+$ to $\mathcal{O}_-=R(\mathcal{O}_+)$, supported on $\Gamma_-\cup\Gamma_0$ (also with no $E_l$ insertions on $\Gamma_0$).

We introduce the thermal expectation value at inverse temperature $\beta>0$ as integral over the Hilbert space:
\begin{align}
	\langle \Theta(\mathcal{O}_+) \mathcal{O}_+ \rangle_\beta &= \frac{1}{Z} \text{Tr}\big(e^{-\beta H}\Theta(\mathcal{O}_+)\mathcal{O}_+\big)\\
	&=\frac{1}{Z}\int\mathcal{D}U \langle U|e^{-\beta H}\Theta(\mathcal{O}_+)\mathcal{O}_+|U\rangle\\
	&=\frac{1}{Z}\int\mathcal{D}U\mathcal{D}U' \langle U|e^{-\beta H}|U'\rangle \langle U'|\Theta(\mathcal{O}_+)\mathcal{O}_+|U\rangle \,, \label{eq:RP-1}
\end{align}
which reduces to the gauge-invariant ground-state expectation value $\langle\Omega|\cdots|\Omega\rangle$ in the $\beta\to\infty$ limit, and $Z=\operatorname{Tr}(e^{-\beta H})>0$. 

We consider the two factors in \eqref{eq:RP-1} separately.
For the part $\langle U'|\Theta(\mathcal{O}_+)\mathcal{O}_+|U\rangle$, we decompose it by inserting a complete basis $1=\int\mathcal{D}U'' |U''\rangle \langle U''|$:
\begin{align}
	\langle U'|\Theta(\mathcal{O}_+)\mathcal{O}_+|U\rangle &= \int \mathcal{D}U'' \langle U'|\Theta(\mathcal{O}_+)|U''\rangle \langle U''|\mathcal{O}_+|U\rangle\\
	&=\int \mathcal{D}U'' \langle U'|\mathcal{T}\mathcal{O}_-\mathcal{T}^{-1}|U''\rangle \langle U''|\mathcal{O}_+|U\rangle\,,
\end{align}
in which the two terms can be analyzed as follows:
\begin{itemize}
\item
Writing the state as $|U\rangle = |U_+,U_0,U_-\rangle$, since $\mathcal{O}_+$ acts trivially on $\mathcal{H}_-$ and diagonally in $U_0$ on $\mathcal{H}_0$ (no $E_l$ insertions on $\Gamma_0$), its matrix element takes the following exact form
\begin{equation}
	\langle U''|\mathcal{O}_+|U\rangle = f_{U''_+ U_+; U_0}(\mathcal{O}_+)\,\delta(U''_0,U_0)\,\delta(U''_-,U_-)\,,
\end{equation}
where $f_{U''_+ U_+; U_0}(\mathcal{O}_+)$ denotes the reduced matrix element of $\mathcal{O}_+$ on $\mathcal{H}_+$ at fixed $U_0$. This applies for arbitrary $U_l$/$E_l$ ordering, non-Abelian color components, and linear combinations: on any link $l\in\Gamma_+$ without $E_l$ insertions it simply contains a factor $\delta(U''_l,U_l)$, while on links with $E_l$ insertions it is built from $\langle U''_l|E_l|U_l\rangle$ and diagonal factors $U_l$ in the operator order of $\mathcal{O}_+$.

\item
The antiunitary time-reversal operator $\mathcal{T}$ acts as complex conjugation in the $|U\rangle$ basis ($\mathcal{T}|U\rangle = |U\rangle$, reproducing \eqref{EUchargeconj}), so $\langle U'|\mathcal{T}\mathcal{O}_-\mathcal{T}^{-1}|U''\rangle = \langle U'|\mathcal{O}_-|U''\rangle^*$.
Since $R$ exchanges $\Gamma_+\leftrightarrow\Gamma_-$ and leaves $\Gamma_0$ fixed ($R(U_0)=U_0$), we have
\begin{equation}
	\langle U'|\mathcal{O}_-|U''\rangle = f_{U'_- U''_-; U'_0}\big(R(\mathcal{O}_+)\big)\,\delta(U'_0,U''_0)\,\delta(U'_+,U''_+)\,,
\end{equation}
with $f_{U'_- U''_-; U_0}\big(R(\mathcal{O}_+)\big) := f_{R(U'_-) R(U''_-); U_0}(\mathcal{O}_+)$.
\end{itemize}
Combining these two factors and integrating over $U''$ (which enforces $U''_-=U_-$, $U''_+=U'_+$, and $U''_0=U_0$), we have
\begin{align}
	\langle U'|\Theta(\mathcal{O}_+)\mathcal{O}_+|U\rangle &= f_{U'_- U_-; U_0}\big(R(\mathcal{O}_+)\big)^* f_{U'_+ U_+; U_0}(\mathcal{O}_+)\,\delta(U'_0,U_0)\,.
\end{align}
We see that this transition matrix element almost takes a modulus-squared form, up to a spatial reflection.

The other factor $\langle U|e^{-\beta H}|U'\rangle$ is the transition amplitude from $U'$ to $U$ and can be expressed as a Euclidean path integral:
\begin{equation}
	\langle U|e^{-\beta H}|U'\rangle = \int_{U(0)=U'}^{U(\beta)=U} \mathcal{D}U(t) e^{-S[U(t)]} \,.
\end{equation}
We can divide the action $S$ into three parts (corresponding to $\Gamma_+$, $\Gamma_0$, and $\Gamma_-$, with no direct coupling between $\Gamma_+$ and $\Gamma_-$):
\begin{equation}
	S[U(t)]=\big(S_{U_+} + S_{U_+ \cup U_0}\big) + S_{U_0} + \big(S_{U_-} + S_{U_- \cup U_0}\big)\,,
\end{equation}
where every term in the Euclidean action is real (so $e^{-S_{U_0}}>0$), and the reflection invariance of the Kogut--Susskind Hamiltonian (in particular the reality and orientation-reversal invariance of the plaquette term $\operatorname{tr}(2-W_\Box-W_\Box^\dagger)$ together with $R(U_0)=U_0$) ensures that 
\begin{equation}
S_{U_-}[R(U_+)] + S_{U_-\cup U_0}[R(U_+),U_0] = S_{U_+}[U_+] + S_{U_+\cup U_0}[U_+,U_0] \,.
\end{equation}
Substituting the above results into \eqref{eq:RP-1}, the $\delta(U'_0,U_0)$ sets $U_0(0)=U_0(\beta)\equiv U_0$ on the mirror plane, and the action factorization splits the remaining integral over $\Gamma_+$ and $\Gamma_-$, so the expectation value becomes
\begin{align}
	&\langle \Theta(\mathcal{O}_+)\mathcal{O}_+\rangle_\beta = \frac1{Z}\int_{U_0(0)=U_0(\beta)} \mathcal{D}U_0(t)\,e^{-S_{U_0}}
	   \\
	&\qquad\qquad\times \left(\int \mathcal{D}U_-\,\mathcal{D}U'_-\int_{U_-(0)=U'_-}^{U_-(\beta)=U_-}\mathcal{D}U_-(t)\, e^{-S_{U_-}-S_{U_0\cup U_-}} f_{U'_- U_-; U_0}\big(R(\mathcal{O}_+)\big)^*\right) \nonumber\\
	&\qquad\qquad\times \left(\int \mathcal{D}U_+\,\mathcal{D}U'_+\int_{U_+(0)=U'_+}^{U_+(\beta)=U_+}\mathcal{D}U_+(t)\, e^{-S_{U_+}-S_{U_0\cup U_+}} f_{U'_+ U_+; U_0}(\mathcal{O}_+)\right) \nonumber\\
	&=\frac{1}{Z}\int_{U_0(0)=U_0(\beta)} \mathcal{D}U_0(t)\,e^{-S_{U_0}}
	\left| \int \mathcal{D}U_+\,\mathcal{D}U'_+\int_{U_+(0)=U'_+}^{U_+(\beta)=U_+}\mathcal{D}U_+(t)\, e^{-S_{U_+}-S_{U_0\cup U_+}} f_{U'_+ U_+; U_0}(\mathcal{O}_+) \right|^2 \geq 0, \nonumber
\end{align}
where in the last step we changed variables $U_-(t)=R(U_+(t))$ (using the reflection invariance of the Haar measure and the reality and reflection symmetry of $S$).
Taking the zero-temperature limit $\beta\to\infty$ then establishes $\langle\Omega|\Theta(\mathcal{O}_+)\mathcal{O}_+|\Omega\rangle \geq 0$.

To construct positivity matrix, let ${\cal O} = \sum_i c_i P_i$ be a linear combination of open-path operators $P_i$ supported on $\Gamma_+ \cup \Gamma_0$ (with no $E$ insertions on $\Gamma_0$ and both endpoints on $\Gamma_0$).
We have
\begin{equation}
	\sum_{i,j} c_i^* c_j\,\langle\Omega|\operatorname{tr}\!\big(\Theta(P_i) P_j\big)|\Omega\rangle 
	\geq 0 \,, \qquad \forall\, c_i \in \mathbb{C}\,,
\end{equation}
so we obtain the reflection positivity matrix:
\begin{equation}
M^R \succeq 0, \qquad M^R_{ij} = \langle\Omega|\text{tr}(\Theta(P_i)  P_j )|\Omega\rangle.
\end{equation}
For reflections across links ($x=1/2$) or diagonals ($x=y$), plaquettes straddle the mirror plane and directly couple $\Gamma_+$ to $\Gamma_-$; reflection positivity still holds following the discussion in \cite{Osterwalder:1977pc,Seiler:1982pw}.

\section{Exact solutions for single-plaquette models}
\label{app:single-plaquette-static-charge}

In this appendix, we present the exact solutions for single-plaquette models~\cite{Robson:1980nt,Ligterink:2000ug}.

\paragraph{Spectrum of the gauge-invariant sector.}
The energy spectrum of the U(1) model is specified by the electric-flux sector $Q$ corresponding to the boundary condition $\psi_Q(\theta+2\pi)=e^{2\pi iQ}\psi_Q(\theta)$, with $Q\in [0,1/2]$; similar to the discussion in Section~\ref{subsec:sector-selection}.
The standard integer-flux sector ($Q=0$) and the half-integer-flux
sector ($Q=\tfrac12$) correspond to periodic and antiperiodic
wave functions of the plaquette angle, respectively. Let $q=\kappa^{-2}$. The energy spectrum is
\begin{equation}
  E_{n,\mathrm{SP},Q}^{\mathrm{U(1)}}
  = \frac{1}{\kappa}+\frac{\kappa}{2}\,\Lambda_n(Q,q) \,,
  \label{eq:u1-single-energy}
\end{equation}
where for the ground-state ($n=0$) and first excited-state ($n=1$)
energies, one has
\begin{equation}
  \bigl(\Lambda_0(Q,q),\Lambda_1(Q,q)\bigr)
  =
  \begin{cases}
    \bigl(a_0(q),b_2(q)\bigr), & Q=0, \\[2pt]
    \bigl(\lambda_{2Q}(q),\lambda_{2-2Q}(q)\bigr),
       & 0<Q<\tfrac12, \\[2pt]
    \bigl(b_1(q),a_1(q)\bigr), & Q=\tfrac12 .
  \end{cases}
  \label{eq:u1-single-analytic}
\end{equation}
Here, $a_n(q)$ and $b_n(q)$ are the Mathieu characteristic values, and $\lambda_\nu(q)$ denotes the Mathieu characteristic value of
noninteger order obtained by continuation from $\lambda_\nu(0)=\nu^2$.

For $\mathrm{SU}(2)$, there is no twist parameter analogous to the
$\mathrm{U}(1)$ sector label $Q$. The exact single-plaquette spectrum is
\begin{equation}
  E_{n,\mathrm{SP}}^{\mathrm{SU}(2)}
  = \frac{4}{\kappa}-\frac{\kappa}{2}
    +\frac{\kappa}{8}\,b_{2n+2}(16\kappa^{-2}),
  \qquad n=0,1,2,\ldots .
    \label{eq:su2-single-energy}
\end{equation}

\paragraph{Static-charge potential.}
Here we summarize the reference calculations for the single-plaquette static-charge potential $\Delta_{q\bar q}=E_{q\bar q}-E_0$ shown in Figure~\ref{fig:single-plaquette-qqbar} of Section~\ref{sec:bootstrap-excited-state}.

For U(1), placing static charges $\pm 1$ on adjacent vertices shifts the electric flux on the connecting link to $E_1 = E + 1$ (with $E_2=E_3=E_4=E$), reducing the charged sector to a fractional-flux ($Q=\tfrac{1}{4}$) Mathieu problem \cite{Ale:2026hqe}:
\begin{equation}\label{u1-analytic-potential}
\Delta_{q \bar q}^{Q=0}
= \frac{3\kappa}{8}+\frac{1}{\kappa}+\frac{\kappa}{2}a_{\frac{1}{2}}\!\left(\frac{1}{\kappa^2}\right)
- E_{0,\mathrm{SP},Q=0}^{\mathrm{U(1)}} \,.
\end{equation}

For SU(2), Gauss's law fixes the three uncharged links to the same representation $j_2=j_3=j_4\equiv j$, while the two static fundamental ($j_q=\tfrac{1}{2}$) charges allow two coupled branches $j_1 = j \pm \tfrac{1}{2}$. Unlike U(1), this coupled two-channel system does not reduce to a single Mathieu equation. Instead, we obtain the static-charge potential by diagonalizing the charged-sector Hamiltonian matrix $J_{\mathrm{ch}}(\kappa)$:
\begin{equation}\label{su2-analytic-potential}
\Delta_{q \bar q}
= \min \operatorname{spec}\!\big(J_{\mathrm{ch}}(\kappa)\big)
- E_{0,\mathrm{SP}}^{\mathrm{SU}(2)} \,,
\end{equation}
where $\min\operatorname{spec}(J_{\mathrm{ch}}(\kappa))$ is the lowest eigenvalue of $J_{\mathrm{ch}}(\kappa)$. Pairing the electric-basis states $\ket{j_1,j}$ into doublets $\ket{n,+}=\big|\tfrac{n}{2},\tfrac{n-1}{2}\big\rangle$ and $\ket{n,-}=\big|\tfrac{n-1}{2},\tfrac{n}{2}\big\rangle$ ($n\ge 1$), and computing the plaquette matrix elements following \cite{ARahman:2021ktn}, $J_{\mathrm{ch}}(\kappa)$ takes the block-tridiagonal form
\begin{equation}
J_{\mathrm{ch}}(\kappa)=
\begin{pmatrix}
D_1 & T_1 & 0 & 0 & \cdots \\
T_1 & D_2 & T_2 & 0 & \cdots \\
0 & T_2 & D_3 & T_3 & \cdots \\
0 & 0 & T_3 & D_4 & \ddots \\
\vdots & \vdots & \vdots & \ddots & \ddots
\end{pmatrix},
\end{equation}
with $2\times 2$ blocks ($n\geq 1$)
\begin{equation}
\begin{aligned}
D_n &=
\begin{pmatrix}
\displaystyle \frac{4}{\kappa}
+\frac{\kappa}{8}(4n^2+2n-3)
&
\displaystyle -\frac{2}{\kappa n(n+1)}
\\[10pt]
\displaystyle -\frac{2}{\kappa n(n+1)}
&
\displaystyle \frac{4}{\kappa}
+\frac{\kappa}{8}(4n^2+6n-1)
\end{pmatrix},
\\[12pt]
T_n &=
\begin{pmatrix}
\displaystyle -\frac{2\sqrt{n(n+2)}}{\kappa(n+1)}
&
0
\\[10pt]
0
&
\displaystyle -\frac{2\sqrt{n(n+2)}}{\kappa(n+1)}
\end{pmatrix}.
\end{aligned}
\end{equation}
In our numerical calculation, truncating $J_{\mathrm{ch}}(\kappa)$ to a $40\times 40$ matrix ($n\le 20$, i.e., $j_{\max}=10$) is already well converged, yielding the truncated reference curve shown in Figure~\ref{fig:su2single-open-excited}.

\section{Strong and weak coupling expansions in Lattice YM}
\label{app:strong-weak-expansions}

For comparison with our bootstrap bounds in Sections~\ref{sec:general-lattice-YM} and~\ref{sec:bootstrap-excited-state}, we summarize here the known strong- and weak-coupling expansions for the (2+1)-dimensional U(1) and SU(2) lattice YM theories.

\paragraph{Ground-state energy.}

At strong coupling, the plaquette term is treated as a perturbation about
the zero-electric-flux vacuum, and the ground-state energy density is obtained
from a linked-cluster expansion~\cite{Hamer:1992ic}.
At weak coupling, one expands about the free lattice gauge-field vacuum
\cite{Hofsass:1982vd, Hamer:1993db}.

U(1) theory:
\begin{align}
	e^{\rm strong}_{0,\rm U(1)} = \frac{1}{\kappa}
	-\frac{1}{4\kappa^3}+{\cal O}(\kappa^{-7}) \,, \qquad
	e^{\rm weak}_{0,\rm U(1)} = C_1-\frac{C_1^2}{8}\kappa +{\cal O}(\kappa^{2}) \,.
\end{align}
where the leading weak-coupling coefficient $C_1$ is the square-lattice
Brillouin-zone integral
\begin{align}
C_1
&=\frac{1}{(2\pi)^2}\int_{-\pi}^{\pi}dk_x\,dk_y
\sqrt{1-\frac{\cos k_x+\cos k_y}{2}}
\simeq 0.958 \,.
\label{eq:U1-weak-C1}
\end{align}

SU(2) theory:
\begin{align}
	e^{\rm strong}_{0,\rm SU(2)} = \frac{4}{\kappa} - \frac{8}{3\kappa^3} + {\cal O}(\kappa^{-7}) \,, \qquad
	e^{\rm weak}_{0,\rm SU(2)} = 3 C_1- 0.59(2) \kappa +{\cal O}(\kappa^{2}) \,.
\end{align}
where the coefficient of the linear term in $\kappa$ is from a Green's function Monte Carlo fit~\cite{Hamer:1995zj}.

\paragraph{$\Delta_{q\bar q}$: Nearest-neighbor static-charge gap.}
The simplest open path, $P=U_l$, creates a static fundamental charge
and its conjugate at the two endpoints of the link. 
On the infinite square lattice, its strong- and weak-coupling
expansions are \cite{Kogut:1974ag} 
\begin{align}
  \mathrm{U}(1):\qquad
  \Delta_P^{\rm strong}(a)
  &= \frac{\kappa}{2}-\frac{1}{6\kappa^3}
     +\mathcal{O}(\kappa^{-7}) \,,
  &\Delta_P^{\rm weak}(a)
  &= \frac{\kappa}{4}+O(\kappa^2) \,,\\
  \mathrm{SU}(2):\qquad
  \Delta_P^{\rm strong}(a)
  &= \frac{3\kappa}{8}-\frac{16}{21\kappa^3}
     +\mathcal{O}(\kappa^{-7}) \,,
  &\Delta_P^{\rm weak}(a)
  &= \frac{3\kappa}{16}+O(\kappa^2) \,.
\end{align}
At strong coupling, the electric flux occupies the link joining the
sources, and the $\mathcal{O}(\kappa^{-3})$ correction follows directly
from second-order perturbation theory due to the two plaquettes sharing
that link~\cite{Kogut:1974ag,kogut:1982ds}. At weak coupling, the leading term is the lattice
Coulomb energy $\kappa C_F[G(0)-G(\hat l)]=\kappa C_F/4$ \cite{Drell:1978hr,Kratochvila:2003zj}, where $G$
is the Green function of the square-lattice Laplacian and $C_F=1$
for a unit $\mathrm{U}(1)$ charge or $3/4$ for $\mathrm{SU}(2)$.
The single-link trial operator gives the upper bound
$\Delta_P(a)\leq\kappa C_F/2$ at all couplings, reproducing~\eqref{eq:rough-bound} in Section~\ref{sec:bootstrap-excited-state}.

\paragraph{$\Delta_{\rm glueball}$: Mass gap.}
Next, we consider the expansions for the mass gap $\Delta$ corresponding to the lightest glueball excitation. The lightest local excitation has
$J^{PC}=0^{--}$ in compact $\mathrm{U}(1)$ and $J^{PC}=0^{++}$ in
$\mathrm{SU}(2)$. The strong-coupling expansions are~\cite{Hamer:1992ic}
\begin{align}
  \Delta_{\mathrm{U}(1)}^{\rm strong}
    &= 2\kappa-\frac{19}{24\kappa^3}
       +\mathcal{O}(\kappa^{-7}) \,, \label{eq:u1-strong-massgap}\\
  \Delta_{\mathrm{SU}(2)}^{\rm strong}
    &= \frac{3}{2}\kappa+\frac{24}{35\kappa^3}
       +\mathcal{O}(\kappa^{-7}) \,.\label{eq:su2-strong-massgap}
\end{align}
In compact $\mathrm{U}(1)$, the photon remains massless to all orders
in weak-coupling perturbation theory, while monopole tunneling generates
an exponentially small mass gap~\cite{Polyakov:1976fu,Hamer:1992ic}.
For $\mathrm{SU}(2)$, the lightest scalar glueball mass scales linearly
with $\kappa$, with the continuum lattice estimate
$\lim_{\kappa\to0}\Delta_{\mathrm{SU}(2)}/\kappa
=1.5860(22)$~\cite{Athenodorou:2016ebg,Lau:2017aom}.

\bibliographystyle{jhep}

\bibliography{bootstrap}

\end{document}